\documentclass[pdflatex,sn-mathphys-num,iicol]{sn-jnl}

\usepackage{graphicx}%
\usepackage{multirow}%
\usepackage{amsmath,amssymb,amsfonts}%
\usepackage{amsthm}%
\usepackage{mathrsfs}%
\usepackage[title]{appendix}%
\usepackage{xcolor}%
\usepackage{textcomp}%
\usepackage{manyfoot}%
\usepackage{booktabs}%
\usepackage{algorithm}%
\usepackage{algorithmicx}%
\usepackage{algpseudocode}%
\usepackage{listings}%
\usepackage{bm}
\usepackage{csquotes}

\usepackage{soul}
\usepackage{xr}
\usepackage{lipsum}
\usepackage[table,usenames,dvipsnames]{xcolor}

\renewcommand{\phi}{\varphi}
\renewcommand{\rm}[1]{\mathrm{#1}}

\usepackage[normalem]{ulem}
\usepackage{tcolorbox}

\newcommand{\reviewchange}[1]{\textcolor{black}{#1}}

\theoremstyle{thmstyleone}%
\theoremstyle{thmstyletwo}%

\theoremstyle{thmstylethree}%

\newcommand{\vecg}[1]{\boldsymbol{#1}}

\newcommand{\tensg}[1]{\underline{\boldsymbol{#1}}}
\newcommand{\diff}{\text{d}}
\newcommand{\nab}{\vec{\nabla}}
\newcommand{\funcd}[2]{\frac{\delta #1}{\delta #2}}
\newcommand{\subref}[2]{\hyperref[#1]{\ref{#1}#2}}

\usepackage{cuted}

\begin{document}
\title{Roadmap for adaptive wetting}
\author[1]{Sebastian Aland}
\email{Sebastian.Aland@math.tu-freiberg.de}
\affil[1]{\orgdiv{Faculty of Mathematics and Informatics}, \orgname{TU Freiberg}, \orgaddress{\street{Akademiestraße 6}, \postcode{09599} \city{Freiberg}, \country{Germany}}}
\author[2]{Bruno Andreotti}
\email{andreotti@phys.ens.fr}
\affil[2]{\orgdiv{Laboratoire de Physique de l'ENS, UMR 8550}, \orgname{\'Ecole Normale Sup\'erieure - CNRS - Universit\'e de Paris - Sorbonne Universit\'e}, \orgaddress{\street{24 rue Lhomond}, \postcode{75005} \city{Paris}, \country{France}}}
\author[3]{Rodrique G. M. Badr}
\email{rbadr@uni-mainz.de}
\affil[3]{\orgdiv{Institute of Physics}, \orgname{Johannes Gutenberg-Universit\"at Mainz}, \orgaddress{\street{Staudingerweg 7-9}, \postcode{55099} \city{Mainz}, \country{Germany}}}
\author[4]{Sissi de Beer}
\email{s.j.a.debeer@utwente.nl}
\affil[4]{\orgdiv{Department of Molecules and Materials, MESA+ Institute}, \orgname{University of Twente}, \orgaddress{\postcode{7522 NH} \city{Enschede}, \country{The Netherlands}}}

\author[5]{Gissela Constante}
\email{Gissela.Constante@uni-bayreuth.de}
\affil[5]{\orgdiv{Faculty of Engineering Science}, \orgname{University of Bayreuth, \orgaddress{\street{Ludwig-Thoma-Strasse 36A}, \postcode{95447} \city{Bayreuth}, \country{Germany}}}}

\author[6]{Tatiana Gambaryan-Roisman}
\email{gtatiana@ttd.tu-darmstadt.de}
\affil[6]{\orgdiv{Institute for Technical Thermodynamics}, \orgname{Technical University of Darmstadt}, \orgaddress{\street{Peter-Gr\"unberg-Str. 10}, \postcode{64287} \city{Darmstadt}, \country{Germany}}}

\author[7]{Josua Grawitter}
\email{grawitter@posteo.net}
\affil[7]{\orgdiv{Division of Theoretical Physics, Institute of Physics and Astronomy}, \orgname{Technische Universität Berlin, \orgaddress{\street{Hardenbergstr. 36}, \postcode{10623} \city{Berlin}, \country{Germany}}}}

\author[8]{Mohammad Ali Hormozi}
\email{mohammad.hormozi@pkm.tu-darmstadt.de}
\affil[8]{\orgdiv{Institute for Condensed Matter Physics, \orgname{Technical University of Darmstadt}, \street{Hochschulstrasse 8}, \orgaddress{\postcode{64289} \city{Darmstadt}, \country{Germany}}}}
\author[5, 9]{Leonid Ionov}
\email{Leonid.Ionov@uni-bayreuth.de}
\affil[9]{\orgname{Bavarian Polymer Institute}, \orgaddress{\postcode{95447} \city{Bayreuth}, \country{Germany}}}
%
\author[10]{Stefan Karpitschka}
\email{stefan.karpitschka@uni-konstanz.de}
\affil[10]{\orgdiv{Department of Physics}, \orgname{University of Konstanz}, \orgaddress{\postcode{78457} \city{Konstanz},\country{Germany}}}

%
\author[8]{Regine von Klitzing}
\email{klitzing@smi.tu-darmstadt.de}
\author[6]{Nikolai Kubochkin}
\email{kubochkin@ttd.tu-darmstadt.de}
\author[11]{Florian Kummer}
\email{kummer@fdy.tu-darmstadt.de}
\affil[11]{\orgdiv{Fluid Dynamics, Mechanical Engineering}, \orgname{Technical University of Darmstadt}, \orgaddress{\street{Otto-Berndt-Strasse 2}, \postcode{64287} \city{Darmstadt}, \country{Germany}}}

\author[12, 13]{\fnm{Sabine} \sur{Ludwigs}}\email{sabine.ludwigs@ipoc.uni-stuttgart.de}

\affil[12]{\orgdiv{SC Simtech}, \orgname{University of Stuttgart}, \orgaddress{\street{Pfaffenwaldring 5a}, \postcode{70569} \city{Stuttgart},  \country{Germany}}}
\affil[13]{\orgdiv{IPOC-Functional Polymers, Institute of Polymer Chemistry}, \orgname{University of Stuttgart}, \orgaddress{\street{Pfaffenwaldring 55}, \postcode{70569} \city{Stuttgart}, \country{Germany}}}
\author[8]{Mona Meltschoch}
\email{mona.meltschoch@pkm.tu-darmstadt.de}
\author[11]{Chen Miao}
\email{miao@fdy.tu-darmstadt.de}
\author[1]{Marcel Mokbel}
\email{Marcel.Mokbel@math.tu-freiberg.de}
\author[14]{Marcus Müller}
\affil[14]{\orgdiv{Institute for Theoretical Physics}, \orgname{Georg-August-Universit\"at G\"ottingen}, \orgaddress{\street{Friedrich-Hund-Platz 1}, \postcode{37077} \city{G\"ottingen}, \country{Germany}}}
\email{marcus.mueller@uni-goettingen.de}
%
\author[15]{Dirk Peschka}
\email{dirk.peschka@wias-berlin.de}
\affil[15]{\orgname{Weierstrass Institute for Applied Analysis and Stochastics}, \orgaddress{\street{Anton-Wilhelm-Amo-Str.~39}, \postcode{10117} \city{Berlin}, \country{Germany}}}
\author[8]{Amin Rahimzadeh}
\email{amin.rahimzadeh@pkm.tu-darmstadt.de}

\author[5]{Ilia Sadilov}
\email{Ilia.Sadilov@uni-bayreuth.de}
\author[10]{Raphael Saiseau}
\email{raphael.saiseau@uni-konstanz.de}

\author[3]{Friederike Schmid}
\email{friederike.schmid@uni-mainz.de}
%
\author[16]{Marcello Sega}
\email{m.sega@ucl.ac.uk}
\affil[16]{\orgdiv{Department of Chemical Engineering and Sargent Centre for Process Systems Engineering}, \orgname{University College London}, \orgaddress{\city{London} \postcode{WC1E 7JE}, \country{United Kingdom}}}
%
\author[17]{Jacco H. Snoeijer}
\email{j.h.snoeijer@utwente.nl}
\affil[17]{\orgdiv{Physics of Fluids Group, Faculty of Science and Technology}, \orgname{University of Twente}, \orgaddress{\postcode{7500 AE} \city{Enschede}, \country{The Netherlands}}}
%
\author[7]{Holger Stark}
\email{holger.stark@tu-berlin.de}
\author[18, 12]{\fnm{Holger} \sur{Steeb}}\email{holger.steeb@mechbau.uni-stuttgart.de}
\affil[18]{\orgdiv{Institute of Applied Mechanics (MIB)}, \orgname{University of Stuttgart}, \orgaddress{\street{Pfaffenwaldring 7}, \postcode{70569} \city{Stuttgart},  \country{Germany}}}
\author[19,20]{Uwe Thiele}
\email{u.thiele@uni-muenster.de}
\affil[19]{\orgdiv{Institute of Theoretical Physics}, \orgname{University of M\"unster}, \orgaddress{\street{Wilhelm-Klemm-Str.\ 9}, \postcode{48149} \city{M\"unster}, \country{Germany}}}
\affil[20]{\orgdiv{Center for Data Science and Complexity (CDSC)}, \orgname{University of M\"unster}, \orgaddress{\street{Corrensstr.\ 2}, \postcode{48149} \city{M\"unster}, \country{Germany}}}

\author[19]{Florian Voss}
\email{f\_voss09@uni-muenster.de}
%
\author[14]{Lucia Wesenberg}
\email{lucia.wesenberg@theorie.physik.uni-goettingen.de}

\abstract{ 
  Adaptive wetting, characterized by a dynamic interplay where liquids and substrates mutually influence each other, offers a powerful mechanism for controlling interfacial interactions inspired by natural systems. Unlike wetting on rigid and inert substrates, adaptive wetting involves the real-time reconfiguration of physical or chemical interfacial properties of the substrate in response to the wetting process itself. This roadmap explores experimental and theoretical aspects of the multiscale and multiphysics nature of such systems, ranging from elastocapillary interactions in soft substrates to microscopic adsorption and molecular-level transport. By integrating modeling perspectives from continuum hydrodynamics, statistical physics, and molecular simulation, we examine the coupling between flow, thermodynamics, and substrate response. The roadmap also highlights current advances in switchable wettability and spatio-temporal patterning, while identifying the critical need for a unified framework to bridge length and time scales. This synthesis serves as a guide for future research toward predictive control in both fundamental and applied contexts.
}

\providecommand{\doi}[1]{\href{https://doi.org/#1}{\texttt{https://doi.org/#1}}}
\setlength{\stripsep}{-1em}
\begin{strip}
\begin{tcolorbox}[title=Publication note,
title filled=false,
colback=red!5!white,
colframe=red!75!black,sharp corners]
This version of the article has been accepted for publication after peer-review. It has been modified to account for most post-acceptance improvements and corrections, but it is not the version of record. The version of record is available at:
\\
\\
S.~Aland et al.:
\newblock Roadmap for adaptive wetting.
\newblock Eur. Phys. J. E \textbf{49}, 112 (2026).
\newblock \doi{10.1140/epje/s10189-026-00651-2}.
\end{tcolorbox}
\end{strip}
\maketitle

\newpage
\section{Introduction}
\label{sec:Intro}
Sissi de Beer\textsuperscript{1}, Stefan Karpitschka\textsuperscript{2}, Holger Stark\textsuperscript{3} and Uwe Thiele\textsuperscript{4}\\
\textit{\textsuperscript{1}Department of Molecules and Materials, MESA+ Institute, University of Twente}\\
\textit{\textsuperscript{2}Department of Physics, University of Konstanz}\\
\textit{\textsuperscript{3}Division of Theoretical Physics, Institute of Phy\-sics and Astro\-no\-my, 
Technische Universität Berlin}\\
\textit{\textsuperscript{4}Institute of Theoretical Physics, University of Münster}\\

 In nature, a broad variety of functional surfaces exhibit adaptive wetting, enabling organisms to actively control their interaction with liquids \cite{10.1021/acs.langmuir.8b01783, 10.1021/acsnano.4c17475}. Well-known examples include the directional liquid transport on spider silk, and the dynamic adhesion of insect and plant surfaces. In many cases, wetting properties are not fixed but evolve in response to environmental stimuli such as humidity~\cite{10.1021/acsapm.1c01615,10.1021/acs.langmuir.2c03009}, temperature, or contact with a liquid~\cite{10.1016/j.cis.2021.102442}, often involving structural reconfiguration or physicochemical changes of the interface. Such natural strategies have inspired scientists to understand and mimic adaptive wetting in artificial systems, with the aim of enabling technological applications ranging from microfluidic transport and condensation management~\cite{10.1038/s41586-025-09156-y} to omniphobic coatings~\cite{10.1038/s41467-021-25556-w} and sensors~\cite{10.1021/acsapm.5c00066}.

Adaptive wetting can be broadly understood as a dynamic interplay between liquids and substrates that undergo real-time reconfiguration of their physical and chemical interfacial properties during the wetting process \cite{10.1021/acs.langmuir.8b01783, 10.1021/acsnano.4c17475}. This distinguishes it from classical wetting, which concerns static or quasi-static, i.e., rigid and inert substrates, and from switchable wetting where stimulus-responsive substrates switch between predefined states under external stimuli but remain decoupled from the liquid dynamics. 

Adaptive wetting can arise from a wide range of mechanisms and for various classes of material, including soft and deformable substrates that undergo elastocapillary interactions (cf. Sections~\ref{sec:Saiseau_Karpitschka}, \ref{sec:Snoeijer_Andreotti_Karpitschka}  and \ref{sec:Kubochkin_Gambaryan-Roisman}), nano- and microscale physicochemical effects involving the interplay of adsorption and contact-line dynamics (Section~\ref{sec:Hormozi_Meltschoch_Klitzing}), wetting on liquid-infused substrates (Section~\ref{sec:Badr_Schmid}), and adsorption of vesicles and biological membranes with intrinsic flexibility (Sections~\ref{sec:Wesenberg_Mueller} and \ref{sec:Mokbel_Aland}). Furthermore, one may design different approaches to switchable wetting, e.g., surfaces with tunable topography or externally controlled wettability (Sections~\ref{sec:Sadilov_Constante_Ionov} to~\ref{sec:Steeb_Ludwigs}). In addition, spatio‑temporal patterning and coupled transport processes further extend the corresponding design space (Section~\ref{sec:Grawitter_Stark}), while emerging complex-fluid and multiphase scenarios introduce additional coupling mechanisms and degrees of freedom (Sections~\ref{sec:Saiseau_Karpitschka} and \ref{sec:Voss_Thiele}). These diverse realizations highlight the inherently multiscale and multiphysics character of adaptive wetting.

For the rational design of adaptive wetting systems, a thorough understanding of its fundamental physical principles is essential. Central challenges include the coupling between flow, interfacial thermodynamics, and substrate response; the emergence of dissipation mechanisms across scales; and the interplay between microscopic interactions and macroscopic observables. Addressing these challenges requires the integration of approaches from continuum hydrodynamics, statistical physics, soft matter theory, and molecular simulation. This roadmap aims at providing such a comprehensive perspective by bringing together theoretical, computational, and experimental advances that provide a bottom-up understanding of the mechanisms underlying adaptive wetting.

The contributions collected here illustrate how adaptive wetting phenomena emerge across a hierarchy of length and time scales. At the mesoscopic and macroscopic levels, continuum descriptions capture capillary flows, contact-line motion, and substrate deformation, as discussed in the context of imbibition in soft systems (Section~\ref{sec:Kubochkin_Gambaryan-Roisman}), drop motion on solid substrates (Section~\ref{sec:Peschka}), and mesoscopic (thin-film) hydrodynamics (Section~\ref{sec:Voss_Thiele}). At smaller scales, microscopic effects such as line tension, disjoining pressure, and interfacial adsorption become increasingly important (Section~\ref{sec:Hormozi_Meltschoch_Klitzing}), while molecular and continuum simulations provide detailed insight into interfacial structure and transport near contact lines (Sections~\ref{sec:Kummer_Miao}, \ref{sec:Sega}, \ref{sec:Badr_Schmid}, \ref{sec:Peschka} and \ref{sec:Mokbel_Aland}). Together, these approaches help identify the relevant physical ingredients needed for predictive modeling.

Another central theme of this roadmap is the role of dynamic coupling between liquids and substrates. This coupling manifests itself in various forms, including elastocapillary deformations and viscoelastic dissipation (Sections~\ref{sec:Saiseau_Karpitschka},~\ref{sec:Snoeijer_Andreotti_Karpitschka},~\ref{sec:Badr_Schmid},~\ref{sec:Kubochkin_Gambaryan-Roisman}), the adaptive behavior of biological membranes (Section~\ref{sec:Wesenberg_Mueller}), and the interplay between chemical state, topography, and wettability in responsive materials (Sections~\ref{sec:Sadilov_Constante_Ionov} to~\ref{sec:Steeb_Ludwigs}). In addition, externally driven systems—such as those with spatio-temporally modulated wettability or electric control—demonstrate new avenues for actively steering droplet motion and functionality (Sections~\ref{sec:Grawitter_Stark} and~\ref{sec:Steeb_Ludwigs}). These examples underline that adaptive wetting is not only governed by intrinsic material properties but also offers opportunities for dynamic control.

Overall, this roadmap highlights both the progress made and the open challenges in the field of adaptive wetting. While significant advances have been achieved in characterizing individual mechanisms, a unified framework that consistently bridges scales and incorporates the full coupling between liquid and substrate remains an important goal. By outlining current knowledge and identifying key directions for future research, this roadmap aims at stimulating further developments toward predictive design and control of adaptive wetting systems in both fundamental and applied contexts.


\section{Wetting of elastic and poroelastic substrates}
\label{sec:Saiseau_Karpitschka}
Raphael Saiseau and Stefan Karpitschka \\
\textit{Department of Physics, University of Konstanz}\\

\textbf{Introduction} \hspace{0.3cm}
Wetting on soft substrates differs fundamentally from classical wetting on rigid solids because capillary forces deform the substrate itself. As a result, the contact line becomes a coupled interfacial object whose statics and dynamics depend simultaneously on hydrodynamics, elasticity, rheology, and, in multiphase materials, transport of individual components. Over the past decades, the field evolved from the study of static wetting ridges on elastomers toward a broader description of adaptive soft interfaces involving viscoelasticity, poroelasticity, and phase separation. In this sense, soft wetting has gradually evolved from a boundary-condition problem into a bulk transport problem involving coupled mechanics, capillarity, and compositional dynamics across multiple scales.

The modern field of soft wetting emerged from the realization that the classical Young law \cite{10.1098/rstl.1805.0005},
\begin{equation}
	\gamma\,\cos\theta_{\mathrm{eq}} = \gamma_{\mathrm{sv}} - \gamma_{\mathrm{sl}} \label{eq:youngs_law}
\end{equation}
accounts only for the tangential components of the capillary forces at the contact line, while the normal components remain unbalanced, acting on the substrate. Here, $\gamma_{\mathrm{sv}}$ and $\gamma_{\mathrm{sl}}$ denote the interfacial tensions between the underlying substrate and the vapor and liquid phases, respectively. Throughout the entire article, we denote the liquid-vapor (more generally, liquid-gas) interfacial tension, the surface tension, by $\gamma$. Consequently, the substrate deforms, on a scale given by the elastocapillary length,
\begin{equation}
	\ell = \gamma/G,
\end{equation}
the ratio of surface tension over shear modulus $G$. On rigid solids, $\ell$ remains below inter-atomic distances, and thus largely irrelevant. On soft solids, however, it reaches micrometric scales, thus impacting the wetting behavior. Early experiments by Shanahan and Carré showed that spreading on elastomeric substrates depends strongly on the substrate rheology rather than solely on liquid viscosity \cite{10.1021/la00018a004, 10.1038/379432a0}. They visualized micrometric deformations near the contact line using interferometry, coining the term \emph{wetting ridge}.  Moving contact lines drag their ridges along, leading to viscoelastic dissipation in the solid and the phenomenon of \emph{viscoelastic braking}. These early works already realized that a localized capillary line load produces a logarithmically diverging displacement field. While the outer divergence, far from the contact line, is easily resolved by finite size effects, the inner divergence, at the contact line, requires additional physics for regularization.

A decisive step was made by Long, Ajdari, and Leibler~\cite{10.1021/la9604700}, who identified solid surface tension as the dominant regularization mechanism of the elastocapillary singularity and derived the relation between contact-line velocity and dynamic contact angle on viscoelastic substrates, which follows from the substrate rheology and thus retains the rheological exponent typical for elastomers. While their theory captured the scaling behavior of viscoelastic braking, it did not yet provide a complete quantitative calculation of dissipation or direct experimental validation of solid surface tension as regularization.

\begin{figure}[h]
    \centering
    \includegraphics[width=\linewidth]{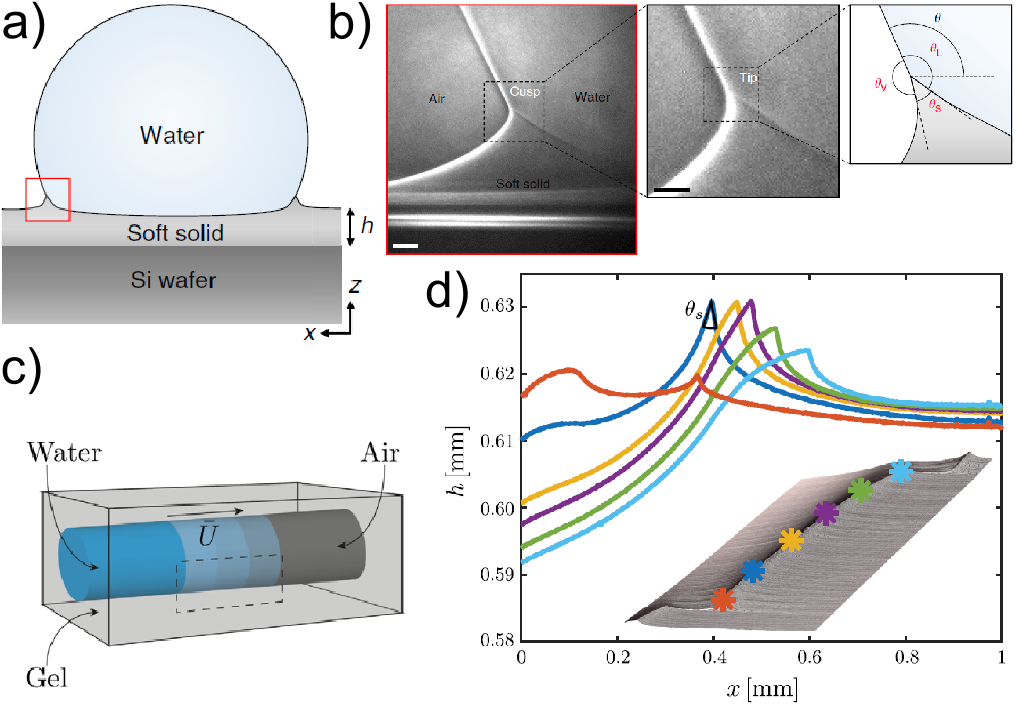}
    \caption{a)~Water droplet wetting a soft layer on a rigid support, forming wetting ridges under the contact line. b)~X-Ray microscopy of wetting ridges (scale bars: 2 and 1 µm, left to right). a) and b) reproduced from~\cite{10.1038/ncomms5369} under CC-BY license. c)~Soft wetting on the inside of a hollow cylinder in an elastic gel, allowing for high-speed shadowgraphic ridge visualization. d)~Shadowgraphically determined ridge shapes under quickly moving contact lines and space-time plot of the deformation (inset). c) and d) reproduced from~\cite{10.1103/PhysRevLett.121.208003} under CC-BY license.}
    \label{fig:elw:fig1}
\end{figure}

Subsequent work established wetting ridges as a generic hallmark of soft wetting and developed increasingly quantitative experimental methods and models. Pericet-C\'amara et al. visualized wetting ridges by confocal microscopy~\cite{10.1021/la801862m}, Jerison et al. combined high-resolution measurements with linear elasticity calculations to predict complete ridge profiles~\cite{10.1103/PhysRevLett.106.186103}. Experimental evidence for the key role of solid surface tension was later provided by Style et al.~\cite{10.1103/PhysRevLett.110.066103}, who demonstrated that ridge-tip opening angles become independent of droplet size and substrate elasticity, analogous to a Neumann construction for liquid interfaces. Theoretical work by Snoeijer and co-workers generalized this framework and clarified the crossover from elastic to capillary-dominated mechanics near the ridge tip~\cite{10.1017/jfm.2014.152}. Using transmission x-ray microscopy, Park et al. resolved ridge geometries with nanometric precision (Fig.~\ref{fig:elw:fig1}) and enabled direct comparison with continuum theories across a broad range of scales~\cite{10.1038/ncomms5369}. Subsequent high-resolution experimental studies further refined the characterization of static wetting ridge geometries and near-tip structures across nanometric and micrometric scales~\cite{10.1021/acs.nanolett.1c03643}.

Based on these advances on static soft wetting, dynamics also regained attention. Building on the scaling ideas of Long et al., Karpitschka et al. measured dynamic contact angles over a wide range of contact-line velocities, identifying a saturation regime beyond the previously known scaling behavior~\cite{10.1038/ncomms8891}. Quantitative linear viscoelastic theory predicted that viscoelastic behavior leads to a rotation of the ridge tip~\cite{10.1038/ncomms8891}, saturating when approaching the elastocapillary velocity
\begin{equation}
	\label{eq:v_ell}
	v_{\ell} = \frac{\gamma}{G\,\tau}= \frac{\ell}{\tau},
\end{equation}
given by the elastocapillary length over the solid relaxation time $\tau$. The match between measured dynamic liquid contact angle and calculated solid rotation supports the idea of a conserved Neumann balance for slowly moving contact lines. In the saturation regime, steady motion breaks down and transitions toward stick-slip dynamics occur, a phenomenon already already reported by Pu and Severtson~\cite{10.1021/la703790f} and by Kajiya et al.~\cite{10.1039/C2SM26714D}. Later, van Gorcum et al. directly measured dynamic ridge geometries using high-speed shadowgraphy (Fig.~\ref{fig:elw:fig1}) and found that Neumann’s construction remains remarkably robust over a broad velocity range, deviating only at sufficiently large speeds~\cite{10.1103/PhysRevLett.121.208003}.

Beyond these central developments, several related phenomena illustrated the broader implications of elastocapillarity, including droplet durotaxis~\cite{10.1073/pnas.1307122110}, the inverted Cheerios effect~\cite{10.1073/pnas.1601411113}, and accelerated condensation on soft substrates~\cite{10.1021/la903996j,10.1103/physrevlett.134.188204}. Most of these early studies treated their elastomeric substrates as effectively single-phase viscoelastic continua, despite the known presence of uncrosslinked oligomers and free solvent fractions in many silicone gels. This perspective of an ``inert'' viscoelastic behavior began to change with experiments demonstrating that phase separation and solvent migration near contact lines can cloak droplets and alters contact-line dynamics~\cite{10.1039/c7sm00447h}.

\vspace{1em}
\textbf{Toward quantitative understanding} \hspace{0.3cm}
In recent years, the focus shifted from identifying elastowetting phenomena toward developing quantitatively predictive descriptions of coupled liquid-solid dynamics. Fully coupled finite-element approaches simultaneously accounting for capillarity, viscoelastic stresses, and liquid flow enabled direct simulations of moving contact lines on deformable substrates~\cite{10.1002/nme.6567, 10.1209/0295-5075/ac6ca6}, see also Sections~\ref{sec:Peschka} and \ref{sec:Mokbel_Aland}. These models reproduced experimentally observed stick-slip dynamics and clarified how liquid viscous stresses, viscoelastic ridge rotation, and substrate memory jointly govern the transition from steady to intermittent motion.

Several studies further established thermodynamically consistent continuum formulations for soft wetting, yielding efficient lubrication-type simulations that preserve the phenomenology over wide parameter ranges~\cite{10.1039/D1SM01032H}, including stick-slip motion~\cite{HBST2026}, see also Section~\ref{sec:Voss_Thiele}. Complementary asymptotic and lubrication analyses connected microscopic viscous flow near the contact line to mesoscale substrate deformation~\cite{10.1039/d3sm00136a}. More recent calculations derived explicit expressions for viscoelastic dissipation including nonlinear ridge deformations and finite-strain effects, thereby establishing a more direct link between ridge mechanics and macroscopic spreading dynamics~\cite{10.1140/epje/s10189-025-00536-w} (see also Section~\ref{sec:Snoeijer_Andreotti_Karpitschka}). Simulations incorporating strain-dependent surface stresses (the ``Shuttleworth-Effect''~\cite{10.1088/0370-1298/63/5/302}) predict qualitative modifications to ridge geometries and force balances~\cite{10.1098/rspa.2022.0132} (cf. Section~\ref{sec:Snoeijer_Andreotti_Karpitschka}). Together, these works established soft wetting as a genuinely coupled interfacial transport problem involving hydrodynamics, elasticity, rheology, and surface thermodynamics across multiple scales.

\begin{figure}[h]
    \centering
    \includegraphics[width=\linewidth]{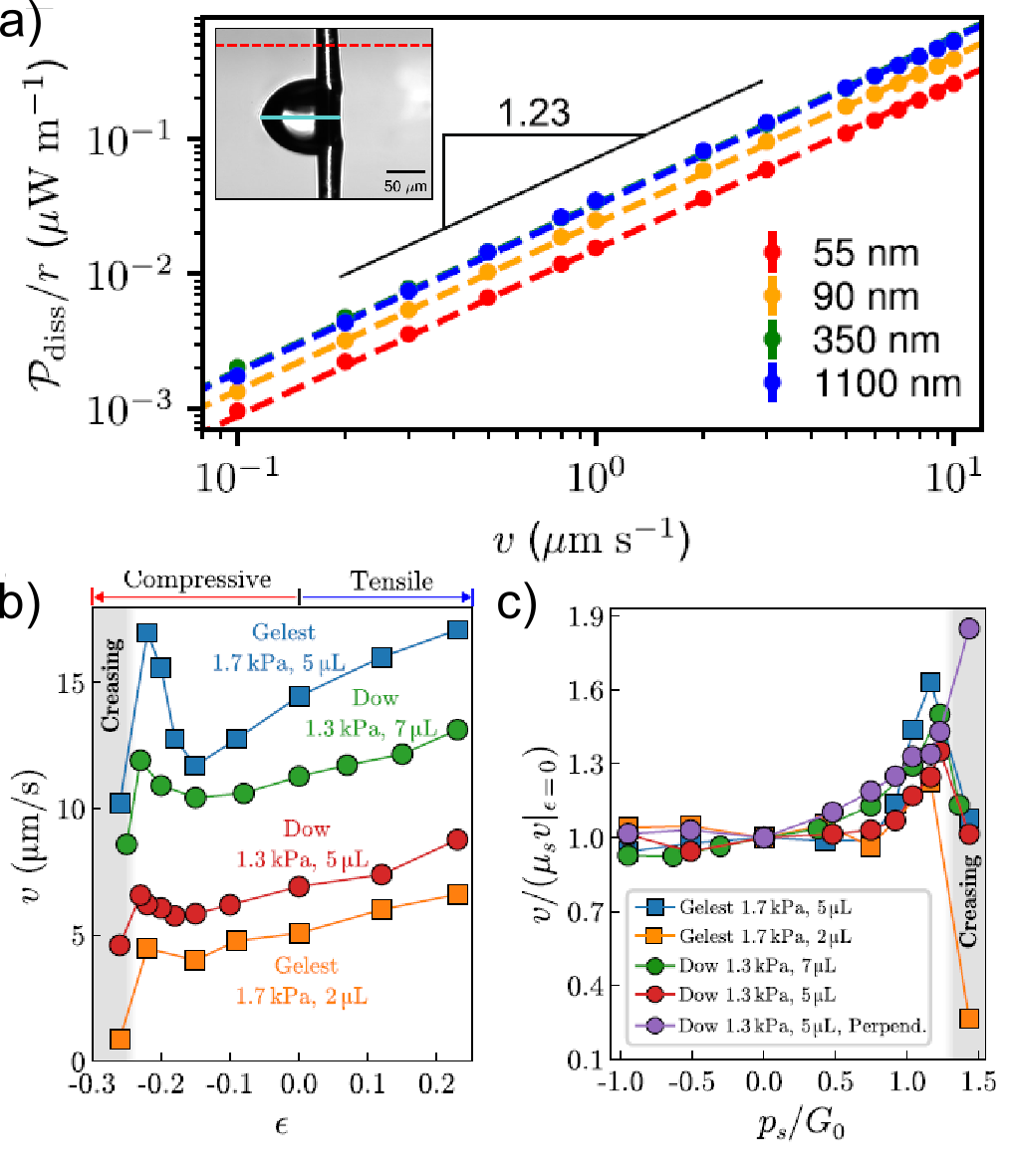}
    \caption{(a)~Direct measurement of dissipation rate on truly elastomeric layers, following a power law that corresponds to the relaxation spectrum of the material and a height-dependent prefactor. Reproduced from~\cite{10.1038/s41467-022-31910-3} under CC-BY license. (b)~Speed of droplets sliding under gravity across various gels under pre-strain, with a pronounced acceleration under compression. c)~Collapse of sliding speeds upon rescaling with incremental elasticity response and plotting against solid pressure, indicating the relevance of osmotic/poroelastic effects. (b) and (c) reproduced from~\cite{10.1103/physrevlett.134.184001} under CC-BY license.}
    \label{fig:elw:fig2}
\end{figure}

An important recent development concerns the realization that many soft wetting experiments cannot be fully understood within the framework of ideal viscoelastocapillary solids. Since the recognition of phase separation near contact lines~\cite{10.1039/c7sm00447h}, increasing attention has focused on the role of extractable oligomers and poroelastic transport. A key step toward disentangling intrinsic elastowetting from poroelastic effects was the development of ultrathin elastomer films that could be thoroughly extracted without introducing surface corrugations~\cite{10.1038/s41467-022-31910-3} (Fig.~\ref{fig:elw:fig2}). These systems established an important reference case for “ideal” elastowetting.

At the same time, experiments on ultrasoft ``native'' gels (i.e., non-extracted but neither swollen further with low molecular weight solvents) revealed clear departures from conventional elastocapillary scaling laws. High-resolution shadowgraphy measurements showed that ridge geometries and dynamics could no longer be consistently interpreted using elastocapillary scaling with constant solid surface tension and constant solid modulus~\cite{10.1103/PhysRevE.108.024611}. While these observations strongly suggested an additional physical mechanism related to the multiphase nature of the substrate, no quantitative framework was yet available.

Further indications for poroelastic effects emerged from experiments on prestretched substrates containing only the ``native'' fluid fraction. Smith-Mannschott et al. observed that uniaxial prestretch breaks the symmetry of wetting ridges beneath static droplets and leads to anisotropic droplet mobility~\cite{10.1103/PhysRevLett.126.158004}. These observations were interpreted in terms of strain-dependent solid surface tension: a stretch-induced increase of surface tension would flatten the wetting ridge and hence lower dissipation (Eq.~\ref{eq:v_ell}). Chao et al. extended this picture to both tensile and compressive prestresses while performing quantitative measurements of droplet sliding dynamics~\cite{10.1103/physrevlett.134.184001}. Most observations could be rationalized with constant solid surface tension, using incremental elasticity, i.e. infinitesimal deformations around a state of finite pre-stretch. Yet, a pronounced acceleration of droplet motion under compressive pre-stresses remained unexplainable within purely elastic or Shuttleworth-type descriptions (Fig.~\ref{fig:elw:fig2}). The data instead collapsed when plotted against solid pressure after scaling out incremental elasticity, suggesting that pressure-dependent solvent redistribution or poroelastic phase separation may strongly influence contact-line mobility. While a direct visualization of extraction or poroelastic transport for natively swollen gels remains elusive, systematic deviations from the predictions of ideal elastowetting theory in these works suggest the importance of poroelastic effects for a quantitative understanding of soft wetting. Additional indications for contact-line induced phase separation on natively swollen gels were later obtained using AFM-based measurements in combination with a lift-off technique to separate droplets from glassy substrates~\cite{10.1038/s41598-025-30195-y}.

Direct evidence for poroelastic processes near wetting ridges on artificially swollen gels emerged recently. Confocal microscopy of separately stained solid and liquid phases visualized local phase separation at the ridge tip and demonstrated that capillary tractions can induce solvent-rich regions near the contact line~\cite{10.1038/s43246-021-00125-2,10.1103/physrevresearch.6.033210}. Similar experiments with moving contact lines later showed that the size of the extracted liquid region decreases with increasing contact-line velocity~\cite{10.1103/PhysRevLett.130.058205}. A phenomenological advection-diffusion model captured the main scaling behavior and provided one of the first dynamic descriptions of solvent redistribution during soft wetting.

Analytical progress was achieved by extending the classical nonlinear corner solutions of Sing and Pipkin to poroelastic wetting ridges~\cite{10.1103/PhysRevLett.130.228201}, also see Section~\ref{sec:Snoeijer_Andreotti_Karpitschka}. This analysis provided a full non-linear treatment of the swelling singularity at sharp corners~\cite{10.1039/c7sm01757j}: Due to a logarithmically singular solid pressure, acute corners swell indefinitely unless some regularization like finite extensibility or topological transitions like osmocapillary phase separation~\cite{10.1016/j.eml.2016.02.001} are involved. While the relaxation of solid stress upon phase separation remains unaccessible to analytical theory, these works established an important mathematical framework for coupling nonlinear elasticity and poroelastic transport in corner geometries.

\begin{figure}[h]
    \centering
    \includegraphics[width=\linewidth]{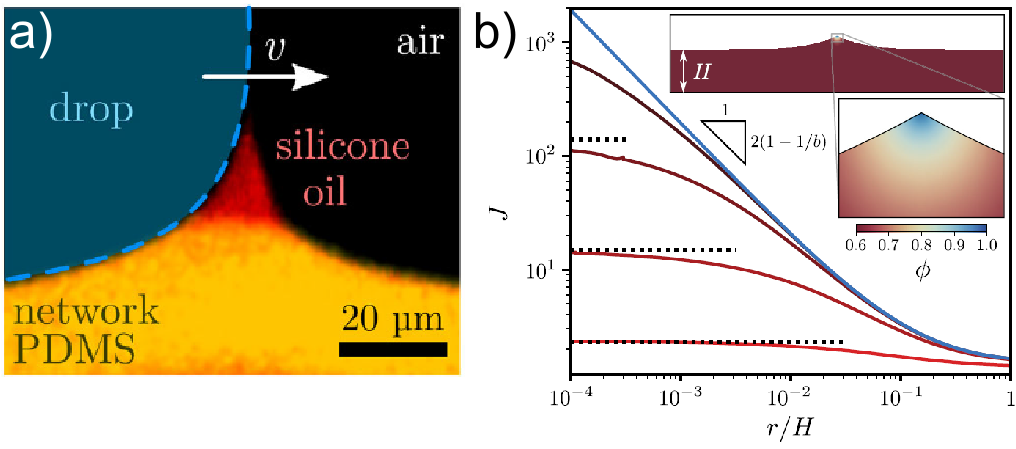}
    \caption{(a)~Direct visualization of osmocapillary phase separation under a moving contact line by confocal microscopy. Reproduced from~\cite{10.1103/PhysRevLett.130.058205} under CC-BY license. (b)~Finite strain asymptotic and numerical results for swelling at wetting ridge tips. Indefinite swelling ($J\rightarrow\infty$) can be regularized by finite extensibility of the elastic network. Reproduced from~\cite{10.1103/PhysRevLett.130.228201} under CC-BY license.}
    \label{fig:elw:fig3}
\end{figure}

Several related studies addressed aspects of transport and deformation relevant for adaptive wetting phenomena, including continuum modeling motivated by biophysical systems~\cite{10.1007/s00466-024-02536-7}, deformation induced by imbibition into nanoporous materials~\cite{10.1073/pnas.2318386121}, and droplets interacting with porous substrates~\cite{10.1103/PhysRevFluids.10.014003}  (also see Section~\ref{sec:Kubochkin_Gambaryan-Roisman}). Experiments on volatile mixtures interacting with textured surfaces further highlighted how evaporation, imbibition, and compositional transport couple to wetting dynamics even in comparatively simple model systems~\cite{10.1073/pnas.2519761122}. Together, these developments broadened the field from elastocapillarity toward a coupled transport problem involving mechanics, solvent migration, phase separation, and nonequilibrium thermodynamics.

\vspace{1em}
\textbf{Outlook} \hspace{0.3cm}
A central challenge for future research is the development of predictive continuum frameworks capable of describing wetting on genuinely multiphase adaptive substrates (see Sections~\ref{sec:Kummer_Miao}, \ref{sec:Peschka}, \ref{sec:Voss_Thiele}, \ref{sec:Grawitter_Stark} and~\ref{sec:Mokbel_Aland}). Existing models still treat many relevant processes only in isolation, and a unified description simultaneously accounting for multiple liquid and solid phases, capillary and osmotic driving forces, solvent transport, viscoelastic deformation, and interfacial thermodynamics is still lacking. Equally important will be numerical schemes capable of handling topological transitions such as oil-skirt formation, extraction layers, and phase-separated regions both inside and on top of deformable substrates, while keeping the separation of scales in such problems accessible.

At the same time, future progress will likely require a balance between increasingly realistic multiphysics descriptions and the continued development of simplified canonical model systems. Much of the current understanding of soft wetting is based on PDMS-based elastomers, whose tunable mechanics and optical accessibility have made them highly successful experimental platforms. Yet these systems also illustrate the limitations of current approaches: multiphase composition, solvent migration, and poorly defined surface thermodynamics~\cite{10.1103/8msx-l8s7} complicate the interpretation of experiments and often obscure which observations are generic and which are material-specific. Extending soft wetting studies toward alternative gel systems, hydrogels, swollen polymer networks, or deliberately structured composite materials could therefore help disentangle fundamental elastocapillary mechanisms from constitutive details of individual materials.

This issue is particularly apparent in the ongoing debate surrounding the existence and magnitude of Shuttleworth effects in soft elastomers. Despite extensive theoretical and experimental work, it remains unresolved whether the surface stress of PDMS-based materials exhibits substantial strain dependence under typical wetting conditions. One promising strategy may therefore be to investigate systems deliberately designed to display strain-dependent surface energetics, for example through thin skin layers or structured surface networks. Such systems could establish clear experimental fingerprints of Shuttleworth elasticity and thereby help distinguish genuine surface constitutive effects from poroelastic transport phenomena or nonlinear bulk elasticity.

Progress in this direction will also require substantially improved characterization of material properties. Constitutive descriptions of poroelastic multiphase media involve a large number of coupled parameters, including elastic moduli, permeabilities, osmotic compressibilities, surface stresses, solvent-network interaction energies, and transport coefficients. Developing standardized characterization protocols and experimentally accessible reduced parameter groups therefore represents an important prerequisite for quantitatively predictive theories.

Beyond continuum descriptions, many open questions increasingly connect soft wetting to statistical mechanics, polymer physics, and nonequilibrium thermodynamics. Important examples include the microscopic origin of solid surface stresses, the molecular mechanisms governing solvent extraction and phase separation near contact lines, and the relation between polymer architecture, crosslinking, and contact-line mobility. Bridging these microscopic processes to coarse-grained continuum models will likely require closer interaction between continuum mechanics, soft condensed matter physics, and molecular simulation communities (see Sections~\ref{sec:Sega} and~\ref{sec:Voss_Thiele}).

Finally, further advances in visualization techniques offer major opportunities. Although recent optical, x-ray, and AFM-based approaches have greatly improved spatial resolution, the coupled dynamics of ridge formation, solvent redistribution, and phase separation remain only partially resolved in space and time. Measurements simultaneously probing mechanics, composition, and transport near moving contact lines would provide critical insight into the dynamics of extracted phases and their influence on droplet mobility. Recent work points toward the possibility of deliberately manipulating wetting and transport through adaptive substrate topographies~\cite{10.1073/pnas.2600758123}. Such approaches may ultimately transform soft wetting from an observed phenomenon into an actively tunable transport mechanism.


\vspace{1em}
\textbf{Acknowledgments} \hspace{0.3cm} 
We thank Sebastian Aland, Lukas Hauer, Doris Vollmer, Hans-Jürgen Butt, Uwe Thiele, Kari Dalnoki-Veress and Jacco H.~Snoeijer for helpful discussions. This work was funded by the German Research Foundation (DFG) within the priority program SPP 2171 (Grant No.\ 422877263)


\section{The elastic singularity of soft wetting}
\label{sec:Snoeijer_Andreotti_Karpitschka}
Jacco H. Snoeijer\textsuperscript{1}, Bruno Andreotti\textsuperscript{2} and Stefan Karpitschka\textsuperscript{3}\\
\textit{\textsuperscript{1}Physics of Fluids Group, Faculty of Science and Technology, University of Twente}\\
\textit{\textsuperscript{2}Laboratoire de Physique de l'ENS, UMR 8550 \'Ecole Normale Sup\'erieure -- CNRS -- Universit{\'e}~de~Paris -- Sorbonne~Universit{\'e}}\\
\textit{\textsuperscript{3}Department of Physics, University of Konstanz}\\

\vspace{1em}
\textbf{Introduction} \hspace{0.3cm}
The continuum description of a liquid drop on a soft substrate involves an elastic singularity that emerges at the contact line, also cf.~Section \ref{sec:Saiseau_Karpitschka}. As is already appreciated in the early works of Shanahan and Carr\'e  \cite{10.1021/la00018a004, 10.1038/379432a0}, the liquid-vapor interface exerts a highly localized traction to the substrate that, for macroscopic drops, can be modelled by a line-load. In the theory of linear elasticity, such a line-load is balanced by a $1/r$ singularity of stress ($r$ measuring the distance to the contact line), which predicts an unphysical infinite displacement of the surface as $\sim \ln r$. The introduction of surface tension of the solid offers a regularization: the substrate deforms into a ``corner" or ``wedge" with a perfectly sharp angle $\theta_\mathrm{S}$ at the tip [Fig.~\subref{fig:elw:fig1}{(b)}], as is confirmed experimentally. 

Still, the appearance of a sharp corner leads to a diverging stress. The nature of the stress singularity in the substrate is of key importance for the selection of the contact angles. Any stress singularity that is weaker than $1/r$ implies that elasticity does not contribute to counterbalancing the line-load at the contact line; in which case the local balance at the contact line only involves capillary forces (leading to Neumann's angles). Most of the early theoretical progress on this problem is based on small deformation theory\reviewchange{~\cite{10.1146/annurev-conmatphys-031016-025326,10.1146/annurev-fluid-010719-060147}}. In experiments, however, deformations below the contact line do not remain small and there is no guarantee that the predicted stress is correct. In consequence, the selection of the corner angles \reviewchange{has become} the subject of debate \cite{10.1038/s41467-017-00636-y,10.1103/PhysRevLett.122.248004,10.1146/annurev-fluid-010719-060147}. 

The issue \reviewchange{is by now} successfully resolved through the application of exact self-similar solutions that describe the stress singularity at the contact line~\cite{PhysRevX.10.031067,10.1103/PhysRevLett.130.228201}. Indeed, singularities generically exhibit a scale-free structure that can be captured by similarity solutions \cite{EggersFontelos2015}. The elastic ``corner" solutions presented below are not restricted to small deformations and have been validated in finite element simulations, where they capture the asymptotic behavior near the contact line. Here we briefly review these \reviewchange{mathematical} solutions for elastic, viscoelastic and poroelastic substrates. 

\begin{figure}[h]
    \centering
    \includegraphics[width=\linewidth]{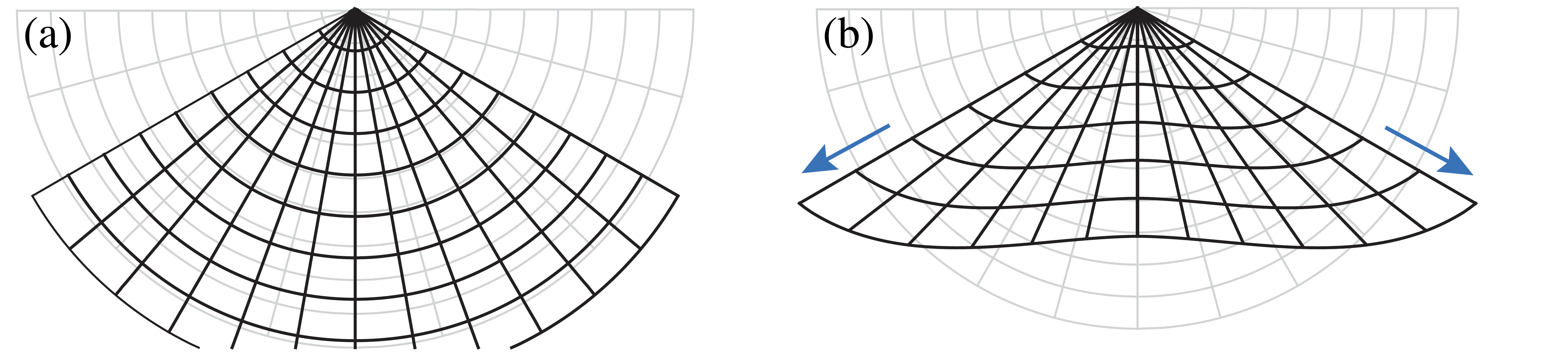}
    \caption{(a)~The mapping \eqref{eq:mapping} deforms a semi-infinite flat substrate [grey lines representing $(R,\Phi)$] into a corner of angle $\theta_\mathrm{S}$ [dark lines representing $(r,\varphi)$]. (b)~The mapping can be generalized to include shear at the free surface. Reproduced from~\cite{PhysRevX.10.031067} under CC-BY license.
    }
    \label{fig:jacco:fig1}
\end{figure}

\vspace{1em}
\textbf{Elastic corner} \hspace{0.3cm}
The classical work by Sing and Pipkin \cite{Singh1965} provides exact incompressible, large deformation corner solutions that are valid for any elastic solid. This two-dimensional mapping is illustrated in Fig.~\subref{fig:jacco:fig1}{(a)}, that reveals the azimuthal compression of circular grid lines. The circular segments that span an angle of $\pi$ in the substrate's reference state are reduced by a factor $\theta_\mathrm{S}/\pi$, so that the substrate is folded to an angle $\theta_\mathrm{S}$. To ensure incompressiblity, the area enclosed by the circles must be conserved, leading to an increase of the circle radii by a factor $\sqrt{\pi/\theta_\mathrm{S}}$. This two-dimensional mapping is described by

\begin{equation}\label{eq:mapping}
\varphi = \frac{\theta_\mathrm{S}}{\pi} \, \Phi, \quad  r= \sqrt{\frac{\pi}{\theta_\mathrm{S}}}\, R,
\end{equation}
where the polar coordinates of the reference configuration $(R,\Phi)$, are mapped onto those of the current configuration $(r,\varphi)$. Somewhat unexpectedly, even though this mapping produces a sharp corner, the strain field is homogeneous and material elements are only compressed/stretched by a modest factor $\sqrt{\theta_\mathrm{S}/\pi}$. 

Solving for the mechanical stress $\sigma$ in this elastic corner, the emerging singularity is of the form 

\begin{equation}
\sigma \sim G \ln r,
\end{equation}
\reviewchange{with the substrate shear modulus $G$.} The prefactor of this law can be computed exactly, but depends on the \reviewchange{constitutive elastic relation for the substrate at large deformations}. For a neo-Hookean solid, for example, the prefactor reads $\frac{\theta_\mathrm{S}}{\pi}-\frac{\pi}{\theta_\mathrm{S}}$ and thus follows from the solid angle. The mapping \eqref{eq:mapping} has been extended to include a $\varphi$-dependence~\cite{PhysRevX.10.031067}, an example of which is shown in Fig.~\subref{fig:jacco:fig1}{(b)}. These new solutions generate shear at the free surface and can describe materials that exhibit a surface elasticity (i.e. the Shuttleworth effect~\cite{10.1088/0370-1298/63/5/302,10.1146/annurev-fluid-010719-060147}\reviewchange{, see Section~\ref{sec:Saiseau_Karpitschka}}). Yet, the logarithmic form of the stress singularity is robust, as \reviewchange{is} confirmed in finite element simulations of drops on elastic substrates~\cite{PhysRevX.10.031067}. These simulations also \reviewchange{reveal} that $\theta_\mathrm{S}$ is determined only by capillary forces and satisfies Neumann's law~\cite{PhysRevX.10.031067,10.1098/rspa.2022.0132}. Indeed, the logarithmic elastic singularity is weaker than $1/r$ and thereby does not affect the selection of the corner angles.  

\vspace{1em}
\textbf{Viscoelastic corner} \hspace{0.3cm}
The results can be extended to moving contact lines in the presence of substrate viscoelasticity~\cite{10.1140/epje/s10189-025-00536-w}. Inspired by~\cite{10.1021/la9604700}, one can compute the dissipation by a translation of the contact line at constant velocity, which leads to ``viscoelastic braking" \cite{10.1038/379432a0}. Since it turns out that also the viscoelastic stress singularity is weaker than $1/r$, and its amplitude increases smoothly with speed, moving contact lines can be treated as a small-speed perturbation to the non-linear corner solution. In this approach, the deformation dynamics is prescribed by the mapping \eqref{eq:mapping} that moves along with the translated contact line, while the stress response is slaved by the material's stress relaxation function. 

\begin{figure}[h]
    \centering
    \includegraphics[width=\linewidth]{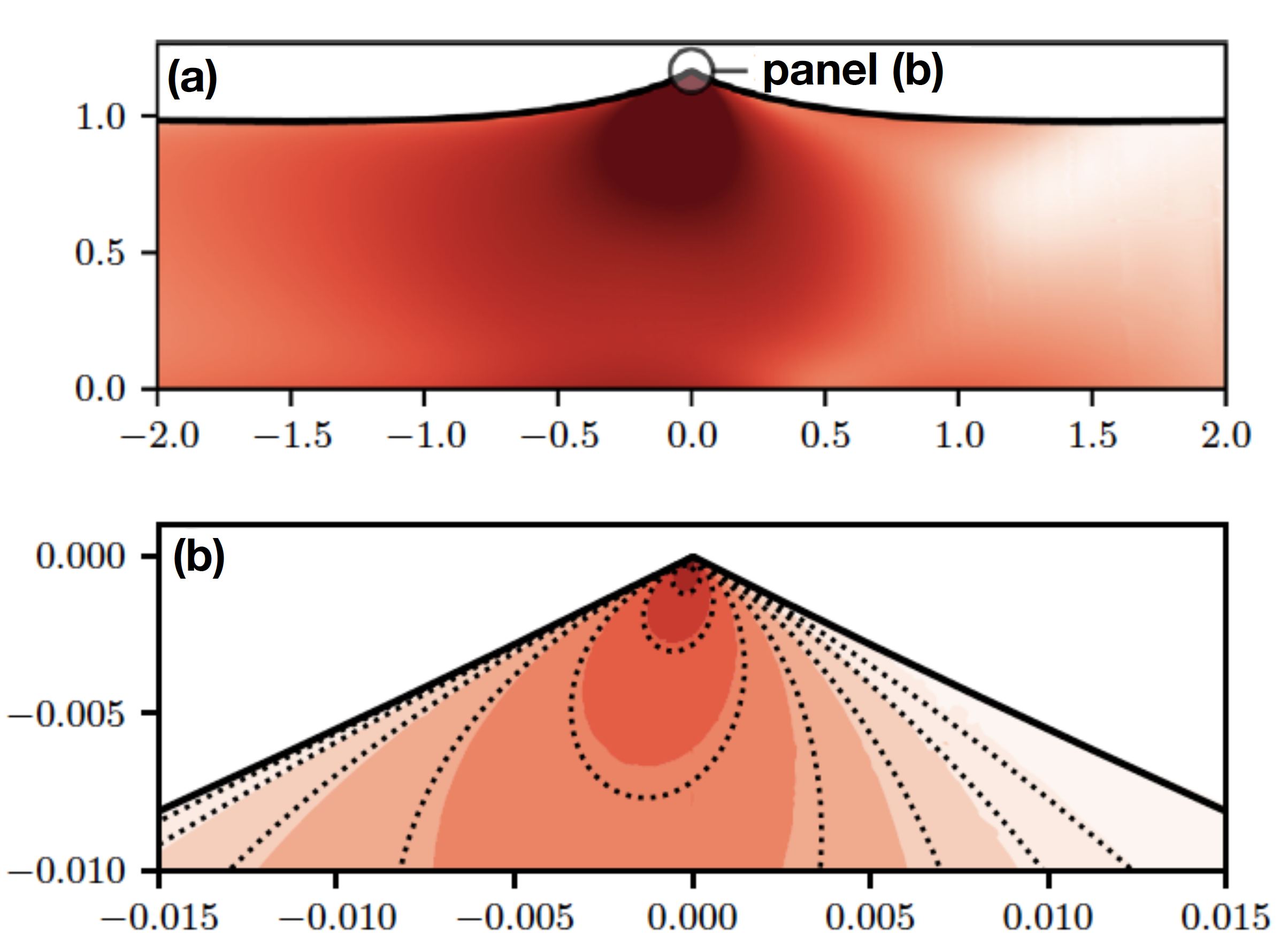}
    \caption{a)~Color map of the dissipation density below a moving contact line. Dissipation is strongest near the contact line. b)~Zoom of the contact line region, where numerical data (colors) are compared to the exact solution (dotted lines). \reviewchange{Reproduced with permission from~\cite{10.1140/epje/s10189-025-00536-w}. Copyright Springer Nature.}}
    \label{fig:jacco:fig2}
\end{figure}

The resulting dissipation pattern can be computed analytically for a power-law rheology (Chasset-Thirion model), and is compared to numerical simulations in Fig.~\ref{fig:jacco:fig2}~\cite{10.1140/epje/s10189-025-00536-w}. The dissipation is largest near the contact line where the rate of deformation is largest. The dissipation per unit substrate area diverges as $\sim 1/r^{n+1}$, where $n$ is the rheological exponent of the Chasset-Thirion rheology~\cite{10.1021/la9604700}. The rheological exponent falls in the range $0 < n < 1$, for which case the total dissipation (integrated over the area) is integrable, ensuring that dissipation remains bounded. The exact solution further reveals that the viscoelastic stress $\sigma \sim 1/r^n$, with the prefactor depending on $\theta_\mathrm{S}$. These findings are in line with small deformation viscoelastic theory, which is recovered in the limit where $\theta_\mathrm{S}\to \pi$. The conclusion is that, once again, the stress singularity is weaker than $1/r$. 

\vspace{1em}
\textbf{Poroelastic corner} \hspace{0.3cm}
Finally, we address how the stress changes when accounting for compressibility. This is of particular importance for poroelastic materials that swell by a solvent. The associated similarity solution is a generalization of \eqref{eq:mapping} in which a nontrivial radial dependence $r(R)$ accommodates swelling~\cite{10.1103/PhysRevLett.130.228201}. Indeed, for the convex corners below contact lines, a strong tensile stress leads to an aspiration of solvent towards the contact line, as shown in Fig.~\subref{fig:elw:fig3}{(b)}. For a neo-Hookean solid, this corner solution leads to finite displacements but to a diverging  swelling ratio $J\sim 1/r^a$, where $a=2(\pi/\theta_\mathrm{S} -1)$. This unphysical behavior has been associated to osmocapillary phase separation in soft wetting \cite{10.1103/physrevresearch.6.033210,10.1103/PhysRevLett.130.058205}. It can also be resolved by introducing a finite extensibility, which leads to a finite swelling near the contact line [Fig.~\subref{fig:elw:fig3}{(b)}]. The stress singularity in this case becomes $\sigma \sim 1/r^b$, with $b=1-(\theta_\mathrm{S}/\pi)^2$, which, once again, is weaker than the $1/r$ singularity.

\vspace{1em}
\textbf{Outlook} \hspace{0.3cm}
The nature of the singularities that appear inside a soft substrate can be resolved analytically using similarity solutions to the underlying continuum models. In all cases discussed above, the emerging stress singularities turn out to be weaker than $1/r$. The immediate, important consequence is that the corner angle is determined solely by capillarity, not by substrate (poro/visco)elastic stress. An accurate measurement of the contact angles therefore provides direct information of the surface tensions, offering a valuable experimental tool \cite{10.1038/s41467-017-00636-y}. Such measurements can be challenging, however, since by Laplace's law the diverging stress leads to highly curved interfaces. A key open question for the field, however, is to what extent the continuum models are reliable for experimental soft matter systems; in particular at small scales where stress and deformation become significant.


\vspace{1em}
\textbf{Acknowledgments} \hspace{0.3cm} 
This work was funded by the German Research Foundation (DFG) within the priority program SPP 2171 (Grant No.\ 422913191).


\section{Numerical methods for dynamic wetting}
\label{sec:Kummer_Miao}
Florian Kummer and Chen Miao \\
\textit{Fluid Dynamics, Mechanical Engineering, Technical University of Darmstadt}\\

\textbf{Introduction to simulation of two-phase flows} \hspace{0.3cm}
\reviewchange{Wetting dynamics involves both two-phase aspects, i.e., the liquid-gas interface away from the substrate, and three-phase aspects at the moving contact line, where the liquid, gas and solid phases meet; throughout this section, we use “fluid” generically for either liquid or gas. In the following, we discuss numerical advances for both aspects, see also, e.g., \cite{10.1103/RevModPhys.81.739,10.1146/annurev-fluid-011212-140734,10.1146/annurev-fluid-010719-060147,10.1146/annurev-fluid-122316-050130,10.1021/acs.langmuir.8b01783} for general reviews of wetting phenomena.}
With regard to the physical modeling of two-phase Newtonian fluids, 
the Navier-Stokes equations, in combination with jump conditions at the fluid interface, 
represent a widely accepted model, c.f. \cite{10.1007/978-3-662-06402-3}, Chapter 3.
This is, however, not the case for wetting dynamics, where a large variety of models exist, 
which are also often formulated in different ways.
A comprehensive review can be found e.g., 
in the work of Karim \cite{10.1063/5.0102028}.

From a high-level perspective, a numerical method for two-phase or multi-phase flows, 
consists first of a flow solver capable of handling surface tension as well as variations in the fluid properties across the interface,
either regularizing the jumps at the interface 
(see e.g., the works of
Sussmann et.~al. \cite{10.1006/jcph.1998.6106}, 
Olsson and Kreiss \cite{10.1016/j.jcp.2005.04.007} or
Hermann \cite{10.1615/AtomizSpr.2011002760})
or by an enrichment of the solution space to account for the jumps
(see e.g., the works of Groß and Reusken \cite{10.1016/j.jcp.2006.12.021}, 
Fries \cite{10.1002/fld.1901},
Bastian and Engwer \cite{10.1002/nme.2631},
Heimann et al. \cite{10.1002/fld.3653} and
 Kummer \cite{10.1002/nme.5288}).
The second component is a method for tracking the fluid interface.
A large fraction of the literature on numerical methods falls into the category of 
either phase-field, level-set or volume-of-fluid methods;
A common property of these methods is that they define a scalar field $\varphi(t, \vec{x})$, 
which is employed to track the fluid phases, resp., the fluid\reviewchange{-fluid} interface.
\reviewchange{Fluid properties $\rho$} are then defined as functions of $\varphi$,
e.g., for a phase field or a conserved level-set method with $-1 \leq \varphi \leq +1$
as $\rho(\varphi) = \rho_1 (1 + \varphi)/2 + \rho_2 (1-\varphi)/2$.
For an enriched, aka. sharp-interface method, this relation is a step function, 
i.e., $\rho(\varphi) = \rho_1 H(\varphi) + \rho_2 (1-H(\varphi))$, where $H(-)$ is the Heaviside function.
Any smooth- or sharp-interface flow solver then has to be constructed in a way to be able to handle 
these variations in fluid properties. 
Furthermore, the surface tension force at the interface has to be handled appropriately.

\reviewchange{A general challenge} for numerical methods 
incorporating
hydrodynamic models of wetting dynamics is imposed by the multiscale nature of the problem.
This relates to hydrodynamic effects in the meso- and microscopic regime, 
e.g., viscous bending \reviewchange{of the free surface} in the vicinity of the moving contact line or precursor films.
While such effects can be captured by the Navier-Stokes equations, the length scale at which they occur 
makes it computationally infeasible 
-- at least, for practical 3D simulations -- 
to resolve them in a direct numerical simulation which should capture an entire droplet at the macroscale.

A comprehensive review of numerical methods 
for simulating wetting dynamics is beyond \reviewchange{our scope due }to the large variety of physical models which are often formulated in very different ways,
and to the best of our knowledge, no unified framework does exist.
Hence, \reviewchange{here we focus on} two widely used classes of methods:
First, methods which integrate a contact line model of the Cox-Voinov type, into volume-of-fluid methods;
Second, finite element methods which use the Generalized Navier Boundary Condition (GNBC).
Further noteworthy approaches to simulate wetting dynamics include
interface formation models, c.f., the work of Sprittles and Shikhmurzaev \cite{10.1002/fld.2603}.

\vspace{1em}
\textbf{Three-phase contact lines for finite volume methods} \hspace{0.3cm} A large variety of contact line \reviewchange{models}, 
which are often categorized as Cox-Voinov-type (Cox \cite{10.1017/S0022112086000332}, Voinov \cite{10.1007/BF01012963}, \reviewchange{ cf.~Eqs.~(\ref{eq:standard_cox_voinov}) and (\ref{eq:cox})}), 
establish a relation between the \reviewchange{dynamic contact angle $\theta_\mathrm{d}$} and the contact line velocity \reviewchange{$v_\mathrm{cl}$}, i.e, an equation of the form
\begin{equation}
   \reviewchange{\theta_\mathrm{d}} = q(\reviewchange{v_\mathrm{cl}}).
   \label{eq:CoxVoinov}
\end{equation}
Such a functional relation could be derived, e.g., from an asymptotic analysis, as in the work of Cox \cite{10.1017/S0022112086000332},
or from experimental observations \cite{10.1016/0021-9797(75)90225-8}.
Apart from an efficient numerical evaluation of  \reviewchange{the function $q(v_\mathrm{cl})$} 
there remains the question of where to integrate this contact line boundary condition in the numerical method. \reviewchange{With respect to the integration into a numerical method, }the conceptual challenge of Cox-Voinov type models is that they only provide values exactly at the contact line and nowhere else.
\reviewchange{Such a value for $\theta_\mathrm{d}$ at the contact line must then be incorporated} into the boundary condition 
that the solver applies in the numerical cell which contains the contact line.
Thus, the resulting method is very often mesh-dependent.

Furthermore, there exists the well-known contradiction between movement of the contact line and the no-slip condition.
\reviewchange{Huh and Scriven \cite{10.1016/0021-9797_71_90188-3} already vividly point this out in 1971}
with the phrase: ``not even Herakles could sink a solid if the physical model were entirely valid, which it is not''.
Indeed, a no-slip condition at the contact line leads to singularities in the shear stress and the pressure of shape $1/r$, where $r$ is the distance from the contact line.
Therefore, \reviewchange{tangential liquid motion,~i.e., slip, must be allowed} for the contact line to be able to move \cite{10.1007/BF01012963,10.1017/S0022112086000332}.

In the context of finite volume methods, which use a volume-of-fluid (VOF) interface tracking approach \cite{10.1016/0021-9991_81_90145-5},
typically with a piecewise linear interface construction (PLIC-VOF),
there exists a large variety of works, \reviewchange{going back to} Renardy et al. \cite{10.1006/jcph.2001.6785},
where the form $\reviewchange{\theta_\mathrm{d} = q(v_\mathrm{cl}})$ is used.
Here, \reviewchange{$\theta_\mathrm{d}$} computed from the slip velocity is applied in the PLIC reconstruction,
and used to modify the interface normal vector and the curvature at the wall, in order to impose a contact line force. Further examples of such works are, e.g., those of
Afkhami and Bussmann \cite{10.1002/fld.1651,10.1002/fld.1974},
Afkhami et al. \cite{10.1016/j.jcp.2009.04.027} and
Fath and Bothe \cite{10.1016/j.ijmultiphaseflow.2015.08.018}.

\vspace{1em}
\textbf{The Generalized Navier Boundary Condition for sharp interface formulations}\hspace{0.3cm}  The so-called Generalized Navier Boundary Condition (GNBC), 
originally proposed by Qian et al. \cite{10.1103/PhysRevE.68.016306,10.1017/S0022112006001935},
is formulated as slip boundary condition with friction for the tangential velocity at the wall,
\begin{align}
            \vec{v} \cdot \vec{n}_\mathrm{w} & = 0,  
    \label{eq:GNBC-normal} \\
    \reviewchange{\eta \underline{P}_\mathrm{w}\cdot \left[ \nab \vec{v} + (\nab \vec{v})^\mathrm{T}\right]\cdot \vec{n}_\mathrm{w} }&  \reviewchange{= - \beta_\mathrm{s}\underline{P}_\mathrm{w} \cdot\vec{v}},
    \label{eq:GNBC-slip} 
\end{align}
\reviewchange{where $\vec{v}$ is the liquid velocity, $\vec{n}_\mathrm{w}$ is the wall normal, $\eta$ is the dynamic viscosity of the fluid,
$\underline{P}_\mathrm{w} = \underline{I} - \vec{n}_\mathrm{w}\vec{n}_\mathrm{w}$ is the projection operator onto the wall-tangential plane with the unit matrix $\underline{I}$ and the dyadic product $\vec{n}_\mathrm{w}\vec{n}_\mathrm{w}$, and $\beta_\mathrm{s}$ is a slip coefficient.}
For $\beta_\mathrm{s} = 0$, this reduces to a free-slip condition, while $\beta_\mathrm{s} \rightarrow \infty$ corresponds to a no-slip condition. At the contact line, the GNBC enforces a balance of forces in wall-tangential direction, which can be expressed as
\begin{equation}
    \gamma \reviewchange{(\cos \theta_\mathrm{eq} - \cos \theta_\mathrm{d})} \vec{n}_\mathrm{L} = \beta_\mathrm{L} \reviewchange{v_\mathrm{cl}} \vec{n}_\mathrm{L},  
    \label{eq:GNBC}
\end{equation}
\reviewchange{where $\gamma$ is the surface tension,
 $\theta_\mathrm{eq}$ is the equilibrium contact angle,}
$\vec{n}_\mathrm{L}$ is the contact line normal (which is determined by being normal to the contact line and tangential to the wall) 
and $\beta_\mathrm{L}$ is a slip coefficient at the contact line.
\reviewchange{In the context of sharp interface methods, Reusken et al. \cite{10.1002/fld.4349} first implement the GNBC for a finite element method.
This is later extended to high-order extended discontinuous Galerkin methods by Smuda and Kummer \cite{10.1002/fld.5016}.}

For $\beta_\mathrm{L} > 0$, the contact line condition \eqref{eq:GNBC} could obviously be rewritten in the form $\reviewchange{\theta_\mathrm{d}} = q(\reviewchange{v_\mathrm{cl}})$.
However, this algebraic similarity should not be confused with the numerical role 
of Cox-Voinov type laws in VOF methods: in sharp-interface formulations, 
$\reviewchange{\theta_\mathrm{d}}$ is part of the resolved interface geometry 
-- and as such, can be directly evaluated at the contact line --
and \eqref{eq:GNBC} enters as a contact-line force balance.
In contrast, in VOF methods as described in the previous section,
the dynamic angle is typically used as a closure to define 
an apparent contact angle in the contact-line cell.

Indeed, the GNBC has also been demonstrated to work for $\beta_\mathrm{L} = 0$,
where it obviously cannot be rewritten in the Cox-Voinov-form (c.f. Reusken et al. \cite{10.1002/fld.4349}, Figs. 9.4 and 9.5).
Instead, $\beta_\mathrm{L}$ should be interpreted as a regularization or friction parameter, which allows one
to obtain mesh convergence of the contact line motion.
For $\beta_\mathrm{L} = 0$, the contact line motion gets faster and faster under mesh refinement,
which seems to be more in line with the behavior of VOF methods.

\vspace{1em}
\textbf{Extension of the Generalized Navier Boundary Condition
for the wetting of elastic substrates} \hspace{0.3cm} In our recent work, we extend our implementation of GNBC 
in the context of high-order, sharp-interface, extended discontinuous Galerkin methods \cite{10.1002/fld.5016}
to wetting dynamics of deformable substrates.
More precisely, 
we consider a coupled fluid-structure interaction problem with two incompressible fluid phases \reviewchange{(gas and liquid, respectively)}
and one viscoelastic solid phase,
where the unknowns in all phases are solved in a common Euler-Euler framework, \reviewchange{i.e., fluid and solid are both represented on a shared fixed Eulerian mesh rather than a body-fitted Lagrangian mesh}.
Two level-sets are used to track the \reviewchange{liquid--gas, solid--liquid and solid--gas interfaces.}
Regarding the numerical method, a crucial part is the numerical integration in cut elements.
This is already well established for cells which are cut by one interface \cite{10.1002/nme.4569,10.1137/140966290},
but for \reviewchange{cells} cut by two level-sets novel approaches \reviewchange{are developed} \cite{10.48550/ARXIV.2308.10698}.

In addition to the tangential force balance at the contact line \eqref{eq:GNBC},
a wall-normal force balance has to be included, 
\begin{equation}
    \reviewchange{(\gamma \vec{t}_1 + \gamma_\mathrm{sl} \vec{t}_2 + \gamma_\mathrm{sg} \vec{t}_3)} \cdot \vec{n}_\mathrm{w} = 0,
\end{equation}
\reviewchange{where $\gamma$ is again the surface tension between the liquid and the gas. Further,
$\gamma_\mathrm{sl}$ and $\gamma_\mathrm{sg}$ are the solid-liquid and solid-gas interfacial tensions, respectively. We denote by
$\vec{t}_i$} the tangent vectors of the respective interfaces at the contact line 
and $\vec{n}_\mathrm{w}$ is the normal vector onto the second level-set, i.e., \reviewchange{the liquid-solid interface}.
This force balance is the main contributor to the formation of a wetting ridge.

\begin{figure}[h]
    \centering
    \[
    \begin{array}{c}
        \text{initial state, } t = 0 ms \\
        \includegraphics[width=0.8\linewidth]{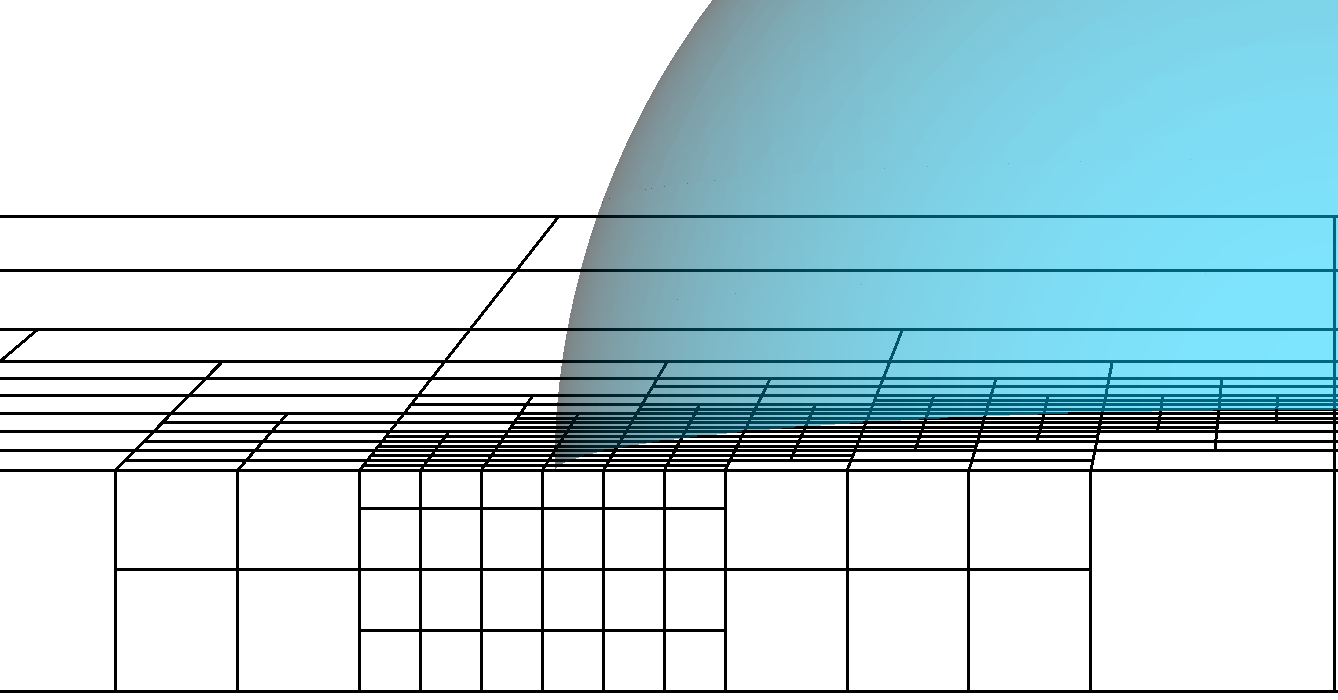} \\
        \text{time } t = 1 ms \\
        \includegraphics[width=0.8\linewidth]{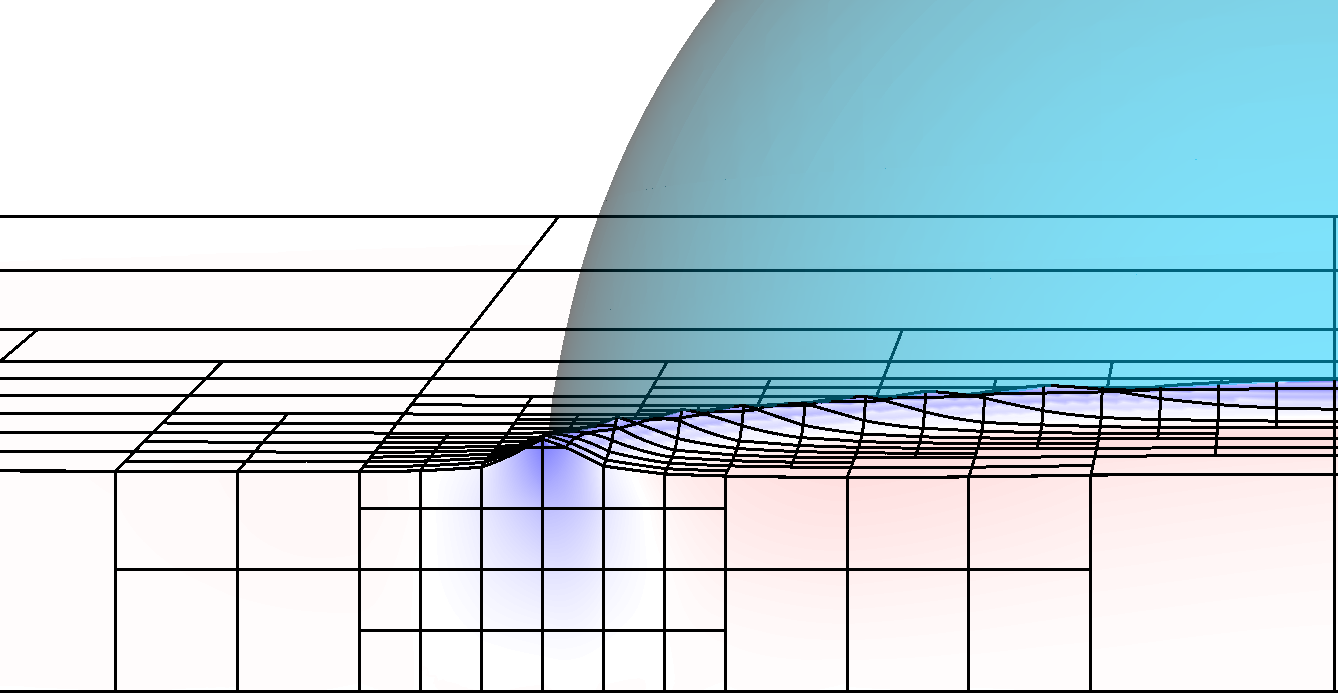} \\
        \text{time } t = 2 ms \\
        \includegraphics[width=0.8\linewidth]{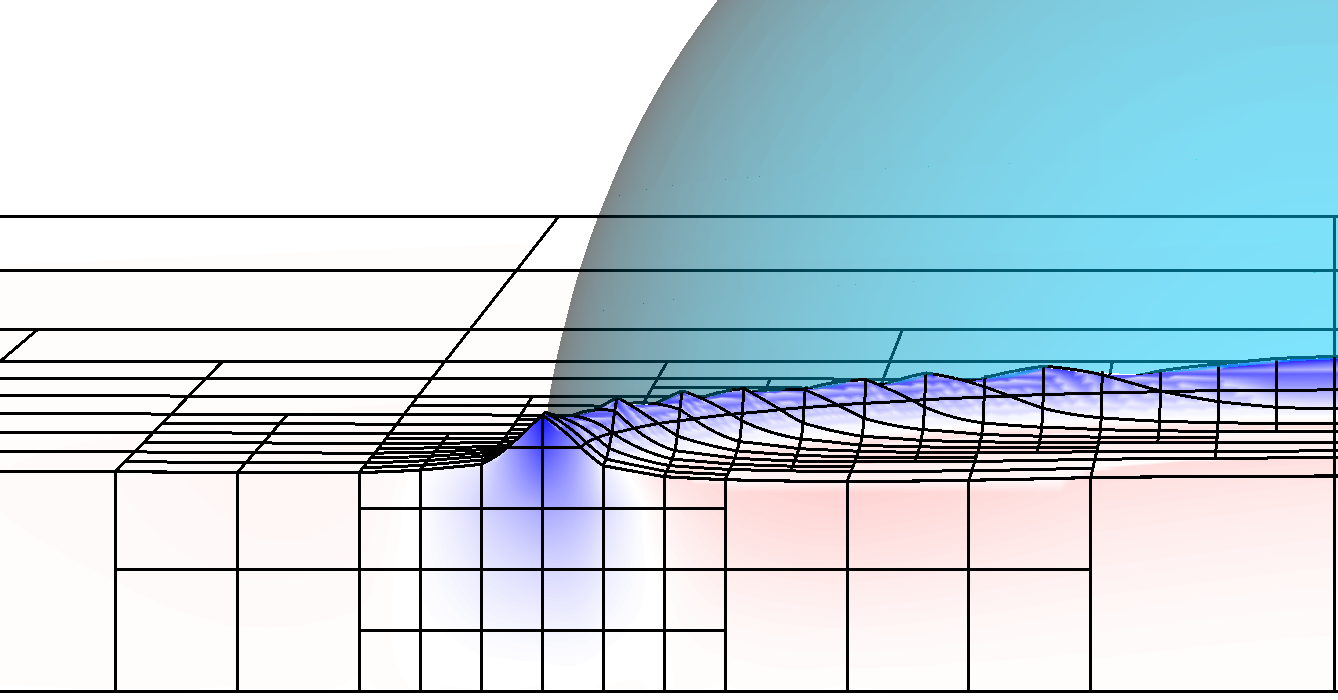}
    \end{array}
    \]
    \caption{
        First 3D simulations of a droplet on a soft substrate from our XDG-based Euler-Euler formulation. The sequence illustrates the growth of a wetting ridge along the three-phase contact line. \reviewchange{Own work: simulation results were obtained with our in-house software BoSSS and post-processed with VisIt.}
        }
    \label{fig:soft-substrate-wetting-results}
\end{figure}

First results indicate that this framework is sufficiently robust 
to cover both classical fluid-structure interaction benchmarks, 
e.g., the so-called beam in a cross flow \cite{10.1016/j.jcp.2016.02.002} as well as wetting problems with a moving three-phase contact line.
For a fluid-solid Taylor-Couette problem, \reviewchange{a classical Taylor-Couette flow with a soft solid embedded in the inner cylinder, for which an analytical solution is available for the velocity, displacement, and pressure in both the fluid and the solid}, 
the method attains the expected high-order convergence rates.
Moreover, first 3D simulations show that the formulation extends naturally to genuinely three-dimensional configurations,
where an approximately rotationally symmetric ridge develops along the contact line; see Fig. \ref{fig:soft-substrate-wetting-results}.
These simulation results will be systematically evaluated and validated in future works, \reviewchange{e.g., against results such as presented in Section \ref{sec:Snoeijer_Andreotti_Karpitschka}, respectively the work of Essink et al.~\cite{10.1140/epje/s10189-025-00536-w}.}

\vspace{1em}
\textbf{Outlook and open issues}\hspace{0.3cm}  Despite significant progress in the numerical simulation of wetting dynamics over the past two decades,
there remain a number of open issues and challenges, 
which are not only of numerical nature, 
but also relate to the physical modeling of wetting dynamics.
\reviewchange{For instance}, in order to match macroscopically accurate dynamics,
numerical \reviewchange{approaches employ}
slip lengths which are significantly larger than what is 
physically observed \cite{10.1016/j.apm.2020.04.020}.
Therefore, \reviewchange{future} works might investigate 
further enriched approximation spaces which allow for a more suitable representation 
of (quasi-) singularities at the contact line, as e.g., found in the pressure field.

Furthermore, we also note conceptual challenges in handling contact lines with evaporation, 
c.f., Rieckmann et al. \cite{10.1140/epjs/s11734-025-01806-6}:
In the presence of mass transport across the interface, 
e.g., due to evaporation, one can even derive an inconsistency
at the contact line on an algebraic level, if a no-slip condition 
in tangential direction is applied. 
A tangential slip condition, similar to the wall-tangential slip in the GNBC \eqref{eq:GNBC-slip}
can be used to resolve this inconsistency, 
but further investigations are required to understand the physical implications 
and the numerical behavior of such a model.

Overall, these observations indicate that further progress in wetting simulations 
will require advances in both numerical discretization and physical modeling. 
In this sense, moving contact lines remain a rich source of challenging mathematical questions 
with direct relevance for predictive multi-physics simulations \reviewchange{of continuum models. Alternative molecular approaches are discussed in Section~\ref{sec:Sega}.}

\vspace{1em}
\textbf{Acknowledgments} \hspace{0.3cm} 
This work was funded by the German Research Foundation (DFG) within the priority program SPP 2171 (Grant No.\ 422800359)

\newpage
\section{Methodological advances in molecular simulation of wetting}
\label{sec:Sega}
Marcello Sega \\
\textit{Department of Chemical Engineering and Sargent Centre for Process Systems Engineering, University College London}\\

\reviewchange{Alongside numerical simulations of continuum models discussed in Section~\ref{sec:Kummer_Miao},} atomistic molecular dynamics simulations~\cite{10.1016/C2009-0-63921-0} have become a key tool for studying wetting at the scale where intermolecular correlations, layering, and thermal fluctuations compete~\cite{RowlinsonWidom2002}, especially on heterogeneous, switchable, and soft substrates \cite{10.1021/acs.langmuir.8b01783}.The role of molecular simulations is not limited to estimating contact angles or slip lengths, but lies in resolving structure and flow in the immediate vicinity of interfaces and contact lines \cite{10.1103/RevModPhys.57.827,10.1103/RevModPhys.81.739}, where continuum descriptions require constitutive input or cease to be predictive. In this Section, we organize recent progress around four connected active research topics: identifying instantaneous interfaces and intrinsic structure, resolving local transport coefficients, extracting friction from equilibrium fluctuations, and linking atomistic simulations to mesoscopic descriptions. \reviewchange{At the same time, recent methodological advances are pushing the microscopic description itself toward a more fundamental level. This includes dissipation mechanisms involving electronic and vibrational degrees of freedom of the substrate, discussed below in the ``Additional microscopic dissipation channels'' paragraph. In parallel, machine-learned interatomic potentials are beginning to make near-\emph{ab initio} accuracy accessible at system sizes and timescales relevant to wetting and interfacial transport, opening a practical route toward the quantum-to-mesoscopic multiscale description discussed in the Outlook.}

\vspace{1em}
\textbf{Instantaneous interfaces and intrinsic properties} \hspace{0.3cm}
One obstacle has long been that capillary waves smear interfacial density profiles. This is well known in interface theory \cite{10.1103/PhysRevLett.15.621} and \reviewchange{motivates} intrinsic descriptions that separate molecular structure from capillary broadening
\cite{10.1103/PhysRevLett.91.166103,10.1103/PhysRevE.96.022801}. \reviewchange{For liquids of small-size molecules far from the critical point, this distinction is critical, as the intrinsic interfacial region is molecularly sharp rather than mesoscopically diffuse.}

\begin{figure}[ht]
    \centering
    \includegraphics[width=\linewidth]{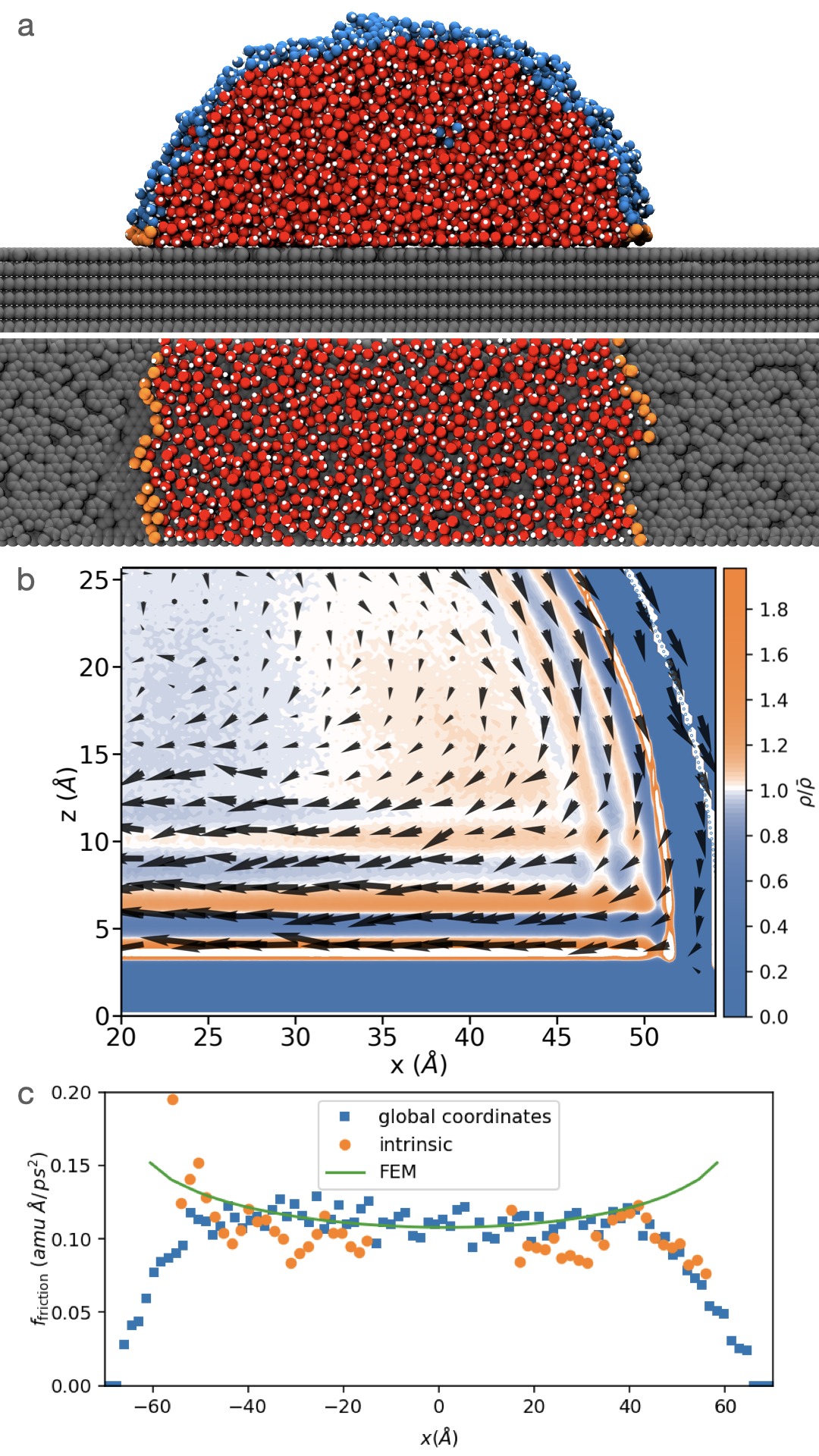}
    \caption{(a) Cross sections of a cylindrical water droplet sliding on a graphite surface. Molecules at the liquid-vapor interface are highlighted in blue, and those at the contact line in orange. (b) The density profile, normalized by the bulk density, in the co-moving, intrinsic reference frame. Arrows show the velocity field. (c) Friction force profile in the global and intrinsic frames, as well as the prediction from finite-element simulations (FEM) with homogeneous transport coefficients.
\reviewchange{Adapted from Ref.~\cite{10.1103/PhysRevFluids.7.L102001}.  Copyright 2022 by the American Physical Society.}}
    \label{fig:1}
\end{figure}

Robust algorithms for identifying interfacial molecules have made this intrinsic route practical. Methods based on direct tagging of interfacial atoms \cite{10.1002/jcc.20852}, and their implementation in general analysis tools \cite{10.1002/jcc.25384}, provide direct access to the instantaneous interfacial atoms, Fig.~\subref{fig:1}{(a)}. Even at equilibrium, instantaneous droplet configurations contain excited modes. For small eccentricity $\epsilon$, the shape of a revolution ellipsoid can be written as
\begin{equation}
\reviewchange{r(\vartheta)=r_0\left(1-\epsilon^2\cos^2\vartheta\right)^{-1/2}
\simeq r_0+\frac{r_0}{2}\epsilon^2\cos^2\vartheta,}
\end{equation}
\reviewchange{where $r(\vartheta)$ is the radial position of the surface at polar angle $\vartheta$ and $r_0$ is the radius at the equator ($\vartheta=\frac{\pi}{2}$). In practice, the instantaneous coordinates of molecules belonging to the liquid surface can be fitted to an ellipsoid. The expansion above shows that this representation captures the lowest quadrupolar spherical harmonic $Y_{20} \propto 3 \cos^2 \vartheta - 1$ mode of the Rayleigh-Lamb deformations, which can be used to model small out of equilibrium deformations \cite{Lamb,10.1016/j.molliq.2024.125155}}, although \reviewchange{one} requires robust nonlinear fitting procedures rather than naive least-squares approaches \cite{10.1016/j.molliq.2024.125155,10.1039/d5cp03830h}.

At smaller scales, higher capillary modes further obscure the local structure. Identifying surface molecules allows one to construct a local interfacial frame and sample structure and flow without capillary smearing, and to analyze interfacial properties layer by layer \cite{10.1063/1.4931180}. The natural starting point is the intrinsic profile \cite{10.1063/1.443075,10.1103/PhysRevLett.91.166103}
\reviewchange{
\begin{equation}
\tilde{\rho}(z)=\frac{1}{A}\left\langle \sum_{i=1}^{N} \delta\!\left(z-z'_i\right)\right\rangle.
\label{eq:tarazona_intrinsic_profile}
\end{equation} 
Here, $N$ is the number of particles, $A$ is the projected interfacial area, and  $z'_i = z_i - \xi(x_i,y_i)$ is the (signed) elevation of particle $i$, located at position $(x_i,y_i,z_i)$ from the instantaneous position of the interface, $\xi(x_i,y_i)$, measured at the projected position $(x_i,y_i)$ in the $xy$ plane \cite{10.1103/PhysRevLett.91.166103}. In each configuration, particles are binned according to their position relative to the instantaneous local interface rather than according to their simulation box coordinate $z_i$. The average of these shifted coordinates over configurations sampled from the relevant thermodynamic ensemble (angular brackets) yields the intrinsic density profile and removes the broadening caused by capillary-wave fluctuations.}
In moving-droplet and contact-line geometries, the same construction can be extended from one-dimensional profiles to two-dimensional maps referenced simultaneously to the liquid--vapor and liquid--solid interfaces \cite{10.1103/PhysRevFluids.7.L102001}. This resolves structure and flow close to the moving contact line, as shown in Fig.~\subref{fig:1}{(b)}. Once sampled in the intrinsic frame, the velocity field preserves the hydrodynamic scaling down to the contact line. The apparent flattening seen in globally averaged profiles is then not a breakdown of hydrodynamics, but the consequence of convolution with capillary fluctuations \cite{10.1103/PhysRevFluids.7.L102001}.

\vspace{1em}
\textbf{Local transport coefficients} \hspace{0.3cm}
\reviewchange{The results of the analysis of the intrinsic properties lead} directly to the question of local transport coefficients at interfaces. Newtonian liquids are usually described through homogeneous bulk coefficients, but the strong anisotropy and inhomogeneity of interfaces make this description incomplete. In simple liquids, the collective dynamics of the first molecular layer reveals a markedly reduced surface viscosity \cite{10.1063/5.0141971,10.1063/5.0206954}. Surface transport coefficients are therefore not just bulk coefficients evaluated closer to the interface, but effective properties of a molecularly thin region \cite{10.1021/acs.nanolett.5c03950}. Quantifying them and incorporating them into mesoscopic and continuum descriptions is a necessary step toward a realistic description of contact-line dissipation.

A related development is the growing evidence that neither a single homogeneous viscosity nor a single localized friction coefficient is sufficient at subnanometric scales. Recent nonequilibrium simulations show that solid--liquid friction acts over a finite range of distances and that the shear viscosity close to the interface is itself position dependent \cite{10.1021/acs.nanolett.5c03950}. In multicomponent systems, near-wall depletion and layering can even modify the scaling between contact-line friction and bulk viscosity, so interfacial composition must be resolved explicitly before constitutive relations can be trusted \cite{10.1103/PhysRevFluids.9.034002}. The same conclusion emerges from recent work on contact-line nonlocality: especially in the presence of precursor films, the contact line cannot always be treated as a purely localized one-dimensional object, because friction, density, and velocity fields can couple over a wider mesoscopic region \cite{10.1016/j.jcis.2021.10.155} \reviewchange{, see also Sections~\ref{sec:Peschka} and~\ref{sec:Voss_Thiele}.}

\reviewchange{Recent work already points to benchmark systems where such local analyses should be useful, several of which have direct experimental counterparts discussed elsewhere in this roadmap. Topp et al.\ study droplets crossing a wettability step under combined internal and external forcing \cite{10.1063/5.0146910}. They find a long transition regime that can be described by an effective mobility governed mainly by the receding side of the droplet, and therefore by the initial substrate. A complementary direction is the explicit mapping from atomistic to mesoscopic descriptions on switchable substrates. Stieneker et al.\ propose a route from molecular dynamics to a thin-film model by matching equilibrium droplet shapes and nonequilibrium timescales \cite{10.1103/PhysRevFluids.8.013902}; related switchable and dynamically modulated substrates are discussed in Sections~\ref{sec:Sadilov_Constante_Ionov} and~\ref{sec:Grawitter_Stark}. } 

Soft adaptive substrates add a further layer of complexity \cite{10.1146/annurev-fluid-010719-060147,10.1016/j.cocis.2017.12.001}. \reviewchange{Polymer brushes are a particularly relevant class of adaptive substrates, for which thin-film descriptions have also been developed \cite{10.1021/acs.langmuir.3c03313}}. Badr et al.\ examine droplets moving on lubricated polymer brushes and find sublinear force--velocity relations, rolling-dominated motion, and only a modest reduction in friction upon adding lubricant, despite pronounced changes in the wetting ridge and cloaking layer \cite{10.1021/acs.langmuir.4c00400}\reviewchange{; see also Section~\ref{sec:Badr_Schmid}}. This shows that brush response, internal droplet flow, and contact-line motion cannot always be compressed into a single effective friction coefficient. Yong et al.\ further show that for vapor-swollen brushes the apparent role of polymer topology depends strongly on the grafting-density measure that is kept fixed \cite{10.1021/acsmacrolett.5c00153}. \reviewchange{These systems, together with the deformable substrates discussed in Sections~\ref{sec:Saiseau_Karpitschka} and~\ref{sec:Snoeijer_Andreotti_Karpitschka}, provide natural targets for extending intrinsic interfacial analysis and spatially resolved transport measurements to substrates whose structure evolves together with the wetting dynamics.}

\reviewchange{More generally,} recent experiments on sliding drops on smooth rigid substrates further show that dynamic wetting cannot be parameterized by contact angles alone, but requires an additional friction coefficient, while standard Cox–Voinov-type descriptions \reviewchange{[cf.~Eqs.~(\ref{eq:standard_cox_voinov}) and (\ref{eq:cox})]} may be quantitatively insufficient for water~\cite{10.1038/s41467-023-40289-8}; this sharpens the need for atomistically resolved dissipation mechanisms and local transport coefficients. \reviewchange{See also Section~\ref{sec:Badr_Schmid}.}
\reviewchange{At molecular resolution the Navier boundary condition at a stationary wall reads
\begin{equation}
\beta_\mathrm{s} u_\mathrm{t} =\eta\,\partial_\mathrm{n} u_\mathrm{t},\label{eq:Navier-boundary}
\end{equation}
where $u_\mathrm{t}$ is the fluid velocity tangential to the boundary, $\eta$ the shear viscosity, and $\partial_\mathrm{n}$ denotes differentiation in the wall-normal direction. Here, $\beta_\mathrm{s}$ is the wall-friction coefficient (see also the generalized formulation in Section \ref{sec:Kummer_Miao}), so that Eq.~(\ref{eq:Navier-boundary}) should be understood as an effective constitutive relation, as the local force balance close to the contact line may differ qualitatively from that predicted by a sharp-interface model. }
\reviewchange{In the moving-contact-line simulations of Ref.~\cite{10.1103/PhysRevFluids.7.L102001}, the out-of-equilibrium friction profile $\mathcal{F}_\parallel(x)$, obtained from the substrate force density $f_\parallel$,
\begin{equation}
\mathcal{F}_\parallel(x)=\int_0^{\infty} f_{\parallel,x}(x,z)\,dz,
\end{equation}
shows that even when the overall slip profile is well reproduced by a Navier-slip condition, the force balance close to the contact line can differ qualitatively from the one predicted by a sharp-interface model \cite{10.1103/PhysRevFluids.7.L102001}, Fig.~\subref{fig:1}{(c)}. This indicates that a local constitutive description may require spatially varying transport coefficients, or ultimately a nonlocal treatment, close to the contact line.}

\reviewchange{A central open question is therefore when local constitutive laws remain adequate and when spatially distributed or genuinely nonlocal descriptions become unavoidable.} 

\vspace{1em}
\textbf{Friction from equilibrium fluctuations} \hspace{0.3cm}
\reviewchange{Rather surprisingly, even for a simple homogeneous liquid at a solid substrate, the equilibrium statistical-mechanical determination of the wall-friction coefficient $\beta_\mathrm{s}$ has remained subtle and has only recently been placed on firmer theoretical ground. 
The Green-Kubo-like expression of Bocquet and Barrat \cite{10.1103/PhysRevE.49.3079},
\begin{equation}
C_F =
\int_0^{t_\mathrm{p}}
\left\langle\delta F_\parallel(t)\delta F_\parallel(0)\right\rangle\,{\rm d}t,
\label{eq:BB}
\end{equation}
with $\delta F_\parallel$ the deviation of the total tangential wall force from its average, would identify the friction
coefficient with $\beta_\mathrm{s}=C_F/(S k_\mathrm{B} T)$, where $S$ is the substrate
area, $k_\mathrm{B}$ Boltzmann's constant and $T$ the absolute temperature. This relation is valid only under the prescription of
considering the correlation function up to the intermediate time $t_\mathrm{p}$
at which a plateau develops \cite{10.1103/PhysRevE.49.3079,10.1063/1.2799186}.
This somewhat unsatisfactory reliance on a not precisely defined
intermediate-time plateau has only recently been placed on firmer theoretical
ground. A clue to the origin of the problem comes from finite-size hydrodynamics. In confined Couette flow, the effective friction $\lambda$ inferred from the wall force contains both interfacial and bulk viscous resistance \cite{10.1140/epje/i2015-15127-y},
\begin{equation}
\lambda=
\frac{2\beta_\mathrm{s}}{2+\beta_\mathrm{s} L/\eta},
\label{eq:finite-slab-friction}
\end{equation}
where $L$ is the channel width. Oga et al.\ subsequently derive the size- and frequency-dependent relation between equilibrium wall-force correlations and the Navier friction coefficient by solving the corresponding hydrodynamic problem \cite{10.1103/PhysRevResearch.3.L032019,10.1063/5.0155628}. In the
zero-frequency limit,
\begin{equation}
\frac{2C_F}{S k_\mathrm{B} T}
=
\frac{2\beta_\mathrm{s}}{2+\beta_\mathrm{s} h/\eta},
\label{eq:oga-friction}
\end{equation}
where $h$ is the hydrodynamic height of the confined liquid. Thus, the equilibrium plateau contains the same finite-slab viscous resistance previously identified in nonequilibrium Couette flow, Eq.~(\ref{eq:finite-slab-friction}).}

\reviewchange{In a subsequent study, Bui and Cox provide a compelling alternative resolution using the Mori-Zwanzig projection-operator formalism  \cite{10.1063/5.0238363}. Taking the total tangential momentum of the confined liquid as the relevant slow variable, they show that constraining this momentum eliminates the long-time force-momentum coupling responsible for the plateau problem and yields a well-defined long-time Green-Kubo effective friction coefficient.}

\vspace{1em}
\textbf{Bridging atomistic and mesoscopic descriptions} \hspace{0.3cm}
Atomistic results are also starting to connect more naturally with continuum and mesoscopic descriptions. \reviewchange{Long-wave and thin-film models provide a well-established framework for complex wetting \cite{10.1016/j.colsurfa.2018.05.049,10.1103/RevModPhys.81.1131}, while retaining molecular information requires additional constitutive input.}
\reviewchange{Hydrodynamic density-functional theory provides one such route, building on earlier extensions of DDFT that incorporate inertia and momentum transport \cite{10.1063/1.3054633,10.1088/0953-8984/25/3/035101}.} In the moving-contact-line problem, it captures oscillatory density structure close to the wall, distinguishes compressive and shear-dominated regions, and shows how fluid structure can offset contact-line friction \cite{10.1103/PhysRevFluids.9.124003}. More recent work extends this approach to dynamic contact angles and emphasizes the role of local viscosity in achieving quantitative agreement with nonequilibrium molecular dynamics \cite{10.1017/jfm.2025.10285}. Multiscale descriptions are also becoming more sophisticated in adjacent areas, including thermal transport \cite{10.1016/j.ijheatmasstransfer.2023.124657}. \reviewchange{See also Sections~\ref{sec:Kummer_Miao} and~\ref{sec:Voss_Thiele}.}

\vspace{1em}
\textbf{Additional microscopic dissipation channels} \hspace{0.3cm}
Another important development is the evidence that interfacial friction can depend not only on static wettability and \reviewchange{substrate corrugation}, but also on the coupling between collective liquid fluctuations and internal modes of the substrate. For water on carbon, fluctuation-induced quantum friction has been proposed as a contribution arising from coupling between liquid charge fluctuations and electronic excitations in the solid \cite{10.1038/s41586-021-04284-7}.

Classical molecular simulations support this picture by showing an increase of friction when the substrate dielectric spectrum overlaps with modes of water including the librational\reviewchange{, i.e., hindered molecular rotations, and collective Debye modes} \cite{10.1021/acs.nanolett.2c04187}. Similarly, friction in supercooled glycerol on mica can be interpreted in terms of coupling between liquid fluctuations and substrate phonons \cite{10.1038/s41467-024-50232-0}. Quantum feedback effects have also been predicted, whereby a flow-induced electronic current in the solid reduces the net hydrodynamic friction \cite{10.1103/PhysRevX.13.011019}.


\vspace{1em}
\textbf{Outlook}\hspace{0.3cm}  The natural next steps include bridging a wider range of time and length scales, both toward the atomistic, quantum mechanics-aware limit and toward mesoscopic continuum models.

On the microscopic side, machine-learned interatomic potentials (MLIPs) trained on density-functional-theory data now make near-\emph{ab initio} accuracy accessible at the scales required for interfacial and wetting problems. Among the most influential recent architectures are NequIP \cite{10.1038/s41467-022-29939-5} and MACE \cite{Batatia2022MACE}. 
\reviewchange{Their impact becomes even larger when combined with path-integral molecular dynamics to account for nuclear quantum effects, i.e., zero-point motion and quantum delocalization of light nuclei \cite{10.1021/acs.chemrev.5b00674,10.1038/s41570-017-0109}, including at liquid/vapor interfaces \cite{10.1063/5.0268072}.}
MLIP-based simulations are already addressing wetting-specific questions, for example by suggesting that pristine graphene is intrinsically hydrophobic and microscopically not wetting-transparent \cite{10.1038/s41467-026-71053-3}, and by showing that the flexibility and thermal ripples of two-dimensional channel walls can contribute directly to solid-liquid nanofluidic friction \cite{10.1021/acsnano.5c08363}.

At the opposite end of the spectrum, molecular simulations will become increasingly important as quantitative input for continuum descriptions of more complex systems, \reviewchange{see Sections \ref{sec:Kummer_Miao}, \ref{sec:Peschka}, \ref{sec:Voss_Thiele} and \ref{sec:Grawitter_Stark}}. Recent continuum studies of nanoscale surfactant transport \cite{10.1017/jfm.2025.227} already show that meaningful effective parameters often require nonequilibrium molecular input. Such input is still not routinely available, because the questions traditionally addressed in molecular simulation do not always coincide with those most relevant for continuum fluid dynamics. 

A central challenge for the coming years is therefore to construct continuum descriptions that incorporate local, state-dependent transport coefficients and interfacial constitutive information extracted from molecular simulations, potentially at MLIP accuracy, thereby connecting quantum-level description, atomistic dynamics, and mesoscopic wetting models within a more unified multiscale framework. Progress on modelling adaptive wetting across scales now depends not only on better models, but on training researchers able to connect intrinsic interfacial analysis, molecular transport, and continuum description within one quantitative framework.

\vspace{1em}
\textbf{Acknowledgments} \hspace{0.3cm} 
This work was funded by the German Research Foundation (DFG) within the priority program SPP 2171 (Grant No. 422794127)


\section{Sources of dissipation in drops moving on polymer brushes}
\label{sec:Badr_Schmid}
Rodrique G. M. Badr and Friederike Schmid\\ 
\textit{Institute of Physics, Johannes Gutenberg-Universit\"at Mainz}\\

Wetting phenomena involving moving liquids arise in processes such as
dip coating \cite{10.1016/0021-9797(90)90256-N,10.1016/j.jcis.2020.10.134}, spin coating
 \cite{10.1063/1.868263,10.1017/jfm.2022.862}, film dewetting
 \cite{10.1038/nmat788,10.1038/s42005-024-01745-z}, drop spreading
 \cite{10.1088/0022-3727/12/9/009,10.1103/PhysRevLett.91.196104}, and the motion of
drops \cite{10.1021/ja050617m,10.1038/s41467-023-40289-8,10.1021/acs.langmuir.8b01783}. A central question regarding
moving drops is the origin of friction, i.e., the dominant sources of
energy dissipation.  This question remains unresolved specifically for
drops moving on polymer brushes, which are an important class of
materials for modern industrial applications \cite{10.1002/anie.201509385,
10.1021/acsapm.1c01615,10.1038/s41570-022-00455-w}. 
Here, we review selected theoretical results for the rate of energy
dissipation in moving drops. We discuss different mechanisms and
models, expressing the \reviewchange{energy dissipation rate} $P_{\mathrm{diss}}$ 
as a function of either the contact line velocity $v_{\mathrm{cl}}$ 
or the center-of-mass velocity $v_{\mathrm{cm}}$, both 
experimentally accessible.\ignorespacesafterend \footnote{In most
situations $v_{\mathrm{cl}} = v_{\mathrm{cm}}$ as the drop moves with
constant shape. However, there are situations when this is not the case,
see for example stick-slip motion
 \cite{10.1021/la703790f,10.1039/C2SM26714D,
10.1038/ncomms8891,10.1209/0295-5075/ac6ca6}.} 
We particularly focus on emerging power-law relations, 
$   P_{\mathrm{diss}} \propto v^\beta $ (denoted $P_{\mathrm{diss}} \sim v^\beta$, if such scalings 
only hold asymptotically at large velocities).
Finally, we review the current knowledge on drops moving on 
polymer brushes in light of these mechanisms and discuss
open questions and possible future directions.

\begin{figure}[h]
    \centering
    \includegraphics[width=\linewidth]{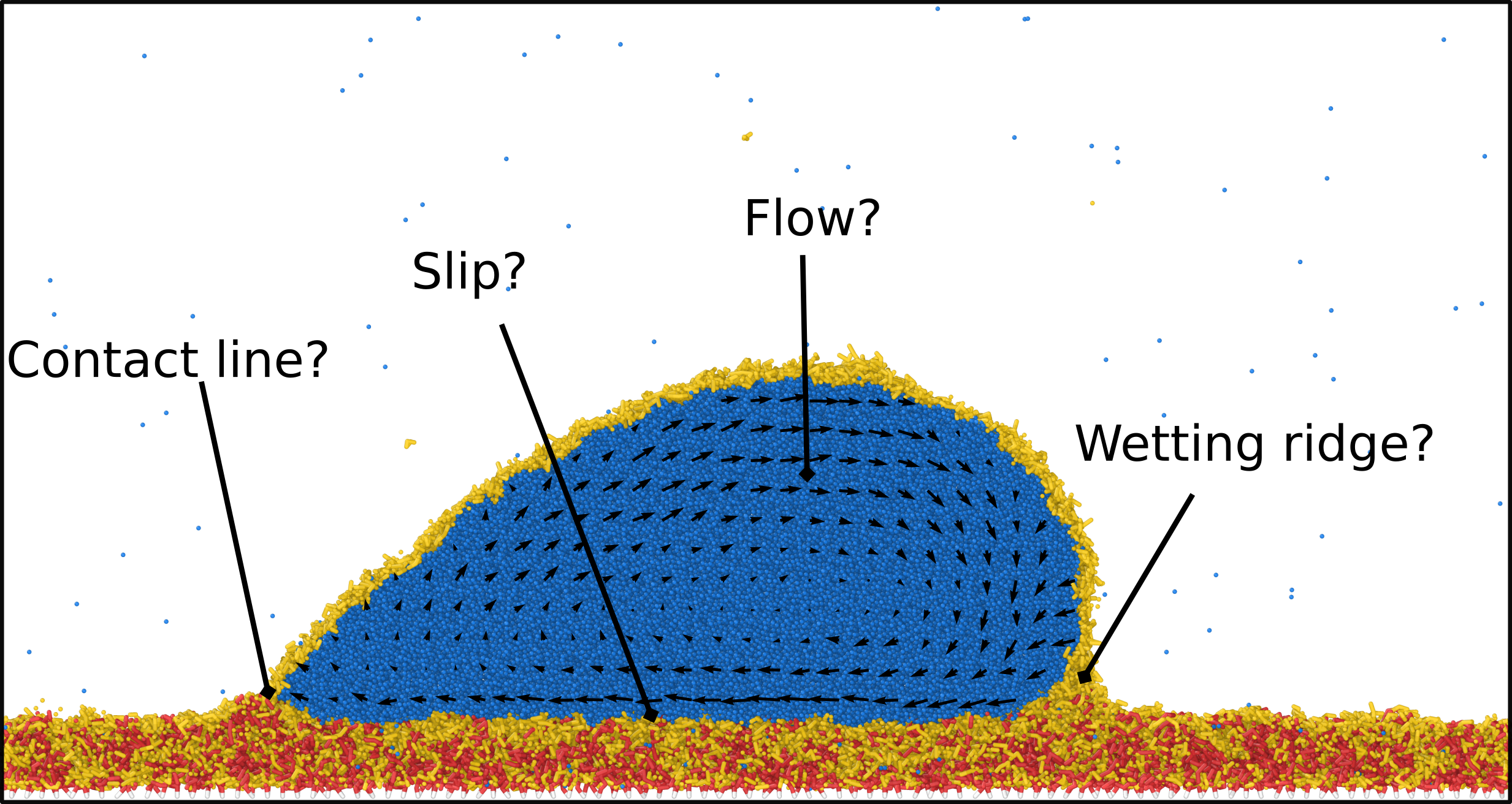}
    \caption{The possible sources of dissipation for drops moving on polymer brushes. The arrows \reviewchange{indicate} the flow field \reviewchange{within} the drop. Grafted chains are in red, oil chains are in yellow.}
    \label{fig:TOC}
\end{figure}


\vspace{1em}
\textbf{Theoretical expectations} \hspace{0.3cm}
Energy dissipation in a moving drop can arise from several mechanisms:
(i) viscous shear in the bulk, (ii) slip at
the liquid–solid interface, (iii) contact-line friction, and (iv)
viscoelastic dissipation in soft substrates.  Each mechanism
contributes differently depending on drop size, velocity, and
substrate properties.

\vspace{1em}
\textit{i. Bulk viscous dissipation}
\hspace{0.3cm} 
For a viscous fluid of viscosity $\eta$, shear dissipation in a volume
element $\mathrm{d}  V$ is \cite{9780750627672}

\begin{equation}
    \label{eq:shearDiss}
    \mathrm{d} P_{\mathrm{diss}} = \reviewchange{
      \frac{\eta}{2}} \sum_{i,k}  \left( \frac{\partial v_i}{\partial x_k} 
    + \frac{\partial v_k}{\partial x_i}\right)^2 \mathrm{d}  V
\end{equation}
where \reviewchange{$\vec{v}(\vec{x})$} is the velocity field in the fluid and
$i,k \in \{x,y,z\}$. Assuming a uniform shear rate proportional to 
the drop's center-of-mass velocity $v_{\mathrm{cm}}$ gives
\begin{equation}
    \label{eq:powerLawShearDiss}
    P_{\mathrm{diss}}^{\mathrm{drop}} \propto v_{\mathrm{cm}}^2.
\end{equation}
This scaling holds for low velocities or if one dimension is
significantly smaller than the others \cite{10.1063/1.2813415}. 
At higher velocities, complex flow patterns may emerge, as has
been seen experimentally \cite{10.1016/0021-9797(75)90227-1} and in simulations
 \cite{10.1021/la3050658,10.1021/acs.langmuir.4c00400}. Nevertheless, experiments
show that the quadratic scaling often persists when bulk dissipation
dominates \cite{10.1039/C7SM01226H,10.1038/nphys4177}.

\vspace{1em}
\textit{ii. Slip at the interface}
\hspace{0.3cm} 
In cases where the liquid slips over the solid with a slip velocity
$v_\textrm{slip}$ and a slip length $\delta_\textrm{slip}$, the
dissipation rate in an interface area $\mathrm{d}A$ in the linear
response regime is \cite{10.1103/PhysRevE.49.3079}
\begin{equation}
    \label{eq:slipFriction}
    \mathrm{d}  P_{\mathrm{diss}}^{\mathrm{slip}} 
      = \frac{\eta}{\delta_\textrm{slip}} v_\textrm{slip}^2
         ~\mathrm{d}  A .
\end{equation}
Assuming that the contact area between drop and substrate does not depend 
on velocity, the \reviewchange{dissipation} due to slip is \cite{10.1063/1.2813415}
\begin{equation}
    \label{eq:slipDissipation}
    P_{\mathrm{diss}}^{\mathrm{slip}} \propto v_\textrm{slip}^2.
\end{equation}
Since bulk dissipation scales with drop volume and slip scales with
contact area, slip dominates for small drops, while bulk dominates 
for large drops \cite{10.1063/1.2813415}. At high velocities,
drops may deform and changes in contact area \reviewchange{due to the deformation of the shape or changes in the dynamic contact angle} can alter this scaling. \reviewchange{A more accurate description of the dissipation at the interface would account for surface viscosity instead of the bulk viscosity used in Eq.~(\ref{eq:slipDissipation}) (see Section \ref{sec:Sega}). If the surface viscosity is independent of the slip velocity, the scaling should not be affected.}

\vspace{1em}
\textit{iii. Contact-line dissipation}
\hspace{0.3cm} 
Two main frameworks are commonly used to describe dissipation near 
the contact line \cite{10.1016/j.jcis.2006.03.051}.

The first is hydrodynamic wedge dissipation, where it is assumed that
viscous dissipation mainly occurs in a thin wedge of fluid adjacent to
the moving contact line \cite{10.1103/RevModPhys.57.827,10.1103/RevModPhys.81.739}.
For small dynamic contact angles $\reviewchange{\theta_\mathrm{d}}$, the \reviewchange{dissipation rate} is 
approximated by
\begin{equation}
      \label{eq:contactLineDissipation}
      P_{\mathrm{diss}}^{\mathrm{cl}} 
        \propto \frac{\eta}{\reviewchange{\theta_\mathrm{d}}} v_{\mathrm{cl}}^2
\end{equation}
According to Voinov and Cox \cite{10.1007/BF01012963, 10.1017/S0022112086000332} 
the dynamic contact angle should vary with velocity as
  $\reviewchange{\theta_\mathrm{d}} \sim v_{\mathrm{cl}}^{1/3}$, which is valid for $\reviewchange{\theta_\mathrm{d}} \leq 3\pi/4$
 \cite{10.1007/BF01012963} and agrees with
  experiments \cite{10.1016/0021-9797(75)90225-8,10.1016/j.jcis.2006.03.051}. \reviewchange{Also see Eqs.~(\ref{eq:standard_cox_voinov}) and (\ref{eq:cox}).} For small angles, where \eqref{eq:contactLineDissipation} applies, this leads to
  \begin{equation}
      \label{eq:coxVoinovDissipation}
      P_{\mathrm{diss}}^{\mathrm{cl}} \sim v_{\mathrm{cl}}^{5/3}
       \qquad  (\reviewchange{\theta_\mathrm{d}} \sim v_{\mathrm{cl}}^{1/3}).
  \end{equation}
For larger dynamic angles, the
power-law description breaks down, and the friction becomes a more
complex function of velocity. More detailed approaches to wedge dissipation were later developed which also do not lead to power law scaling \cite{10.1016/0301-9322(93)90090-H,
10.1016/0169-5983(94)90063-9, 10.1017/S0022112096004569}.
    
The second view on contact-line motion, labeled MKT (Molecular
kinetic theory), ascribes dissipation to molecular-scale displacement
processes at the interface \cite{10.1016/0021-9797(69)90411-1}.  At low driving,
the contact-line velocity is proportional to the friction force $f_\mathrm{d}$
in most real systems of interest \cite{10.1016/j.jcis.2006.03.051}, leading to
    \begin{equation}
        \label{eq:MKTdissipation}
        P_{\mathrm{diss}}^{\mathrm{cl}} \propto v_{\mathrm{cl}}^2.
    \end{equation}

\vspace{1em}
\textit{iv. Viscoelastic dissipation}
\hspace{0.3cm} 
On soft or viscoelastic substrates, a moving drop deforms the
material, forming a wetting ridge at the contact line that will
dissipate energy depending on the substrate's rheology. For
a volume element $\mathrm{d}V$, the \reviewchange{dissipation rate} is
 \cite{9780471048947,9783642736049}
\begin{equation}
    \label{eq:powerDissViscElast1}
    \reviewchange{\mathrm{d}P^\mathrm{ve}_{\mathrm{diss}}} 
    \sim G''(\omega_\mathrm{r}) \, \Dot{u}_{ij} \mathrm{d}  V
\end{equation}
where $G''(\omega)$ is the loss modulus, $\Dot{u}_{ij}$ is the strain
rate, and $\omega_\mathrm{r}$ is the typical excitation frequency of the ridge
as the contact line moves. \reviewchange{If the loss modulus obeys} $G''(\omega) \sim \omega^n$ with the excitation frequency $\omega_\mathrm{r} \approx \frac{v}{l}$, and assuming that the strain rate is
$\Dot{u}_{ij} \sim \omega_\mathrm{r}$, we find that the corresponding
dissipation rate scales as \cite{10.1021/la9604700}
\begin{equation}
    \label{eq:viscoelasticDissipation}
    \reviewchange{P_{\mathrm{diss}}^{\mathrm{ve}}} \sim \omega_\mathrm{r}^{n+1} \sim v^{n+1}.
\end{equation}
The value of the exponent $n$ can be obtained from rheology
experiments\reviewchange{, or by measuring the dissipation rate versus velocity \cite{10.1038/s41467-022-31910-3}, see also Section \ref{sec:Saiseau_Karpitschka}}. The scaling is only valid if the loss modulus scales as a
power of frequency, as observed for some viscoelastic systems
 \cite{10.1038/ncomms8891,10.1122/1.549853,10.1122/1.549955}


\vspace{1em}
\textbf{Dissipation in lubricated polymer brushes} \hspace{0.3cm} 
The mechanisms outlined above provide a framework for interpreting
dissipation in different wetting systems. For lubricant-infused
surfaces and elastomers, the dominant sources of dissipation are
relatively well understood.

For drops on lubricant-infused hard surfaces, a purely liquid wetting
ridge forms \cite{10.1016/j.cis.2020.102329}. Experiments show that
depending on whether the drop or the lubricant is more viscous, the
dissipation follows scalings similar to \eqref{eq:powerLawShearDiss}
in the drop-dominated regime \cite{10.1039/C7SM01226H} and
\eqref{eq:coxVoinovDissipation} when dissipation in the wetting
ridge dominates \cite{10.1039/C7SM01226H,10.1038/nphys4177,10.1038/s42005-024-01795-3}. The
latter was confirmed by lattice-Boltzmann simulations that directly
visualized the local dissipation rate \cite{10.1039/D0SM01925A}.
For drops moving on gels, experiments indicate that viscoelastic
dissipation in the wetting ridge is the dominant mechanism
 \cite{10.1038/s41467-022-31910-3,10.1103/31j2-x7wy}. This remains consistent with
observations even when partial separation of the lubricant from the
gel occurs within the ridge \cite{10.1103/PhysRevLett.130.058205}.

In contrast, the situation for polymer brushes is less clear.  While
static wetting on polymer brushes has been extensively studied
 \cite{10.1063/1.3663381,10.1021/acs.macromol.8b02409,10.1021/acs.jpcb.2c04640}, the
mechanisms governing dissipation for moving drops remain incompletely
understood. Some work has examined the slipperiness on liquid-like
PDMS layers \cite{10.1021/acs.langmuir.9b03223,10.1021/acsnano.4c15843}, but it is
still unclear which dissipation mechanism dominates.  Theoretical
studies of drops that swell the brush suggest that viscous dissipation
in the drop dominates during forced wetting \cite{10.1039/D3SM00104K} \reviewchange{(see also \cite{10.1021/acs.langmuir.3c03313} for a review)}.
However, this prediction may not apply to immiscible systems such as
water on PDMS.  Experiments measuring the dissipation of water drops
on PDMS brushes yield a scaling exponents that does not correspond to
any of the established values, suggesting that the rheology of the
brush may influence the dynamics \cite{10.1021/acs.langmuir.4c00400}.  
Molecular Dynamics (MD) simulations of \reviewchange{three-dimensional}\footnote{\reviewchange{The three-dimensional nature of the simulations allows for the comparison with experiments, in particular when the dissipation is dominated by one of the sources that give clear power-law exponents.}} moving drops instead report a
scaling exponent consistent with \eqref{eq:coxVoinovDissipation}
 \cite{10.1021/acs.langmuir.4c00400}. The origin of this exponent is unclear,
particularly given the large contact angles observed \reviewchange{which would suggest that the Cox-Voinov law should not be valid when applied to the contact line}. One possible
explanation \reviewchange{for a law similar to \eqref{eq:coxVoinovDissipation}} is \reviewchange{
the
} separation of lubricant within the wetting ridge, which
is observed both in dynamic MD simulations
 \cite{10.1021/acs.langmuir.4c00400}, experiments on sessile drops
 \cite{10.1140/epje/s10189-026-00607-6} \reviewchange{and experiments on dynamic drops \cite{10.1103/PhysRevLett.130.058205}}. Such separation could lead to a
ridge-dominated dissipation mechanism similar to that proposed for
lubricant-infused surfaces \reviewchange{and can result in the exponent found in MD simulations} \cite{10.1039/C7SM01226H}.  

Finally, given that the viscosity of the drop in the MD simulations is
comparable to that of the oil \cite{10.25358/openscience-14095}, and that the
experimental drops (mm scale) are much larger than the brush thickness
(nm scale), viscous dissipation inside the drop may still dominate in
both cases. If so, the absence of the quadratic scaling predicted by
\eqref{eq:powerLawShearDiss} may result from complex internal flows
observed in simulations or from drop deformations caused by 
cantilevers used in the experiments \cite{10.1021/acs.langmuir.4c00400}.\\[2ex]
%
\textbf{Outlook} \hspace{0.3cm} Our understanding of the dynamics of drops moving on polymer brushes
remains incomplete. In recent years, there has been growing interest
in identifying the sources of dissipation in
dynamic wetting \cite{10.1039/D3SM00104K,10.1039/D0SM01925A,10.1103/PhysRevFluids.5.014005} and
in understanding the origins of the high slipperiness on polymer
brushes \cite{10.1021/acs.langmuir.9b03223,10.1021/acsnano.4c15843}. Despite this progress,
the dominant dissipation mechanisms remain unclear.

Several approaches could help clarify this problem through simulations
and experiments. In simulations, direct visualization of the local
dissipation would reveal the dominant dissipation pathways \reviewchange{\cite{10.1038/s42005-024-01795-3}}. Achieving
this \reviewchange{in momentum-conserving DPD simulations \cite{10.1103/PhysRevE.52.1734}} requires a robust method for evaluating local dissipation,
which to our knowledge is not yet available \reviewchange{(see Section \ref{sec:Sega} for recent advances in other MD models)}.  Until such methods are
developed, the problem could be addressed indirectly by selectively
eliminating individual sources of dissipation and studying the
resulting changes. In simulations, for example, freezing the grafted
chains would suppress viscoelastic dissipation, while pushing a rigid
cylinder with the same adhesion strength as the drop would eliminate
internal flow in the drop.

Similar strategies can also be implemented experimentally. Rolling
cylinders or beads have long been used as probes of the rheology of
viscoelastic materials \cite{10.1080/00218468808071271,10.1039/D0SM01925A},
thereby removing the viscous contribution associated with flow inside
a drop. In addition, since the cantilever used in some experiments may
alter the flow by deforming the drop, such measurements could be
complemented by experiments in which drops slide down inclined planes,
where the driving force is simply gravity and the internal flow is
unperturbed.

Together, these and related approaches should help establish a clearer
understanding of the dissipation mechanisms governing the motion of
drops on polymer brushes.

\vspace{1em}
\textbf{Acknowledgments} \hspace{0.3cm} 
We thank Lukas Hauer and Doris Vollmer for enlightening discussions that revealed the limitations of some experimental and theoretical approaches and pushed us to dig deeper into this topic. This work was funded by the German Research Foundation (DFG) within the priority program SPP 2171 (Grant No. 422796905, projects Schm 985/22 and VO 639/16) with support from the DFG-funded Graduate School RTG 2516 (Grant No. 405552959)


\section{Imbibition and soft adaptive wetting}
\label{sec:Kubochkin_Gambaryan-Roisman}
Nikolai Kubochkin, Tatiana Gambaryan-Roisman \\
\textit{Institute for Technical Thermodynamics, Technical University of Darmstadt}\\

\begin{figure}[t!]
\centering
\begin{picture}(200,220)
\put(0,0){\centering\includegraphics[width=1\linewidth]{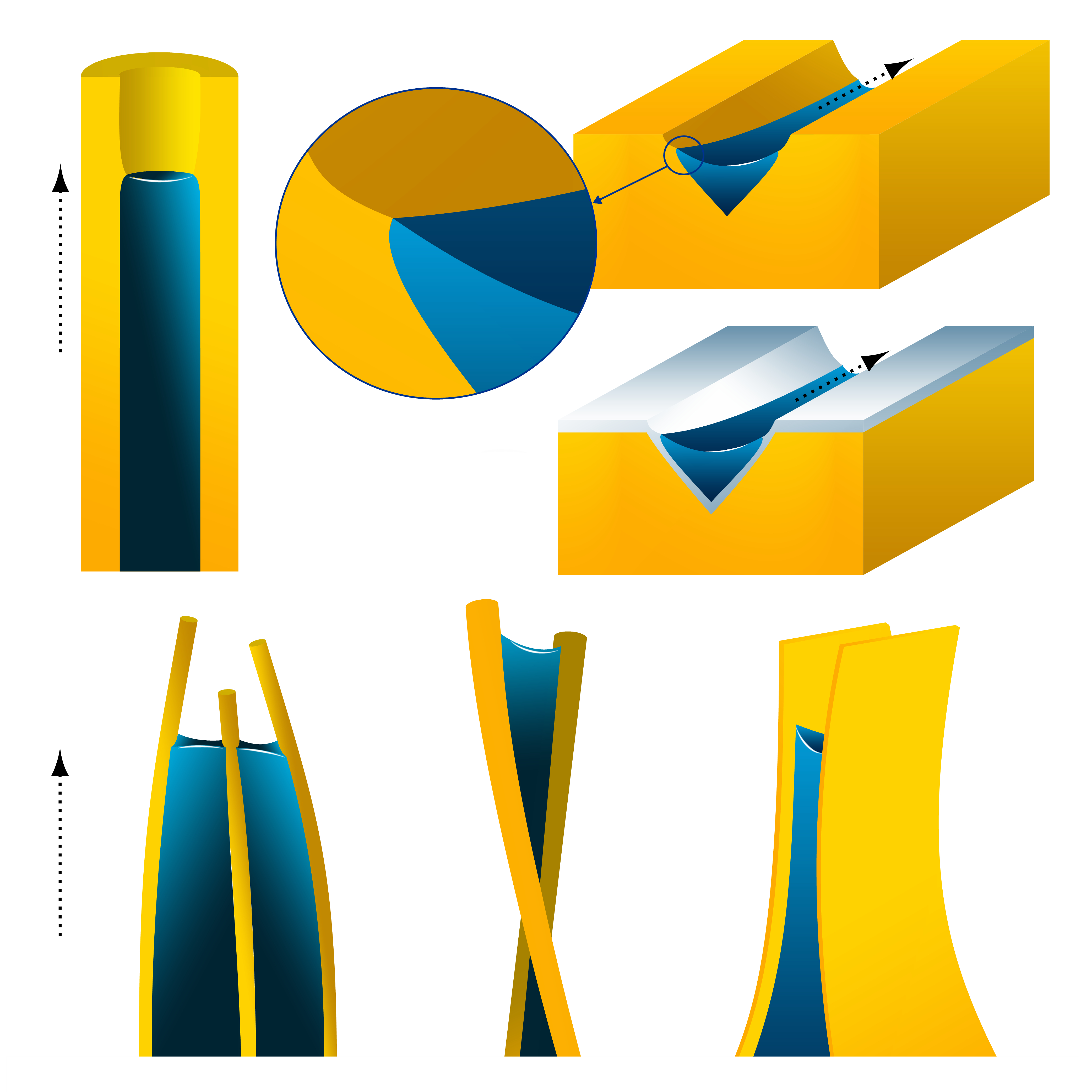}}
\put(10,215){(a)}
\put(10,10){(d)}
\put(85,215){(b)}
\put(85,110){(c)}
\put(85,10){(e)}
\put(132,10){(f)}
\end{picture}
\caption{Configurations in soft and adaptive imbibition: (a) capillary with soft walls; (b) soft substrate with a wedge-shaped element of topography; (c) rigid substrate with an wedge-shaped element of topography covered by a soft or adaptive layer; (d) bundle of initially parallel soft fibers deformed by ascending liquid; (e) randomly oriented soft fibers deformed by ascending liquid; (f) soft plates deformed by ascending liquid. Configurations (b) and (c) represent curvature-driven self-sustaining capillary flows in corner geometries. Those can generally be parts of any other four systems (a), (d-f), should the latter have cracks and/or topographic features. The dashed arrows \reviewchange{depict} the direction of flows.}
\label{F:Configurations}
\end{figure}
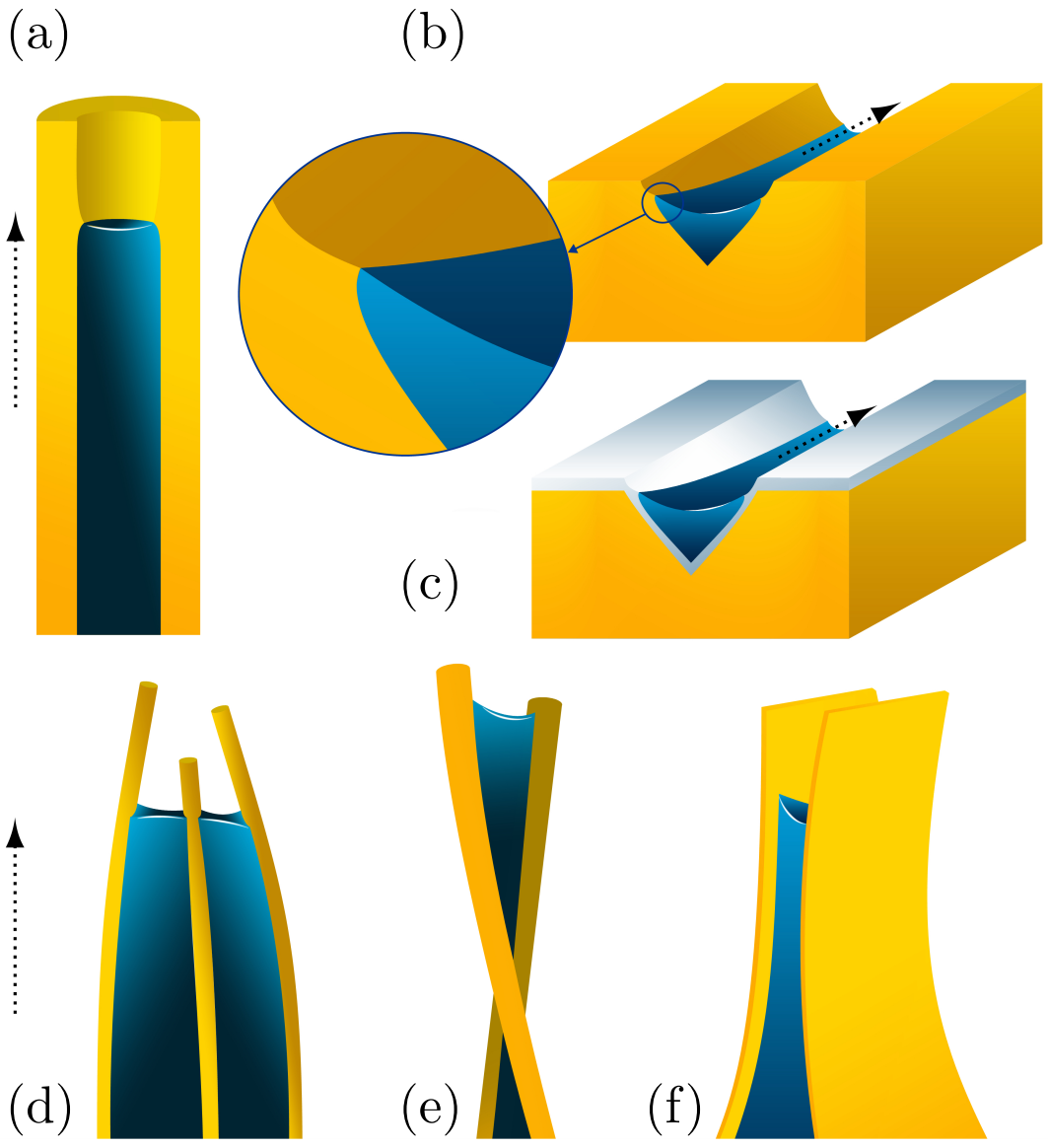

\vspace{1em}
\textbf{Introduction and motivation} \hspace{0.3cm}
The imbibition of liquids into capillaries and into porous media is a well-known phenomenon encountered both in nature and in \reviewchange{technical applications \cite{10.1039/c004766j, 10.1146/annurev-fluid-030121-034728, 10.1021/acs.energyfuels.1c00199, 10.1016/j.jcis.2024.12.216}.} The spontaneous flow of a liquid along a capillary or a pore takes place if the Laplace pressure jump at the leading meniscus induces a pressure gradient within the liquid. The spontaneous capillary-driven flow can emerge not only in a closed capillary or pore [Fig.~\subref{F:Configurations}{(a)}], but also in open configurations, such as rough or structured surfaces \cite{10.1209/epl/i2001-00402-x, 10.1016/j.cocis.2014.09.001}, open channels \cite{10.1021/acs.analchem.9b01429}  [Fig.~\subref{F:Configurations}{(b)}], bundles of fibers or lamellas \cite{10.1038/nature10779, 10.1017/jfm.2011.173} [Fig.~\subref{F:Configurations}{(d-f)}], and in all systems \reviewchange{featuring} corners \cite{10.1016/j.cocis.2022.101575}. The condition for spontaneous flow can be generally formulated in terms of geometrical parameters and wettability, which in the case of flow in corner geometries was formulated by Concus and Finn \cite{10.1073/pnas.63.2.292}. The imbibition process can be affected by a multitude of factors, including gravity, inertia, and phase change. The most important force balance governing imbibition is the balance between capillary forces and viscous friction. 

Imbibition in nature and in industrial applications frequently involves soft (deformable) and adaptive (for example, swellable) surfaces. The examples from biology include imbibition of water in hair strands leading to the hair coalescence \cite{10.1038/432690a} and spreading of saliva between galeae in butterflies bringing the galea together \cite{10.1098/rsif.2018.0229}. \reviewchange{Imbibition} within textiles is accompanied by deformation of the yarns \cite{10.1103/PhysRevFluids.10.040501}. The capillary flow of a liquid within microchannels with thin flexible walls may lead to the collapse of the walls \cite{10.1017/jfm.2014.102}. Understanding of microhydrodynamics of capillary-driven flows in soft channels can be relevant for PDMS-microfluidics \cite{10.1002/app.48958}. \reviewchange{Liquid imbibition into paper} is affected by a multitude of simultaneously occurring phenomena, including deformation \reviewchange{and swelling of the fibers} \cite{10.1017/jfm.2020.219, 10.1103/PhysRevFluids.2.074001}. 

The imbibition process can be used for enhancing the evaporation rate of drops from heated surfaces and, hence, for intensification of the cooling of hot surfaces by drop or spray impact \cite{10.1103/PhysRevE.83.036305, 10.1016/j.ijheatmasstransfer.2023.125117}. If a surface is coated by nanofibers using an electrospinning process, a drop of liquid exhibiting a contact angle below $90^{\circ}$ with \reviewchange{the fibers} would imbibe into the nanofiber mat and spread over the substrate. \reviewchange{It is shown in Ref.~\cite{10.1016/j.ijheatmasstransfer.2023.125117} that increasing the size of the wetted spot can increase the evaporation rate by about five times.} It was reported that the nanofibers within the network can be deflected and collapsed under the action of external perturbations as well as under the action of the adhesion force \cite{10.1088/0957-4484/18/28/285702}. It can be expected that the network of nanofibers is deformed during the imbibition process due to the action of the capillary force.

\vspace{1em}
\textbf{Modelling approaches} \hspace{0.3cm}
Imbibition in rigid media is commonly described by the Darcy equation. \reviewchange{Accordingly, the imbibition flux is directly proportional to the driving pressure gradient. The prefactor is given by the ratio of a permeability coefficient
and a liquid viscosity.} While measurements of liquid viscosity can be performed using well-established protocols, determination of the permeability is challenging. In many works, effective properties (porosity, permeability) are assumed to be known \cite{10.1063/1.2000247, 10.1103/PhysRevFluids.4.034004, 10.1103/PhysRevFluids.2.074001}. For capillary-driven flows in capillary tubes or between rigid plates, when \reviewchange{the Poiseuille law} is assumed to hold, \reviewchange{the Darcy equation can be significantly simplified and solved analytically to obtain the dynamics of the propagating imbibition} front as $l(t) \sim t^{1/2}$, where $l$ is the imbibed length and $t$ is time. This diffusive dynamics is known to hold robustly for a wide range of media \cite{10.1140/epjst/e2020-000011-y, 10.1016/j.colsurfa.2021.127450, 10.1021/la9500989}. In more complex configurations relevant for imbibition such as open-surface grooves and fibers in contact with a surface, it can be assumed that the flow is unidirectional and driven by surface tension. Then, \reviewchange{the mass balance equation} over cross-sections can be solved together with the Navier-Stokes equation to obtain the dynamics of the advancing liquid front \cite{10.1615/interfacphenomheattransfer.2019031166, 10.1140/epjst/e2020-000011-y}. That has also been generalized for cross-sections of arbitrary shapes \cite{10.1515/cppm-2024-0070}.

When permeable structures can respond to the presence of a liquid -- by deformation and/or swelling -- the dynamics is expected to change significantly. It is known, for example, that slender structures such as beams/rods and plates/lamellae tend to warp and collapse in the course of imbibition [Fig.~\subref{F:Configurations}{(d-f)}]. This can be described by coupling of beam/plate theory equations \cite{10.1016/B978-0-08-057069-3.50009-7} with transport equations, \reviewchange{see Refs.~}\cite{10.1021/acs.langmuir.3c01488, 10.1017/jfm.2011.173, 10.1016/j.ijnonlinmec.2010.09.001}. \reviewchange{In Refs.~\cite{10.1017/jfm.2014.102, 10.1017/jfm.2016.80, 10.1098/rspa.2014.0593}}, a dynamic collective behavior of slender lamellae and pillars due to elastocapillarity is studied theoretically and numerically to predict the evolution of clusters of coalesced objects. \reviewchange{In these models, each lamella or pillar is assumed rigid}, and displacements or changes of their inclination angles with respect to the substrate are considered instead of their deformations. \reviewchange{We note that imbibition dynamics between lamellae or pillars is not captured in Refs.~\cite{10.1017/jfm.2014.102, 10.1017/jfm.2016.80, 10.1098/rspa.2014.0593}.}

When imbibition occurs in grooves/wedges, two generic situations can be considered: (i) the groove is part of \reviewchange{a half-space or a soft body that is much larger than the characteristic size of a propagating} rivulet [Fig.~\subref{F:Configurations}{(b)}] and (ii) the groove is a part of a rigid solid covered by a thin soft layer [Fig.~\subref{F:Configurations}{(c)}]. While in the case of an axial symmetry, an analytic solution for an elastic half-space can be coupled with an equation describing liquid dynamics \cite{10.1039/d3sm00136a}, the description of the rivulet propagation in a corner is more complex, and a more intricate coupling of 2D fields for a liquid with 3D fields for a solid is required. Technically, it can be realized similarly to the methods \reviewchange{presented in Refs.~\cite{10.1016/j.colsurfa.2016.08.001, 10.1103/PhysRevFluids.10.063601}.} For the second configuration [Fig.~\subref{F:Configurations}{(c)}], either various foundation models can be employed \cite{10.1115/1.3629667, 10.1007/s11071-019-04977-9}, with the Winkler model being one of the most commonly used \cite{10.1016/j.colsurfa.2016.06.057, 10.1039/D1SM01032H}, or the machinery developed in Refs.~\cite{10.1140/epje/i2012-12134-6, 10.1038/ncomms8891}. \reviewchange{For soft nanoscale imbibition, the disjoining pressure framework \cite{10.1088/0953-8984/21/46/464121, 10.1039/d3sm00136a} can be utilized to take the effect of surface \reviewchange{(intermolecular)} forces into account \cite{10.1063/5.0086967}}. 

\reviewchange{For the cases where imbibition takes place in soft swellable structures, the swelling is modeled under an assumption of constant swelling speed in Ref. \cite{10.1017/jfm.2020.219} or by employing a predefined/experimentally fitted evolution of the liquid uptake in Refs. \cite{tel-04105426, 10.1103/PhysRevFluids.7.064301, 10.1017/jfm.2023.976, 10.1021/acs.langmuir.2c00318}. In Ref. \cite{10.1103/PhysRevFluids.2.074001}, for modelling the swelling, the exact geometry of a porous matrix is omitted, and the effective parameters such as porosity and permeability are considered to be dependent on the water content}.

\vspace{1em}
\textbf{Imbibition in pores and channels with soft and adaptive walls} \hspace{0.3cm} \reviewchange{Most real-world materials have complex porous matrices that  consist of open and enclosed elements of irregular shapes. Considering cylindrical capillaries remains one of the most convenient ways to simplify enclosed pores}. This assumption makes their mathematical description possible and even analytically treatable. In capillaries/tubes with rigid walls, Lucas-Washburn (LW) dynamics is expected to hold \cite{10.1016/j.cocis.2014.09.001}. Surprisingly, only a few works address the problem of capillary-driven liquid front propagation along pores, tubes and enclosed channels that are deformable. Imbibition of different simple liquids in hydrophilic nanochannels is investigated by \citet{10.1063/1.2732539}, both experimentally and theoretically. Interestingly, whereas the LW-scaling is still applicable, the LW pre-factor and hence the velocity of the advancing liquid front is reported to be higher for wider (and hence more prone to bending) channels. Ref.~\citet{10.1063/5.0310053} studies imbibition of liquids in vertical and horizontal capillary tubes, both open and closed, with soft linearly elastic walls both analytically and numerically. The imbibition speed in soft capillaries during the initial inviscid regime is reported higher than in rigid capillaries, whereas the speed during the LW-regime is lower than in rigid capillaries. The authors show that deformability does not change the LW-scaling. The effect of surface forces and deformations of the walls of nanochannels on the imbibition is studied in Ref.~\cite{10.1039/C5NR04462F}. The important role of expansion of porous media during imbibition caused by the release of surface-stress (Bangham effect) and its competition with Laplace pressure-induced contraction is discussed in Ref.~\cite{10.1073/pnas.2318386121}.

\reviewchange{Liquid transport in hydrogel-coated tubes is studied experimentally and theoretically in Refs.~\cite{10.1039/C5SM00660K, 10.1039/C6SM02305C, 10.1103/PhysRevFluids.7.064301}, where the effects of different aspects of the hydrogel responsiveness on imbibition are discussed. \citet{10.1039/C6SM02305C} observe LW-scaling but with slower imbibition than what is predicted by the LW-equation. It is suggested that the deformation of the hydrogel is responsible for that. \citet{10.1103/PhysRevFluids.7.064301} also observe a LW-dynamics but only on shorter time scales with deviations from the LW-trend at longer times. As an explanation for these deviations, a model based on a predefined function of the liquid uptake is proposed, where the hydrogel deformation is induced by this uptake. Stick-slip contact line motion of water in hydrogel-coated capillaries is reported in \cite{10.1039/C5SM00660K}, where both swelling and elastocapillary deformation of the hydrogel are suggested as underlying effects.}

\vspace{1em}
\textbf{Imbibition between slender bodies} \hspace{0.3cm}
The wetting of slender bodies, such as fibers or thin lamellae, leads to their deformation \cite{10.1088/0953-8984/22/49/493101, 10.1146/annurev-fluid-122316-050130}. \reviewchange{The deformation increases with decreasing bending stiffness \cite{10.1016/B978-0-08-057069-3.50009-7}}. As a result, the imbibition of a liquid in a network of fibers or between thin lamellae is accompanied by their deflection and leads to a change of the system geometry. Since the imbibition process is governed by this geometry, the deflection of fibers or lamellae is dynamically coupled with the imbibition process. The most prominent manifestations of this coupling include the capillarity-induced merging of fibers, rods, or pillars \cite{10.1146/annurev-fluid-122316-050130}, collapsing of microchannel walls and high-aspect-ratio lamellar microstructures \cite{10.1143/JJAP.32.6059}, and capillary origami \cite{10.1103/PhysRevLett.98.156103}, also see Section \ref{sec:Sadilov_Constante_Ionov}.

\reviewchange{In numerous works dedicated to the imbibition of liquid between slender objects, stationary equilibrium shapes of the liquid and solid are described.} Duprat et al. \cite{10.1038/nature10779} present possible configurations of a perfectly wetting liquid drop that wets initially parallel fibers, depending on the bending stiffness of the fibers, the volume of the drop, the distance between the fibers, and their radii. Bico et al. \cite{10.1038/432690a} consider the size of the bundles (i.e., the number of lamellae in the bundles) of parallel elastic lamellae coalesced during withdrawal from a liquid bath. 

The dynamics of liquid imbibition coupled with deflection of flexible objects was mainly studied for the configurations containing slender lamellae that, in the absence of forces induced by the propagation of liquid meniscus, are parallel to each other. Aristoff et al. \cite{10.1016/j.ijnonlinmec.2010.09.001} and Duprat et al. \cite{10.1017/jfm.2011.173} apply experimental and theoretical methods to study the capillary flow of liquid into a gap between two elastic lamellae brought into contact with a reservoir of a liquid. The authors combine the lubrication approximation for the flow field within the gap with the linear theory of beams to describe the evolution of the gap shape and that of the meniscus front. It is demonstrated that the action of the capillary forces leads to the inward deflection of the lamellae. If the edges of the lamelae opposite to the reservoir are clamped \cite{10.1017/jfm.2011.173}, the deflection turns the parallel gap into a diverging wedge, and the flexibility of the lamellae leads to the deceleration of the imbibition. If the edges are free \cite{10.1016/j.ijnonlinmec.2010.09.001}, the gap is turned into a convergent wedge, and the flexibility leads to acceleration of the imbibition process. 

Van de Velde et al. \cite{10.1017/jfm.2023.976} perform experimental studies of imbibition dynamics between two parallel swellable fibers. Depending on the distance-to-radius ratio, the authors identify three different regimes: (i) no imbibition, when the dimensionless distance between the fibers is large, (ii) imbibition induced by swelling, when the swelling and, therefore, the increasing of the radius of fibers makes the imbibition possible, and (iii) elastocapillary imbibition, when the imbibition takes place before the swelling occurs, and leads to the collapse of the fibers. The interaction of soft and adaptive imbibition, exemplified by this work, leads to the appearance of several temporal imbibition regimes. The experimental findings are supported by scaling considerations and by a one-dimensional model of swelling based on poroelasticity.


\vspace{1em}
\textbf{Outlook} \hspace{0.3cm}
The physics of soft and adaptive imbibition, i.e., capillary-driven liquid transport in responsive -- deformable and swellable -- structures, remains far from being completely understood. \reviewchange{Whereas Lucas-Washburn diffusive kinetics can be observed for a range of systems, the quantitative prediction of liquid front evolution in these systems is generally not possible, as it strongly depends on the geometry and other system properties}. To date, even imbibition in seemingly simple configurations such as \reviewchange{non-parallel} elastic fibers or straight elastic corners/wedges \reviewchange{has not yet been} investigated. \reviewchange{Understanding the fluid transport between non-parallel elastic fibers can provide insights for modeling, optimization, and prediction of flow dynamics in more complex porous networks, e.g. paper, or nanofiber mats  \cite{10.1016/j.colsurfa.2021.127450, 10.1016/j.ijheatmasstransfer.2023.125117, 10.1007/978-3-032-26801-3_6}, that can be used to increase spray cooling efficiency}. \reviewchange{Open-surface flows in rigid corners are known to be governed by multiple mechanisms that can occur at different time scales \cite{10.1016/j.cocis.2022.101575}.} \reviewchange{Extending the existing mathematical models of corner flows by taking deformability of corners into account can help to better comprehend flows in soft folds, intersections of soft fibers, and soft rectangular channels}. \reviewchange{Since such configurations represent} a simple building block of a deformable non-circular pore, we anticipate that subgrid models of such building blocks can be of great help for models that are expected to predict liquid front propagation at different length scales: a main liquid front and rivulets accompanying it due to the surface roughness. 

\reviewchange{The majority of theoretical and numerical works describing coupled imbibition and swelling processes in the elements of porous matrices use empirical models of swelling. In those models, the radius of the pore or another characteristic size is prescribed as a function of time \cite{10.1017/jfm.2020.219, 10.1021/acs.langmuir.2c00318}}. The full comprehension of imbibition into capillaries, channels, or bundles of objects, accompanied by their swelling, requires the coupling of physics-based models of swelling (such as the models relating the expansion of fibers with the moisture contents \cite{10.1016/j.ijsolstr.2020.02.033} and models describing the swelling of polymer brushes by taking into account the Flory–Huggins free energy per brush monomer \cite{10.1140/epjst/e2020-900231-2}) with the equations describing the fluid flow and, if applicable, the deformation of the substrate. \reviewchange{We note that Flory-Huggins theory is extensively used in the problems of poroelasticity \cite{10.1017/jfm.2025.10977, 10.1016/j.msec.2017.02.155}, where the description of liquid-medium interactions is limited to the analysis of effective properties.}  

Phase change, naturally inherent to open surface flows, can significantly alter imbibition, \reviewchange{such that it deviates} from the LW-scaling. While many configurations -- as highlighted above -- are still completely unexplored even in the absence of phase change, existing models of soft imbibition could benefit from taking phase change phenomena (e.g. evaporation, freezing, solidification) into account and existing models describing phase change-limited imbibition could take advantage of current approaches of incorporating softness effects \cite{10.1615/interfacphenomheattransfer.2019031166, 10.1140/epjst/e2020-000011-y, 10.1515/cppm-2024-0070}.

In addition, at small scales, the effect of surface forces can become dominant \cite{10.1039/C5NR04462F} and their impact is to be elucidated as well. For nanoscale pores, preadsorbed immobilized liquid layers bound to walls are expected to change the effective radius of pores and hence impact the imbibition dynamics \cite{10.1103/PhysRevE.79.067301, 10.1073/pnas.2318386121}. \reviewchange{Surface forces are taken into account when modeling wetting of corner-containing geometries in Refs.~\cite{10.1016/0021-9797(92)90171-H, 10.1006/jcis.2001.7562}. No softness for those cases has been accounted for or its consideration was limited to wetting statics \cite{10.1063/5.0086967}}.

\vspace{1em}
\textbf{Acknowledgments} \hspace{0.3cm} 
This work was funded by the German Research Foundation (DFG) within the priority program SPP 2171 (Grant No.~422792679).

\section{Adaptive wetting on the nano- and microscale}
\label{sec:Hormozi_Meltschoch_Klitzing}
Mohammad Ali Hormozi, \reviewchange{Amin Rahimzadeh}, Mona Meltschoch and Regine von Klitzing \\
\textit{Institute for Condensed Matter Physics, Technical University of Darmstadt}\\

\textbf{Introduction}\hspace{0.3cm} In the macroscopic limit, \reviewchange{the classical Young equation (\ref{eq:youngs_law}) \cite{10.1098/rstl.1805.0005}} provides the natural thermodynamic reference state for a liquid on a smooth, rigid and chemically homogeneous surface but this relation is best understood as \reviewchange{an ideal} limiting description. Once the relevant dimensions shrink toward the \reviewchange{micro- and nanometer scale,\footnote{In the following referred to as \enquote{microscale.}}} deviations from ideality become increasingly important. They can arise from line tension\reviewchange{, i.e., the excess free energy per unit length associated with the three-phase contact line}, disjoining pressure, contact-line friction, residual surface heterogeneity, and history-dependent changes in the solid--vapour and solid--liquid interfacial energies \cite{10.1103/RevModPhys.57.827,10.1103/RevModPhys.81.739, 10.1017/S0022112086000332,10.1007/978-3-032-26801-3_11}.

From the perspective of adaptive wetting, this \reviewchange{microscale regime} is especially important because nominally secondary effects become experimentally visible. \reviewchange{A microscale droplet} is small enough for gravity to be negligible, yet large enough to remain accessible to optical and scanning-probe methods. It is therefore an ideal test object for distinguishing between thermodynamic wetting, pinning-dominated wetting, and genuinely adaptive wetting, where the \reviewchange{interface properties} evolve during the experiment. Rather than viewing \reviewchange{wetting on small scales} as a reduced version of \reviewchange{classical macroscale wetting,} it is more useful to regard it as a bridge between macroscale capillarity and molecular-scale interfacial physics \cite{10.1103/RevModPhys.81.739,10.1007/978-3-032-26801-3_11}. 

In this context, a coherent progression emerges. A first step is to establish how \reviewchange{microscale droplets} wet carefully prepared, nominally static solid substrates, where surface heterogeneity is minimized in order to isolate the residual size dependence of wetting. A second step is to move to systems in which the interfaces are no longer static because surfactant adsorption progressively modifies the surface energies during spreading and retraction. This can \reviewchange{naturally lead} to autophobic wetting \cite{10.1021/la0629936,10.1021/acs.langmuir.8b00513,10.1021/acs.langmuir.0c03571}, where a droplet changes the substrate region ahead of its own contact line and thereby creates the conditions for retraction. A third, still open step is to investigate \reviewchange{microscale droplets} on deliberately adaptive substrates whose charge, chemistry, softness, swelling state, or topography evolves in response to wetting. This section follows this progression because it mirrors a broader conceptual route in the field: from passive solids, to droplets that actively condition the solid, and finally to surfaces that are themselves designed to respond dynamically to liquid contact \cite{10.1002/admi.202500537, 10.1007/978-3-032-26801-3_11,10.1021/acs.langmuir.6c02165}. 

\vspace{1em}
\textbf{\reviewchange{Microscale} wetting on smooth solid substrates} \hspace{0.3cm}
A useful entry point into adaptive wetting is the simpler but still nontrivial problem of \reviewchange{microscale droplets} on nominally smooth, chemically uniform solids. This problem is deceptively subtle. Even when the solid is prepared with great care, \reviewchange{microscale droplets} remain highly sensitive to nanometric asperities, chemical inhomogeneities, and the path by which the droplets were formed. For this reason, recent work has emphasized the preparation of model surfaces with extremely low defect density and the use of high-resolution methods that directly resolve droplet profiles rather than inferring them from ensemble averages \cite{10.1002/admi.202500537,10.1007/978-3-032-26801-3_11}.

A particularly instructive example is provided by ultra-smooth phenyltrichlorosilane (PTCS)-silanized silicon substrates, where a post-silanization treatment combining solvent sonication with a poly(vinyl alcohol) (PVA) peel-off step was used to remove loosely bound silane aggregates and thereby minimize pinning sites \cite{10.1002/admi.202500537}. \reviewchange{This study shows} the peel-off treatment reduces the root-mean-square roughness to the sub-nanometer range and strongly increases the characteristic spacing between residual defects, creating a platform on which \reviewchange{microscale} wetting could be studied with substantially reduced contact-line frustration\reviewchange{, i.e., reduced hindrance of the contact line from reaching its equilibrium configuration due to surface defects and heterogeneities}. Atomic force microscopy is then used to image \reviewchange{microscale droplets} of low-vapor-pressure liquids and to extract droplet profiles and contact angles with high spatial resolution. Importantly, the circularity of the contact line improves markedly on the peel-off-treated surfaces compared with untreated silanized coatings, which underscores how strongly \reviewchange{microscale} wetting depends on even sparse nanoscale defects \cite{10.1002/admi.202500537}.

The central observation is that the contact angle is not constant across the micrometer range. Instead, for PEG200, ethylene glycol, and glycerol droplets, the contact angle increases nonlinearly with droplet size and only \reviewchange{converges to a limiting} state value once the base diameter exceeds a characteristic threshold. This critical base diameter is liquid-dependent and in the range of several micrometers. The corresponding \reviewchange{limiting} microscopic contact angles remains below \reviewchange{the respective} macroscopic advancing values and close to the receding or relaxed values of the same systems \cite{10.1002/admi.202500537}. This result is important for two reasons. First, it shows that the \reviewchange{microscale} regime cannot simply be collapsed into a single ``macroscopic'' angle. Second, it demonstrates that a characteristic crossover length from size-dependent to \reviewchange{limiting size-independent} contact angle persists even on very smooth, reproducible surfaces.
The interpretation proposed for this crossover is especially relevant to the broader adaptive-wetting narrative. Rather than assigning the full size dependence to classical nanoscale corrections such as line tension or disjoining pressure, the work frames the observed dependence in terms of droplet history, coalescence, viscous dissipation, and contact-line pinning. During condensation- or impingement-mediated droplet growth, \reviewchange{the reduction in liquid--vapour interfacial area provides the capillary driving force for relaxation of the merged droplet. On heterogeneous surfaces, contact-line motion is hindered by local pinning barriers and proceeds through thermally activated depinning events \cite{10.1103/PhysRevLett.116.184502}. For small droplets, the capillary energy available per pinning site is comparable to the barrier height, and the short contact line samples only a few defects, so depinning rates are low and relaxation times correspondingly long. The merged droplets can therefore retain a lower contact angle over experimentally accessible timescales. As the droplet size increases, the available capillary energy grows relative to the pinning landscape and contact-line retraction toward the steady-state microscopic angle becomes fast enough to be observed} \cite{10.1002/admi.202500537,10.1007/978-3-032-26801-3_11}.

This emphasizes that \reviewchange{microscale} wetting is path-dependent even on nominally inert solids. The droplet does not merely probe a fixed equilibrium; it carries a formation history. In practice, this means that \reviewchange{microscale} wetting measurements become sensitive not only to the chemistry of the substrate, but also to the deposition route, local defect distribution, and the dynamical sequence by which contact-line distortions are created and released. The experiments already \reviewchange{reveal} the importance of dynamical state variables that become even more central once interfacial adsorption, surface restructuring, or substrate response is introduced.

A large body of work has shown that once droplets shrink toward nanometer dimensions, multiple competing corrections become relevant. Among the most widely discussed are line tension,
and disjoining-pressure effects associated with precursor or thin-film interactions near the contact line \cite{10.1103/RevModPhys.57.827,10.1103/RevModPhys.81.739,10.1021/acs.langmuir.7b01156,10.1103/PhysRevLett.123.094501}.

At the same time, even \reviewchange{angstrom}-scale roughness or sparse chemical defects can generate pinning forces that are negligible for millimeter droplets but decisive for small droplets. This has motivated further extensions in which the local force balance includes a pinning contribution $f_\mathrm{p}$,
\begin{equation}
\cos\theta=\cos\reviewchange{\theta_\mathrm{eq}}-\frac{\kappa}{\reviewchange{\gamma} r}-\frac{f_\mathrm{p}}{\reviewchange{\gamma}},
\end{equation}
\reviewchange{where $\theta$ is the static contact angle, $\theta_\mathrm{eq}$ is the equilibrium contact angle according to Young´s equation, $\gamma$ is the liquid-vapor interfacial tension, $\kappa$ is a line tension and r is the droplet radius.}
More generally, this emphasizes a history-dependent resistance associated with metastable contact-line states \cite{10.1063/1.447337,10.1021/la402932y,10.1021/acs.langmuir.6b03792}. In this view, size-dependent contact angles need not originate solely from a genuine curvature correction to the equilibrium free energy; they may also reflect the increasing inability of a short contact line to average over disorder.

This distinction is especially important for the \reviewchange{microscale} regime. Classical line-tension and disjoining-pressure ideas are most compelling at nanometric scales, yet many experimental datasets in the \reviewchange{nano- to micrometer} range do not collapse cleanly onto a single line-tension picture. Instead, they often reveal a convolution of local heterogeneity, nucleation history, and dynamic relaxation. Applying different deposition routes, including condensation or impingement from a heated reservoir, inkjet printing, and solvent exchange give \reviewchange{microscale droplets} of similar size but different interfacial histories. Therefore their contact angles differ. In that sense, the deposition method is not merely a technical detail; it is part of the wetting problem itself \cite{10.1007/978-3-032-26801-3_11}.

A further limitation of purely macroscopic wetting descriptions appears in the vicinity of a moving contact line. Even on smooth solids, the local \reviewchange{dynamic} contact angle depends on contact-line speed. In the hydrodynamic picture, this is commonly captured by the Cox--Voinov relation [cf.~Eq.~(\ref{eq:cox})],
\begin{equation}
\reviewchange{\theta_\mathrm{d}}^3=\reviewchange{\theta_\mathrm{eq}}^3+9\,\mathrm{Ca}\ln\left(\reviewchange{\frac{L_\mathrm{macro}}{L_\mathrm{micro}}}\right),\label{eq:standard_cox_voinov}
\end{equation}
\reviewchange{where $\theta_\mathrm{d}$ is the dynamic contact angle, $\mathrm{Ca}=\eta v_\mathrm{cl}/\gamma$ is the capillary number with the dynamic viscosity $\eta$ and the contact--line speed $v_\mathrm{cl}$. The quantities $L_\mathrm{macro}$ and $L_\mathrm{micro}$ respectively are macroscopic and microscopic cutoffs related to slip or molecular scales \cite{10.1017/S0022112086000332,10.1103/RevModPhys.81.739}.} The practical consequence is clear: if droplets are created through coalescence, condensation, or evaporation, then a size-dependent apparent contact angle may encode not only thermodynamic size effects but also ongoing relaxation or transient contact-line motion. This is particularly relevant for AFM-based studies, where the same techniques that provide nanometric vertical resolution also make it possible to observe distortions of the contact line and near-contact-line profile that would remain hidden in top-view optics alone \cite{10.1021/nn5046486,10.1063/5.0058608,10.1007/978-3-032-26801-3_11}. \reviewchange{Also consider the discussions of dynamic wetting in Sections \ref{sec:Kummer_Miao} and \ref{sec:Badr_Schmid}.}

The broader lesson is that \reviewchange{microscale} wetting on solids is already a multiscale inverse problem. A measured contact angle may reflect line tension, disjoining pressure, pinning, contact-line friction, coalescence history, or a combination of these effects. This is precisely why the move toward adaptive wetting is conceptually productive. Once the solid is allowed to change during the experiment, these same mechanisms do not disappear; rather, they become embedded in a richer framework where the substrate enters as an evolving degree of freedom. The static microscale problem therefore serves as a controlled baseline against which genuinely adaptive effects can later be identified \cite{10.1002/admi.202500537,10.1007/978-3-032-26801-3_11,10.1021/acs.langmuir.6c02165}.

\vspace{1em}
\textbf{Autophobic wetting as adsorption-controlled adaptive wetting } \hspace{0.3cm}
Surfactant-loaded water droplets provide a particularly clear realization of adaptive wetting\reviewchange{. T}he surfactant molecules adsorb at all three relevant interfaces and thereby introduce time-dependent surface energies during wetting. The droplet continuously generates a transient interfacial state ahead of and beneath its own contact line. During autophobic wetting, after initial spreading, the droplet retracts because surfactant adsorption has rendered the preconditioned surface less wettable to the same liquid \cite{10.1021/acs.langmuir.6c02165}.

\reviewchange{Ref.~\cite{10.1021/acs.langmuir.6c02165} performs a} systematic sessile-droplet study, spanning milliseconds to minutes and multiple oppositely charged surface--surfactant combinations. The chosen systems include the cationic surfactant C$_{14}$TAB on negatively charged or negatively charge-regulating substrates, namely solvent-cleaned silicon (SCSI), plas\-ma-cleaned silicon (PCSI), and mica, as well as the anionic surfactant SDS on a positively charged TPAS-modified surface. This choice is important because it moves beyond the most common single-system picture and asks which features of autophobicity are generic and which depend on substrate charge regulation, fixed charge, and surfactant polarity.

\begin{figure}[htbp]
    \centering
    \includegraphics[width=\columnwidth]{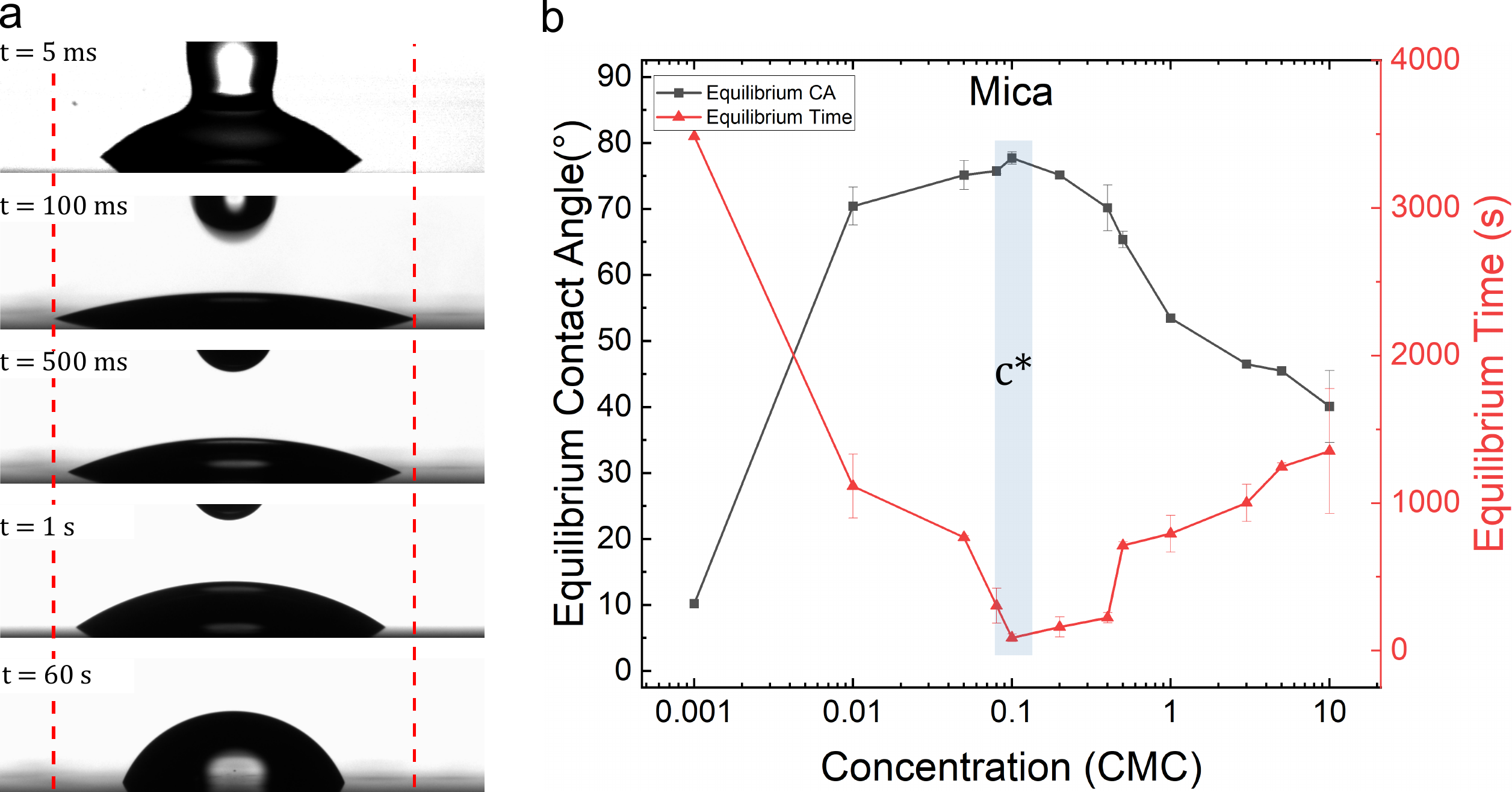}
    \caption{\reviewchange{Summary of the characteristic autophobic wetting behavior of C$_{14}$TAB on mica adapted from \cite{10.1021/acs.langmuir.6c02165} with permission. Copyright American Chemical Society 2026. Left: representative side-view images illustrating the evolution from the initial spreading stage to long-time retraction. Right: apparent equilibrium contact angle and equilibration time as functions of normalized surfactant concentration, showing a maximum in the equilibrium contact angle and a minimum in the equilibration time near the characteristic sub-cmc concentration $c^\ast$.}}
    \label{fig:roadmap_autophobic}
\end{figure}

Several results are especially relevant for a roadmap discussion. First, time-resolved contact-angle measurements show that the apparent equilibrium contact angle depends non-monotonically on surfactant concentration: it rises from very dilute conditions, reaches a maximum at a characteristic sub-cmc concentration $c^\ast$, and then decreases again at higher concentrations. At approximately the same concentration, the apparent equilibration time reaches a minimum \cite{10.1021/acs.langmuir.6c02165}. This indicates that autophobicity is strongest when enough surfactant is present to make the surface hydrophobic, but still well below the cmc, where the formation of micelles again promotes the hydrophilisation of the substrate. More generally, for an efficient autophobic effect\reviewchange{,} interfacial supply, adsorption kinetics, and solid modification have to be most efficiently coupled. Second, high-speed measurements reveal that the early spreading regime changes qualitatively with concentration. At low concentrations, the droplet can pass from rapid inertial spreading into a slower Tanner-like regime before retracting, whereas near and above $c^\ast$ retraction can begin almost immediately after the inertial stage because surfactant redistribution and interfacial stresses rapidly oppose further spreading \cite{10.1021/acs.langmuir.6c02165}. \reviewchange{These characteristic time- and concentration-dependent trends are summarized in Fig.~\ref{fig:roadmap_autophobic}.}

Third, the long-time contact-line dynamics can no longer be described satisfactorily by a Cox--Voinov model with a constant capillary driving force, except in the high-concentration limit where the effective interfacial state has largely stabilized. At low and intermediate concentration, the data are captured much better by an adaptive Cox--Voinov-type model in which the effective Young force evolves in time as the energies of the solid--liquid (SL) and solid--vapour (SV) interfaces relax on different time scales. \reviewchange{In the formulation proposed in Ref.~\cite{10.1021/acs.langmuir.6c02165}}, the instantaneous contact-angle contribution becomes bi-exponential,
\begin{equation}
\theta^2(t)=\theta_\infty^2+\Delta\reviewchange{\tilde{\gamma}_\mathrm{sv}}e^{-t/\tau_\mathrm{sv}}-\Delta\reviewchange{\tilde{\gamma}_\mathrm{sl}} e^{-t/\tau_\mathrm{sl}},
\end{equation}
\reviewchange{where $\theta_\infty$ is the long-time limit of the instantaneous contact angle, $\Delta\tilde{\gamma}_\mathrm{sv}$ and $\Delta\tilde{\gamma}_\mathrm{sl}$ respectively are dimensionless SV and SL relaxation amplitudes with corresponding characteristic time scales $\tau_\mathrm{sv}$ and $\tau_\mathrm{sl}$.} Physically, this is a major step from passive wetting to adaptive wetting: the measured droplet shape becomes a readout of evolving interfacial chemistry rather than a purely hydrodynamic response to a \reviewchange{constant surface tension}.

An equally important conceptual advance is the direct attention paid to surfactant transport ahead of the apparent contact line. Previous autophobic studies often inferred the presence of a precursor or pre-wetting zone indirectly. \reviewchange{Ref.~\cite{10.1021/acs.langmuir.6c02165} also introduces} the Surfactant Carryover Length (SCL) as an operational lateral measure of how far surfactant is carried onto the not-yet-macroscopically-wetted solid. Experimentally, this is accessed by allowing an autophobing droplet to condition the surface and then using a secondary ultrapure water droplet to reveal the boundary between pristine and surfactant-modified regions. The resulting SCL increases only weakly at very low concentration, rises sharply in the interval between $c^\ast$ and the cmc, and then saturates above the cmc \cite{10.1021/acs.langmuir.6c02165}. This concentration dependence directly supports the interpretation that the SV interface is preconditioned by surfactant carried outward from the LV interface in a thin carrier film, and that this preconditioning is what ultimately halts spreading and drives retraction.

Seen from a roadmap perspective, autophobic wetting is therefore more than a special surfactant effect. It is a model system for adaptive wetting because it contains, in one relatively accessible geometry, all of the ingredients that the broader field seeks to control: time-dependent interfacial energies, cross-interface transport, evolving substrate state, contact-line hydrodynamics, and multiscale kinetic coupling. It also clarifies why \reviewchange{microscale} wetting studies on nominally static solids were a necessary precursor. Without first understanding how small droplets respond to pinning, dissipation, and formation history, it would be difficult to isolate the genuinely adaptive contribution that arises when adsorption modifies the substrate itself \cite{10.1002/admi.202500537,10.1007/978-3-032-26801-3_11,10.1021/acs.langmuir.6c02165}.


\vspace{1em}
\textbf{Outlook} A central challenge for future work is to separate genuine adaptive wetting from the small-scale effects that already complicate \reviewchange{microscale} wetting on nominally static solids. Line tension, disjoining pressure, pinning, contact-line friction, and deposition history can all produce size-dependent contact angles before any deliberate substrate response is introduced. Therefore, adaptive wetting at the \reviewchange{nano- and micrometer scale} requires more than new responsive materials; it also requires better experimental baselines. A practical route is to combine high-resolution droplet-shape measurements with more quantitative surface characterization, including Kelvin probe force microscopy and streaming-potential measurements, so that electrostatic boundary conditions and their environmental dependence are known more directly. This is particularly important for charged, charge-regulating, or surfactant-conditioned surfaces, where small variations in surface state can strongly affect \reviewchange{microscale droplets} \cite{10.1002/admi.202500537,10.1007/978-3-032-26801-3_11,10.1021/acs.langmuir.6c02165}.

A second priority is improved experimental control over droplet formation and stability. At the microscale, the deposition route is part of the wetting problem itself: condensation, coalescence, inkjet printing, and solvent exchange can generate droplets with similar final size but different interfacial histories. Future experiments should therefore treat deposition as a controlled variable rather than a technical detail. This includes expanding the range of AFM-stable liquids beyond classical low-volatility model liquids, for example toward ionic liquids or high-dielectric polar liquids, while carefully separating electrostatic effects from viscosity, van der Waals interactions, and contact-line relaxation. In parallel, more controlled deposition strategies, including weak surfactant tuning or electrostatic assistance during droplet formation, could reduce stochastic initial conditions and make \reviewchange{microscale} wetting data more reproducible.

On the modeling side, the main opportunity is to move from descriptive fits toward independently constrained physical parameters. For \reviewchange{microscale droplets} formed by coalescence, energy-balance models should be extended to include repeated merging events, adhesion losses, contact-line friction, and other dissipation channels that \reviewchange{set the rate at which a small droplet relaxes toward its steady microscopic angle}. For autophobic wetting, adaptive Cox--Voinov-type models should be connected more directly to adsorption kinetics, surface charge, and independently measured interfacial properties. Such models would make it possible to extract physically meaningful time scales and amplitudes rather than treating them only as effective fitting parameters. The same strategy should also be transferable to other systems with time-dependent boundary conditions, including electrowetting, particle-laden interfaces, Pickering systems, microgel solutions, and thermoresponsive coatings.

Conceptually, the field should move toward experiments that resolve not only where a droplet is, but also how the substrate state evolves around it. This requires correlating optical droplet dynamics, AFM or other scanning-probe measurements, local surface-potential mapping, and chemical or spectroscopic information near moving contact lines. Such combined approaches would allow \reviewchange{one to directly compare } \reviewchange{micro- and macroscale} hysteresis, test electrostatic double-layer concepts at small scales, and reveal precursor or carryover regions that are otherwise only indirectly \reviewchange{inferred}. Ultimately, the goal is to establish design rules for surfaces whose charge, chemistry, softness, swelling state, or topography responds predictably to wetting. This would connect fundamental \reviewchange{microscale} wetting to applications in coatings, condensation, anti-fogging, printing, microfluidics, agriculture, and biomedical droplets.

\vspace{1em}
\textbf{Acknowledgments} \hspace{0.3cm} 
This work was funded by the German Research Foundation (DFG) within the priority program SPP 2171 (Grant No.\ 505842923) and the Collaborative Research Center 1194  (Grant No.\ 265191195).

\newpage
\section{Dynamics of drops with compact support}
\label{sec:Peschka}
Dirk Peschka \\
\textit{Weierstrass Institute for Applied Analysis and Stochastics, Berlin}\\

\begin{figure}[h!]
\centering
\begin{tikzpicture}[scale=0.8]
\def\fluidHeight#1{1-1/9*(#1-3.5)*(#1-3.5)}
\def\fluidHHeight#1{0.5*(1-1/9*(#1-3.5)*(#1-3.5))}
\def\xx{2.4}
\draw [fill=cyan!20,thick] plot[domain=0.5:6.5, smooth] (\x,{\fluidHeight{\x}}) -- (6.5,0) -- (0.5,0) -- cycle;

\draw [-{>[scale=1.3]}] (0,0) -- (0,1.7);
\draw [-{>[scale=1.3]}] (0,0) -- (7,0);
\draw [dotted,white,thick] (0.5,0) -- (6.5,0);

\draw [dashed] (0.5,0) -- (2,1);
\draw [dashed] (1.5,0) arc [start angle=0, end angle=atan(2/3), radius=1];
\node at (1.25,0.25) {$\theta$};

\filldraw[black] (0.5,0) circle (2pt);
\filldraw[black] (6.5,0) circle (2pt);

\node at (\xx,1.25) {$h$};
\node at (-0.3,1.65) {$z$};
\node at (7.2,0) {$\vecg{x}$};
\node at (3.66,0.45) {liquid $\Omega(t)$};
\node at (5.0,1.3) {gas};
\foreach \xxx in {0, 0.25, 0.5, ..., 6.25} {
    \draw (\xxx, -0.5) -- (\xxx + 0.5, 0);
}
\node[fill=white,fill opacity=0.75, text opacity=1, inner sep=2pt] at (3.5,-0.3) {substrate};
\node[fill=white,fill opacity=0.75, text opacity=1, inner sep=2pt] at (0.6,-0.35) {$x_-$};
\node[fill=white,fill opacity=0.75, text opacity=1, inner sep=2pt] at (6.6,-0.35) {$x_+$};
\draw[-stealth,thick,dashed] (\xx,0) -- (\xx,{\fluidHeight{\xx}});
\end{tikzpicture}
\caption{Sketch of liquid film with height \reviewchange{profile} $h=h(t,\vecg{x})$ and three-phase contact line/point $x_\pm(t)\in\partial\omega(t)$.}
\label{fig:sketch}
\end{figure}
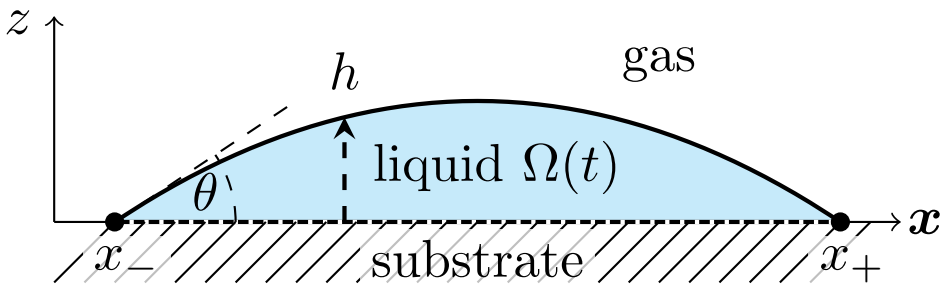

\textbf{Motivation} \hspace{0.3cm}
In adaptive wetting, substrates respond dynamically to viscous liquids moving over them. How strongly substrate adaptivity influences the wetting dynamics depends considerably on the effective interface conditions and the law for the dynamic contact angle that it produces \cite{10.1021/acs.langmuir.8b01783}.
This point of view suggests that contact-line closure laws, together with the compact-support perspective adopted here, provide a useful  framework for modelling adaptive wetting mechanisms.
In this framework, the contact line should not be treated merely as a mathematical curiosity but instead as a physical dissipation mechanism that qualitatively impacts spreading and dewetting rates, ridge breakup, and dewetting patterns, making a precise modelling of contact line dynamics essential \cite{10.1103/RevModPhys.81.739}.
In wetting, one usually considers liquid films of thickness \reviewchange{profile} $h$ 
occupying a domain
\[
\Omega(t)=\bigl\{(\vecg{x},z)\in\mathbb{R}^{d}: \vecg{x}\in\mathbb{R}^{d-1},\ 0<z<h(t,\vecg{x})\bigr\}\,.
\]
Here, one calls $\omega(t)=\{\vecg{x}\in\mathbb{R}^{d-1}:h(t,\vecg{x})>0\}$ the \emph{support of the thin film} and its boundary $\partial\omega(t)$ is the \emph{three-phase contact line} (TPCL) between liquid, solid and \reviewchange{gas} phase, see  Fig.~\ref{fig:sketch} in two spatial dimensions $d=2$. The rigid solid substrate is at $z=0$. 
The dynamics of $\Omega(t)$ is determined by a free boundary problem, where one usually considers the Navier--Stokes \reviewchange{or Stokes} equations in the unknown domain $\Omega(t)$, with boundary conditions imposed on the moving \reviewchange{liquid-gas} interface at $z = h(t,\vecg{x})$.
This problem is further complicated by the Huh--Scriven paradox, which states that a \emph{no-slip} boundary condition at $z=0$ is incompatible with a moving contact line \cite{10.1016/0021-9797_71_90188-3}. 
The thin-film model with degenerate mobility $m=\tfrac13h^3 + bh^2$ is
\begin{align}
\label{eqn:THINFILM_DP}
&\partial_t h - \nabla\cdot(m\nabla \pi)=0, 
\quad 
\pi={\delta\mathcal{E}}/{\delta h}=-\Delta h\,,
\end{align}
with energy $\mathcal{E}(h)=\int_\omega 
\tfrac{1}{2}|\nabla h|^2 + S\,\mathrm{d}V$, \reviewchange{where the parameter $b$ encodes the Navier-slip length \cite{10.1073/pnas.1820487116,10.1007/s10665-005-9020-3}.}
The surface energy $\mathcal{E}$ uses a constant $S=-\Sigma/\gamma$, with spreading coefficient $\Sigma$ and \reviewchange{liquid-air} surface tension $\gamma$ controlling the wettability of the substrate. With this sign convention, $S>0$ is partial wetting and $S=0$ is complete wetting.
This equation is solved for $h(t,\vecg{x})$ defined on $\omega(t)$ with $h=0$ on the boundary $\partial\omega(t)$. With \reviewchange{$\vecg{v}_\mathrm{cl}$} the velocity of the contact line at $\vecg{x}$ at time $t$ this implies the kinematic condition 
\begin{align}
\label{eqn:kinematic_condition}
\partial_t h(t,\vecg{x}) + \reviewchange{\vecg{v}_\mathrm{cl}}\cdot\nabla h(t,\vecg{x})=0\,,
\end{align}
for all $\vecg{x}\in\partial\omega$. 
The contact angle \reviewchange{$\theta$} is then defined through the slope at $\partial\omega$ as  $\tan\reviewchange{\theta}=|\nabla h|\ll 1$. This defines the basis for a general thin-film model with a moving contact line encoded by the time-dependent support $\omega(t)$. 

The implementation of numerical schemes for the thin-film problem with compact support is based on \emph{Arbitrary Lagrangian Eulerian} (ALE) methods \cite{10.1016/j.jcp.2015.04.041} by decomposing the solution into a referential height $H:[0,T]\times\bar{\omega}\to\mathbb{R}$ and a map $\psi:[0,T]\times\bar{\omega}\to \omega(t)$ such that 
$h\bigl(t,\psi(t,\bar{\vecg{x}})\bigr)=H(t,\bar{\vecg{x}})$ for all $\bar{\vecg{x}}\in\bar{\omega}$. Then, the numerical method constructs the pair $(H,\psi)$ and imposes $H=0$ on the fixed boundary $\partial\bar{\omega}$. There is a class of such $(H,\psi)$ representing the same height function $h$, so that usually at the core of an ALE method a certain choice needs to be made that is numerically advantageous, \emph{e.g.}\ by requiring the deformation to satisfy $\Delta\psi=0$ in the interior of $\bar{\omega}$. 

\vspace{0.5em}
\textbf{Regimes of dissipation} \hspace{0.3cm}
In the following we consider various modelling alternatives depending on various dissipative processes and their order of magnitude.
Imposing a Navier-slip boundary condition with slip length \(b\) naturally resolves the Huh--Scriven paradox and yields a hierarchy of thin-film models, from no slip \((b=0)\), through weak slip \((b=\mathcal{O}(1))\), intermediate slip \((1\ll b\ll\varepsilon^{-2})\), and strong slip \((b=\mathcal{O}(\varepsilon^{-2}))\), to the free-slip limit \((b\gg\varepsilon^{-2})\), \emph{e.g.}\ cf.~\cite{10.1007/s10665-005-9020-3}. However, the thin-film model \eqref{eqn:THINFILM_DP} has to be supplemented by a condition at the TPCL. A consistent dynamic contact-angle law in the thin-film approximation is
\begin{align}
\label{eqn:TPCL}
v_\mathrm{cl}= m_\mathrm{cl}\,\bigl(\tfrac{1}{2}|\nabla h|^2-S\bigr)\,,
\end{align}
with contact-line mobility $m_\mathrm{cl}$ and the normal velocity of the TPCL being $v_\mathrm{cl}=\reviewchange{\vecg{v}_\mathrm{cl}\cdot\vecg{n}}$ \reviewchange{where $\vecg{n}$ is the outer normal of $\omega(t)$}, \emph{e.g.}\ cf.~\cite{10.1017/S0022112006001935,10.1146/annurev-fluid-011212-140734,10.1063/1.2646754,10.1063/1.5040985}. This law even extends to $S<0$, cf.~\cite{10.1063/5.0146538}.

Both full hydrodynamic \reviewchange{Stokes} models and reduced thin-film models obey an abstract evolution equation 
\begin{align}
\label{eqn:abstract_evolution}
\dot{\vecg{q}}=-K(\vecg{q})\mathcal{E}'(\vecg{q})\,,
\end{align}
given by critical points of a Rayleighian functional $\mathcal{R} = \reviewchange{\Psi + {\mathcal{E}}'\cdot \vecg{v}}$ with the quadratic dissipation $\reviewchange{\Psi}(\vecg{q},\vecg{v})=\tfrac12 \vecg{v}\cdot K^{-1}(\vecg{q})\vecg{v}$ and its dual 
dissipation $\reviewchange{\Psi}^*(\vecg{q},\vecg{f})=\tfrac12 \vecg{f}\cdot K(\vecg{q})\vecg{f}$
with positive Onsager operator $K(\vecg{q})$, a concept that is used frequently in soft matter physics \cite{10.1016/j.colsurfa.2018.05.049,10.1088/0953-8984/23/28/284118}. \reviewchange{Here $\vecg{q}$ denotes the generalised state, $\dot{\vecg{q}}=\partial_t\vecg{q}$ its rate, $\vecg{v}$ an auxiliary rate, $\vecg{f}$ an auxiliary force, and the Onsager operator maps forces to rates.} With the law for the dynamic contact angle, we have the energy balance $\reviewchange{\tfrac{\rm d}{\mathrm{d}t}}{\mathcal{E}}=-2\Psi(h,\dot{h})=-2\Psi^*(h,\reviewchange{(-\pi,-\zeta)})$, where 
\begin{align}
\label{eqn:dissi_balance}
\Psi^*=\underbrace{\int_\omega \!\tfrac{m}{2}|\nabla \pi|^2\,\mathrm{d}V}_{\text{bulk dissipation}}\,+\!\!\!\! \underbrace{\int_{\partial\omega} \!\!\tfrac{m_\mathrm{cl}|\nabla h|^2}{2} |\zeta|^2\,\mathrm{d}A}_{\text{contact line dissipation}}\,,
\end{align}
with $\pi=-\Delta h$ and $\zeta=\tfrac{-1}{|\nabla h|}\bigl(\tfrac12|\nabla h|^2-S\bigr)$. There is also a hierarchy of thin-film models where the 
contact-line friction is \emph{weak} $m_\mathrm{cl}\gg 1$, \emph{moderate} $m_\mathrm{cl}=\mathcal{O}(1)$ or \emph{strong} $m_\mathrm{cl}\ll 1$. \\[-0.75em]
\noindent\textit{I. Weak contact line friction}\hspace{0.3cm} 
For \text{weak} contact line friction $m_\mathrm{cl}\to \infty$ Eq.~\eqref{eqn:TPCL} becomes $|\nabla h|=(2S)^{1/2}$, \emph{i.e.}\  the  contact angle is constant. This regime and law are used in various works that consider moving contact lines for mathematical analysis for partial wetting $S>0$ and complete wetting $S=0$, \emph{e.g.}\ see \cite{10.1016/j.physd.2005.06.012,10.1016/j.jde.2008.06.005}. \\[-0.75em]

\noindent\textit{II. Moderate contact line friction} \hspace{0.3cm} 
For moderate contact line friction $m_\mathrm{cl}=\mathcal{O}(1)$ we retain \eqref{eqn:TPCL}. In this limit, the dynamic law may inherit complexity through the contact line mobility $m_\mathrm{cl}$ in  \eqref{eqn:TPCL}. \reviewchange{Note that $m_\mathrm{cl}$ in \eqref{eqn:TPCL} should be} interpreted as a (positive) function of the slope, $m_\mathrm{cl}=m_\mathrm{cl}(|\nabla h|)$. 
Such a dependence produces classes of cornered flowing droplets or ridges that decay into droplets via a Rayleigh--Plateau-type instability \cite{10.1016/j.jcp.2022.111325}.\\[-0.75em]

\noindent\textit{III. Strong contact line friction} \hspace{0.3cm} 
The limiting case of strong contact line dissipation \reviewchange{$m_\mathrm{cl}\to 0$ with rescaling of time} is particularly interesting, as it produces a simple evolution equation. Given the initial support $\omega_0=\omega(t=0)$ and initial volume $\reviewchange{V_0}=\int_{\omega_0} h(t=0)\,\mathrm{d}V$, the profile at later times minimises the energy $\mathcal{E}(h(t))$ over all \reviewchange{height profiles} supported on the current $\omega(t)$ that have the prescribed volume $\reviewchange{V(t)=V_0}$. The minimiser is characterized by the Euler--Lagrange equations
\begin{align}
\label{eqn:strong_dissipation}
\pi = -\Delta h\,, \qquad \reviewchange{V_0}   = \int_\omega h \,\mathrm{d}V\,,
\end{align}
solved on $\omega$ with boundary conditions $h=0$ on $\partial\omega(t)$. Here $\pi(t)\in\mathbb{R}$ is a spatially constant pressure acting as the Lagrange multiplier for the volume constraint.
The evolution of the support then follows from \eqref{eqn:TPCL}. In \cite{10.1016/j.jcp.2022.111325} the discretization of this system \reviewchange{is} studied, with possible issues arising only from violations of the positivity of the height in the interior of $\omega$.

\vspace{1em}
\textbf{Outlook} \hspace{0.3cm}
The energy-based modelling of compactly supported thin films, and the
development of corresponding discretization schemes, is by now fairly well
understood for basic thin films and even for liquid bilayers. Several highly
relevant follow-up questions, however, remain only partially resolved or even
entirely untouched.\\[-0.75em]

\noindent
\textit{I. Dissipation potentials}\hspace{0.3cm}  Although the modelling of moving contact lines remains a slightly contentious topic, the field has matured to a point where their treatment by thermodynamic methods, \emph{e.g.}~Onsager-based variational methods, is actively pursued \cite{10.1063/1.5040985}. 
Future progress, both in physical understanding and in mathematically rigorous approaches for macroscopic systems, can be expected from systematically analysing and ultimately moving beyond the quadratic case and the two established pictures of the dynamic contact angle: the hydrodynamic Cox--Voinov law \cite{10.1007/BF01012963,10.1017/S0022112086000332} and molecular kinetic theory \cite{10.1016/0021-9797(69)90411-1,10.1016/j.jcis.2006.03.051}.

Working with non-quadratic dissipation means considering the \emph{dissipation potential} $\Psi(\vecg{q},\vecg{v})$ to be a \reviewchange{non-negative} convex functional in $\vecg{v}$ with $\Psi(\vecg{q},\vecg{0})=0$, in the sense introduced by Moreau~\cite{hal-02309448v1}. This work was the basis for Halphen \& Nguyen's theory of \emph{generalized standard materials} \cite{hal-03600755v1}, leading to the modern mathematical methods of \emph{generalized gradient systems} discussed by Mielke in \cite{10.1007/978-3-319-18242-1_5}.
The evolution in \eqref{eqn:abstract_evolution} then generalises to a subdifferential inclusion
\begin{align}
\label{eqn:generalised_gradient_flow}
\partial_t{\vecg{q}}\in\partial_{\vecg{f}}\Psi^*\!\big(\vecg{q},-\mathcal{E}'(\vecg{q})\big),
\end{align}
driven by the generalised force $\vecg{f}=-\mathcal{E}'(\vecg{q})$.
Equivalently, given the rate $\vecg{v}=\dot{\vecg{q}}$, this force is
recovered as $\vecg{f}\in\partial_{\vecg{v}}\Psi(\vecg{q},\vecg{v})$,
with energy balance \reviewchange{following from the equality case of the Fenchel--Young inequality}
\begin{align}
-\tfrac{\rm d}{\mathrm{d}t}\mathcal{E} = \vecg{f}\cdot\vecg{v}=\Psi(\vecg{q},\vecg{v}) + \Psi^*(\vecg{q},\vecg{f})\,,
\end{align}
where $\Psi^*(\vecg{q},\vecg{f})$ is the dual dissipation potential,
\emph{i.e.}\ the Fenchel conjugate of the dissipation potential
$\Psi(\vecg{q},\vecg{v})$ with respect to $\vecg{v}$. 
We also write $\vecg{f}\cdot\vecg{v}$ for the dual pairing of forces and rates.
In the quadratic case we have
$\Psi^*(\vecg{q},-\mathcal{E}')=\Psi(\vecg{q},\dot{\vecg{q}})$
and recover the usual energy balance
$\vecg{f}\cdot\vecg{v}=2\Psi=2\Psi^*$.

In the context of thin films, \eqref{eqn:dissi_balance} in fact provides an
expression for the dual dissipation potential $\Psi^*$ in the quadratic case.
The crucial constructive step here is the decomposition of forces
$\vecg{f}=(-\pi,-\zeta)$ with $\pi:\omega\to\mathbb{R}$ and $\zeta:\partial\omega\to\mathbb{R}$ and with $\vecg{v}=\dot{h}\equiv\partial_t h$ introducing the pairing
\begin{align}
\reviewchange{\mathcal{E}'(h)\cdot \dot{h}}
= \int_\omega \dot{h}\,\pi\,\mathrm{d}V + \int_{\partial\omega} \dot{h}\,\zeta\,\mathrm{d}A\,.
\end{align}
This generates numerous possibilities for extensions to physically meaningful, non-quadratic
dissipation potentials $\Psi$ or their duals $\Psi^*$ via nonlinear convex potentials such as
\[
\Psi^*(h,\vecg{f})=\int_\omega \frac{m}{2}\,|\nabla\pi|^2\,\mathrm{d}V+\int_{\partial\omega} \psi_\mathrm{cl}^*(h,-\zeta)\,\mathrm{d}A\,,
\]
where a typical potential generating hysteresis is
\begin{align}
\label{eqn:CLM_hysteresis}
\psi_\mathrm{cl}^*(h,-\zeta)=\begin{cases}
0 & |\zeta|\le F_\mathrm{cl}(|\nabla h|), \\
\infty & \text{otherwise.}
\end{cases}
\end{align}
This dual dissipation corresponds to a rate-independent dissipation potential. It generates classical hysteresis with advancing and receding contact angles via a generalised gradient flow.\\[-0.5em]

\begin{figure*}[ht!]
\centering
{\includegraphics[height=0.235\textwidth,trim=3cm 3.4cm 4cm 1.8cm,clip]{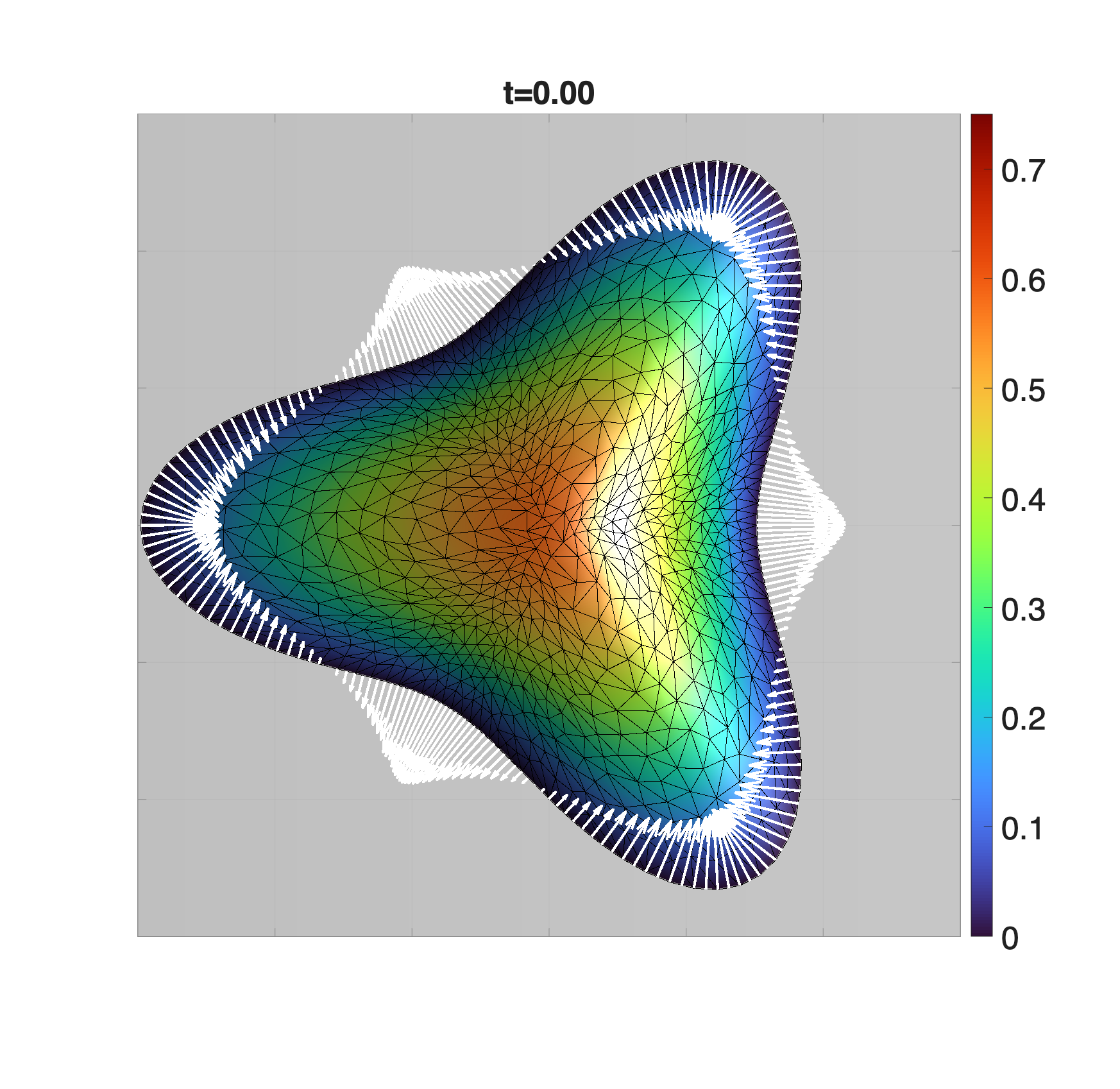}}%
{\includegraphics[height=0.235\textwidth,trim=3cm 3.4cm 4cm 1.8cm,clip]{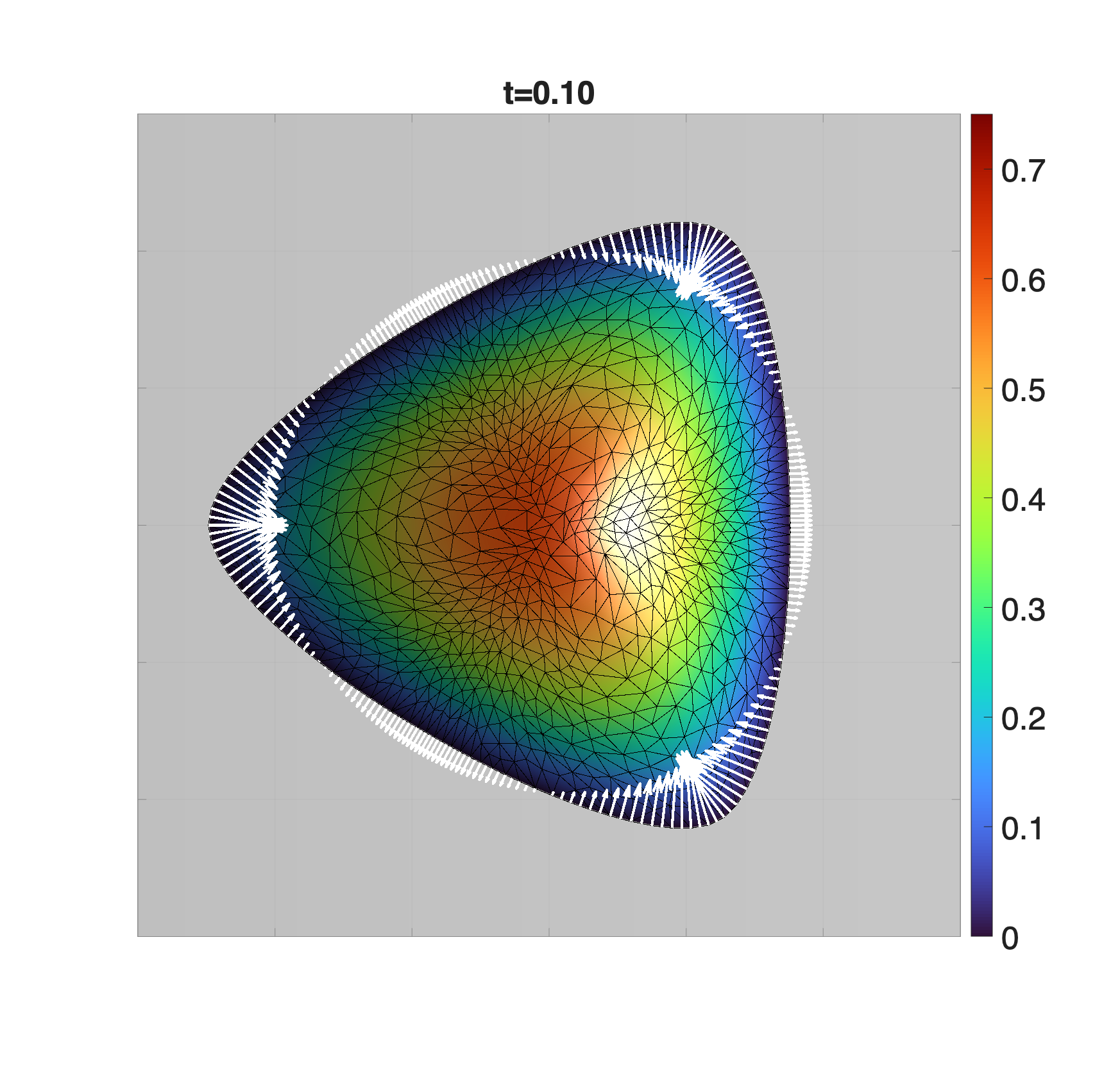}}%
{\includegraphics[height=0.235\textwidth,trim=3cm 3.4cm 4cm 1.8cm,clip]{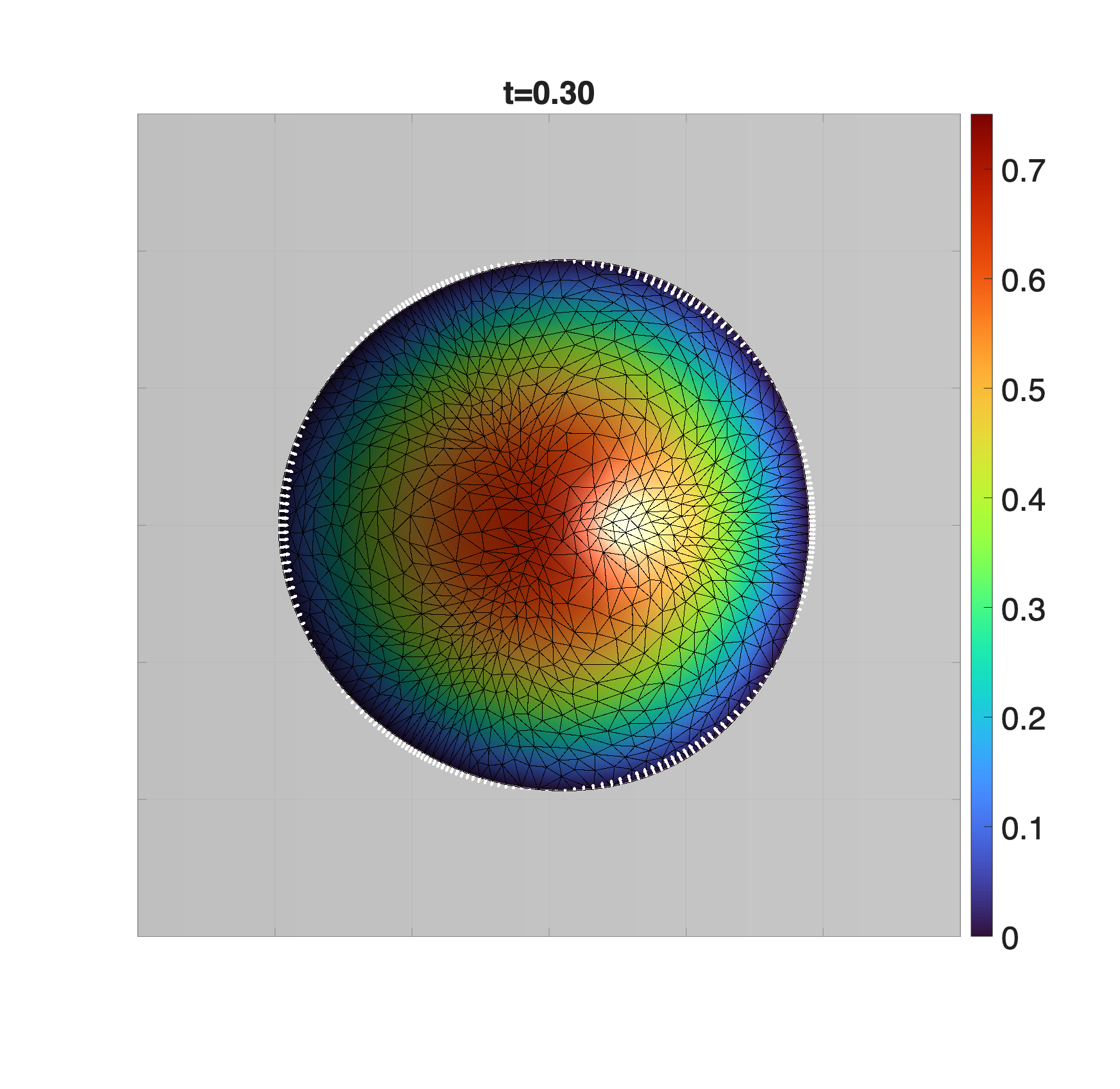}}%
{\includegraphics[height=0.235\textwidth,trim=3cm 3.4cm 1.5cm 1.8cm,clip]{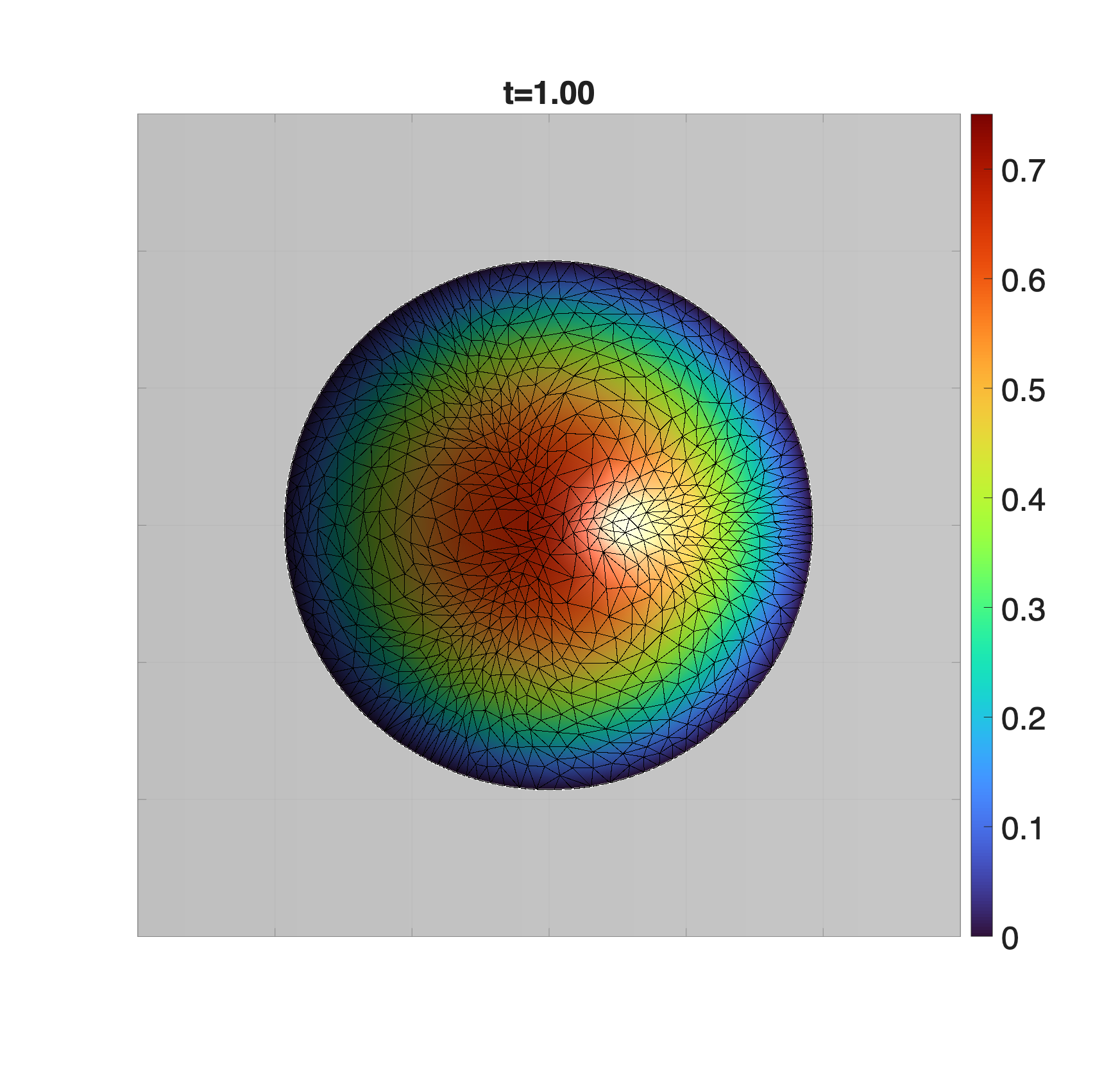}}

{\includegraphics[height=0.225\textwidth,trim=3cm 3.4cm 4cm 2.8cm,clip]{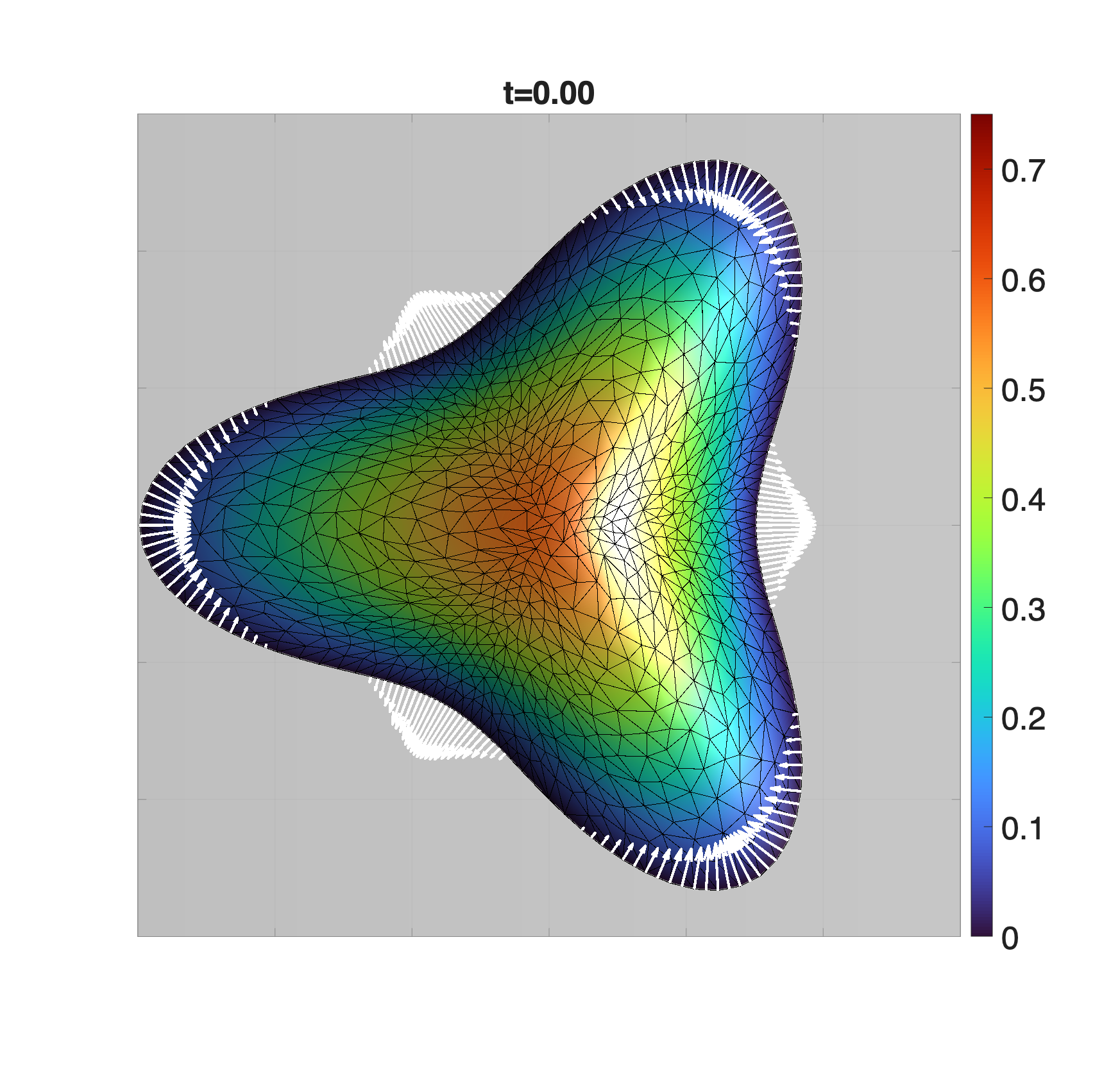}}%
{\includegraphics[height=0.225\textwidth,trim=3cm 3.4cm 4cm 2.8cm,clip]{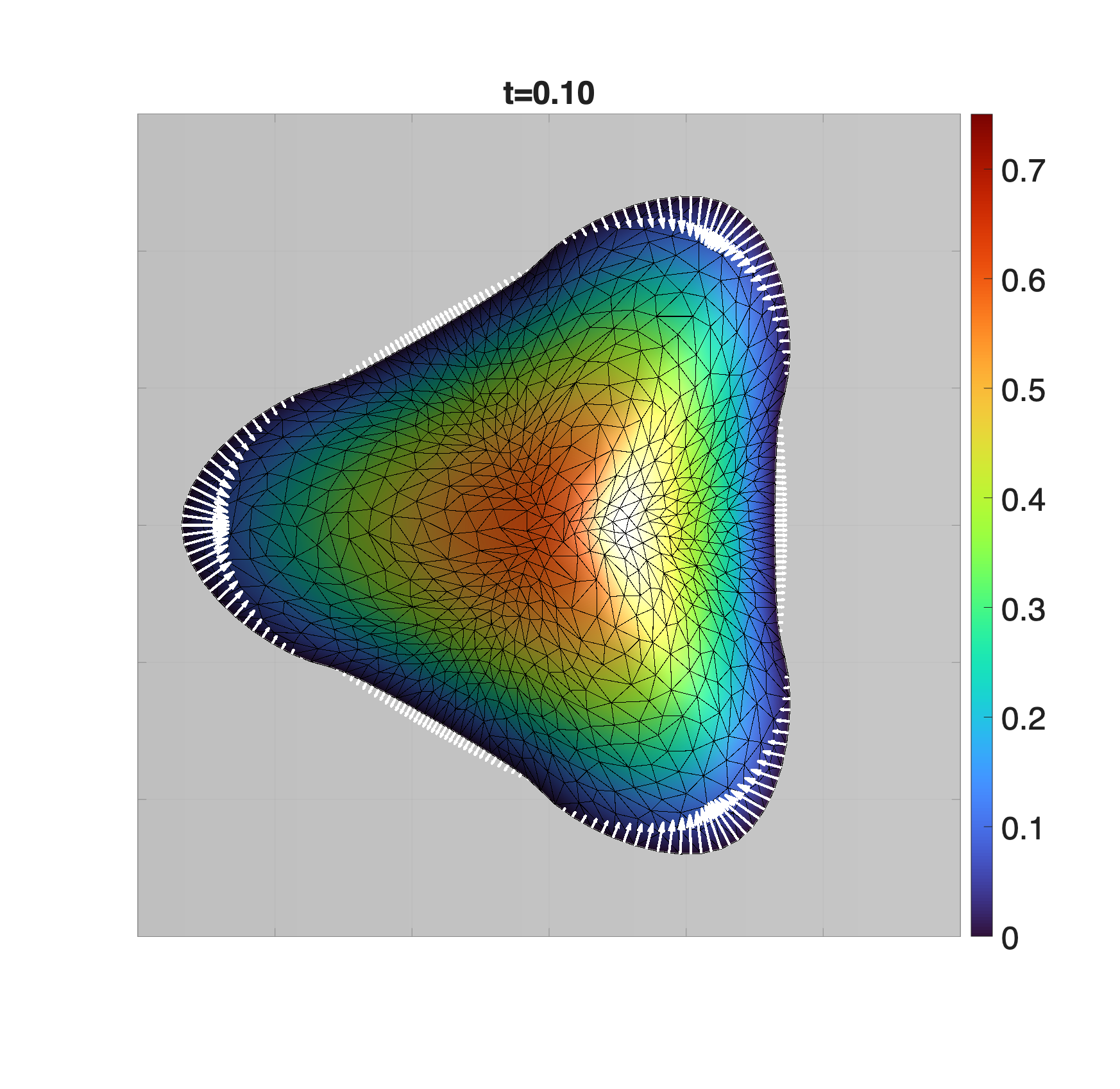}}%
{\includegraphics[height=0.225\textwidth,trim=3cm 3.4cm 4cm 2.8cm,clip]{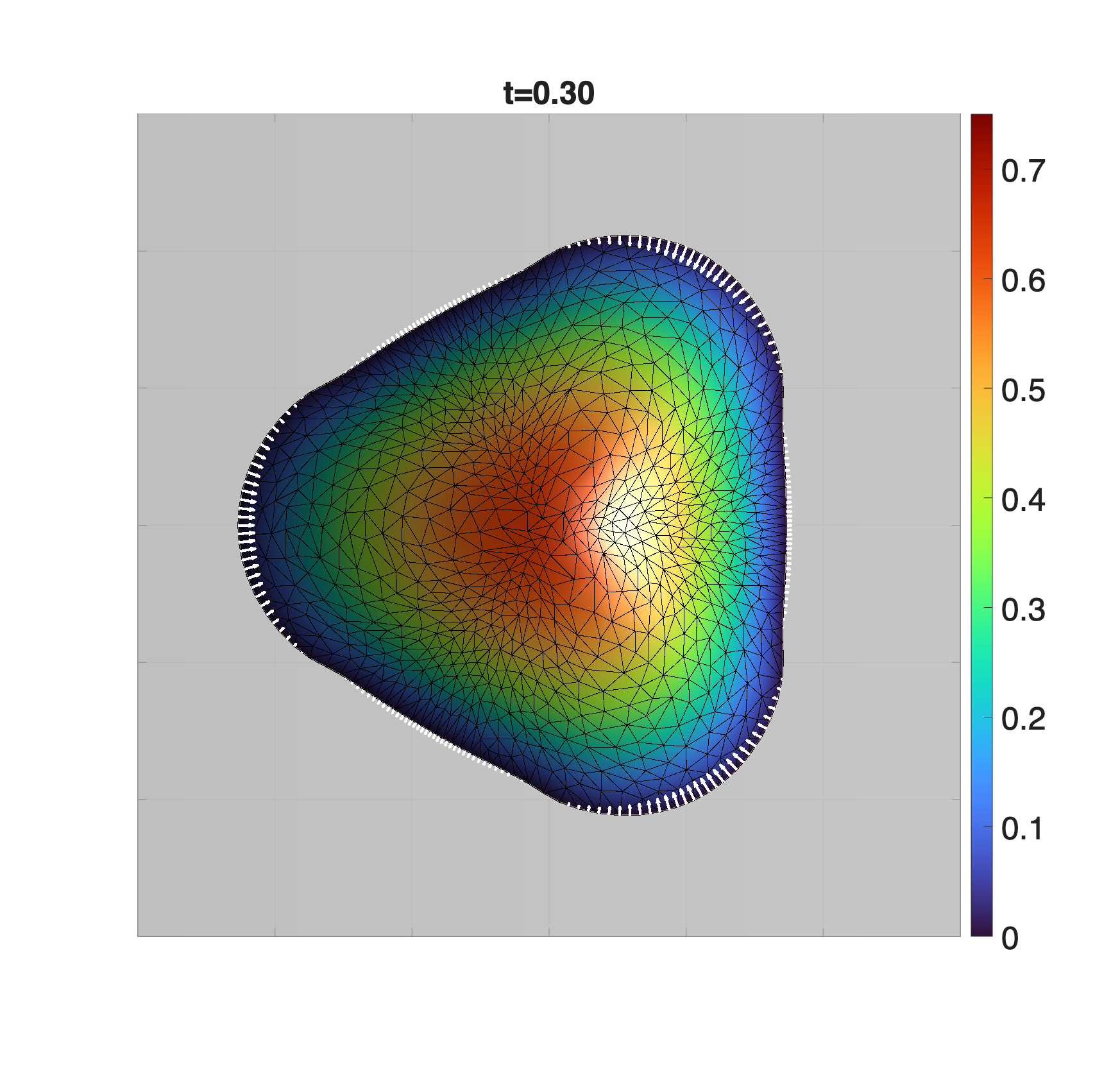}}%
{\includegraphics[height=0.225\textwidth,trim=3cm 3.4cm 1.5cm 2.8cm,clip]{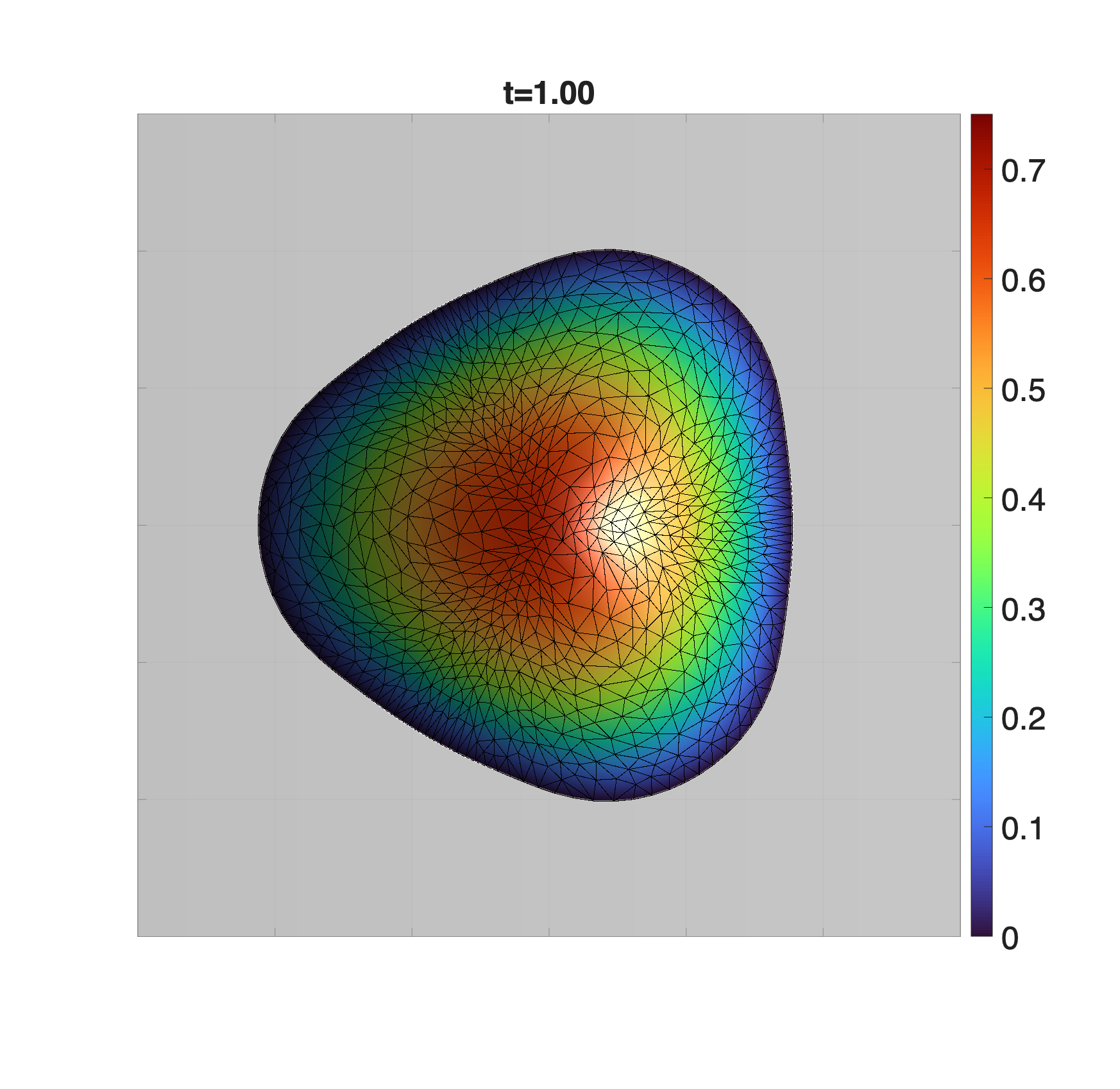}}

{\includegraphics[height=0.225\textwidth,trim=3cm 3.4cm 4cm 2.8cm,clip]{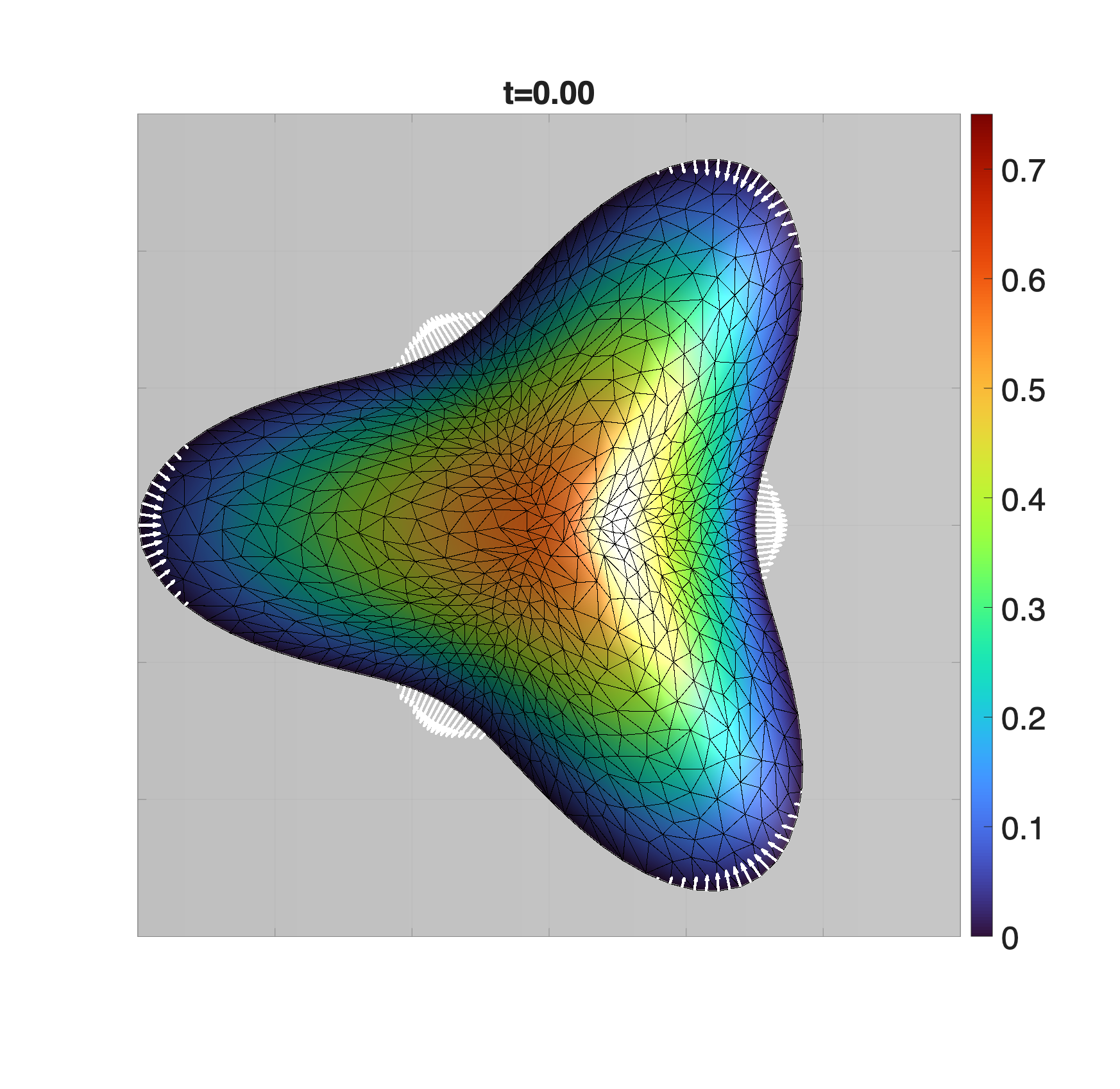}}%
{\includegraphics[height=0.225\textwidth,trim=3cm 3.4cm 4cm 2.8cm,clip]{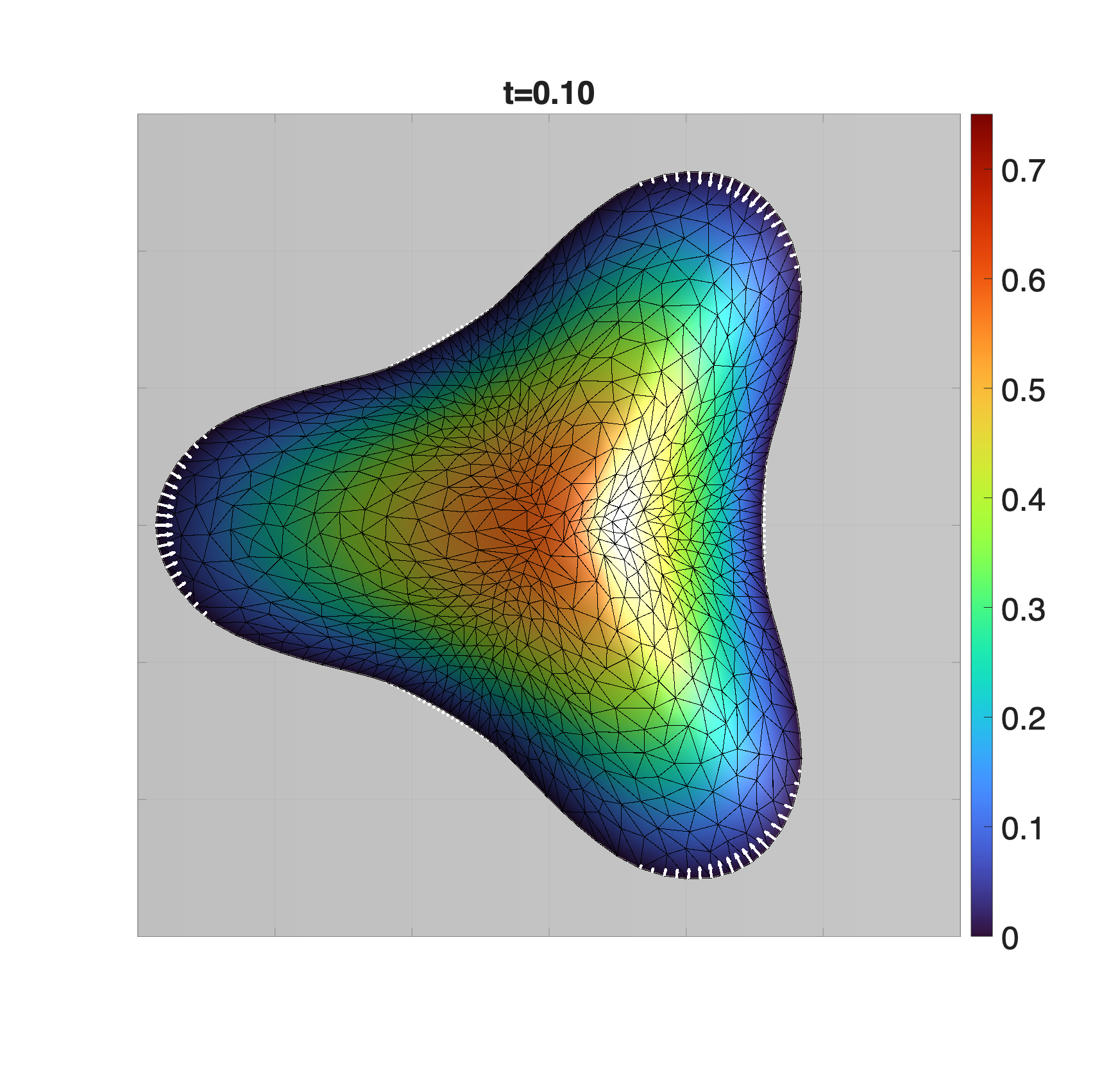}}%
{\includegraphics[height=0.225\textwidth,trim=3cm 3.4cm 4cm 2.8cm,clip]{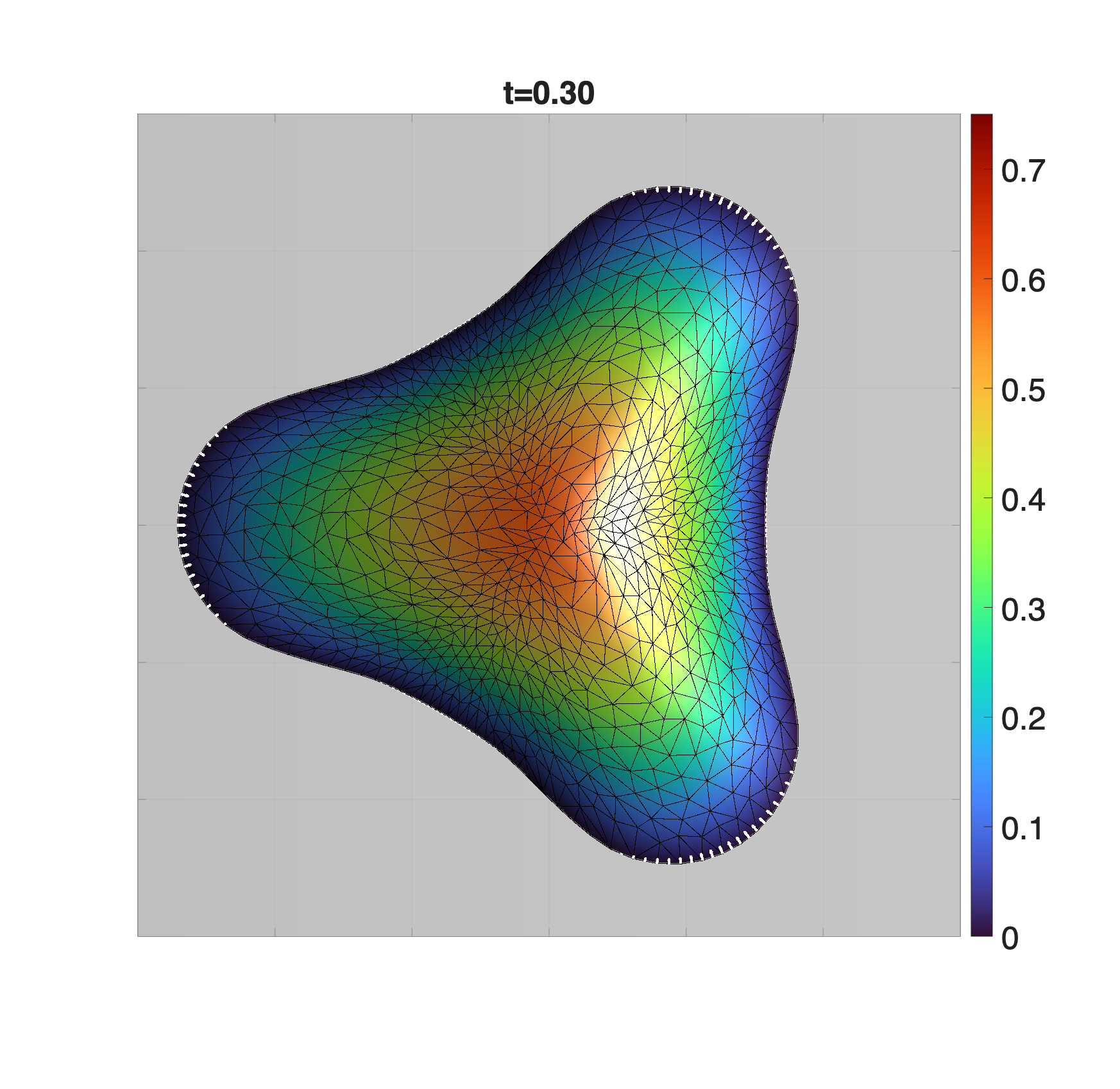}}%
{\includegraphics[height=0.225\textwidth,trim=3cm 3.4cm 1.5cm 2.8cm,clip]{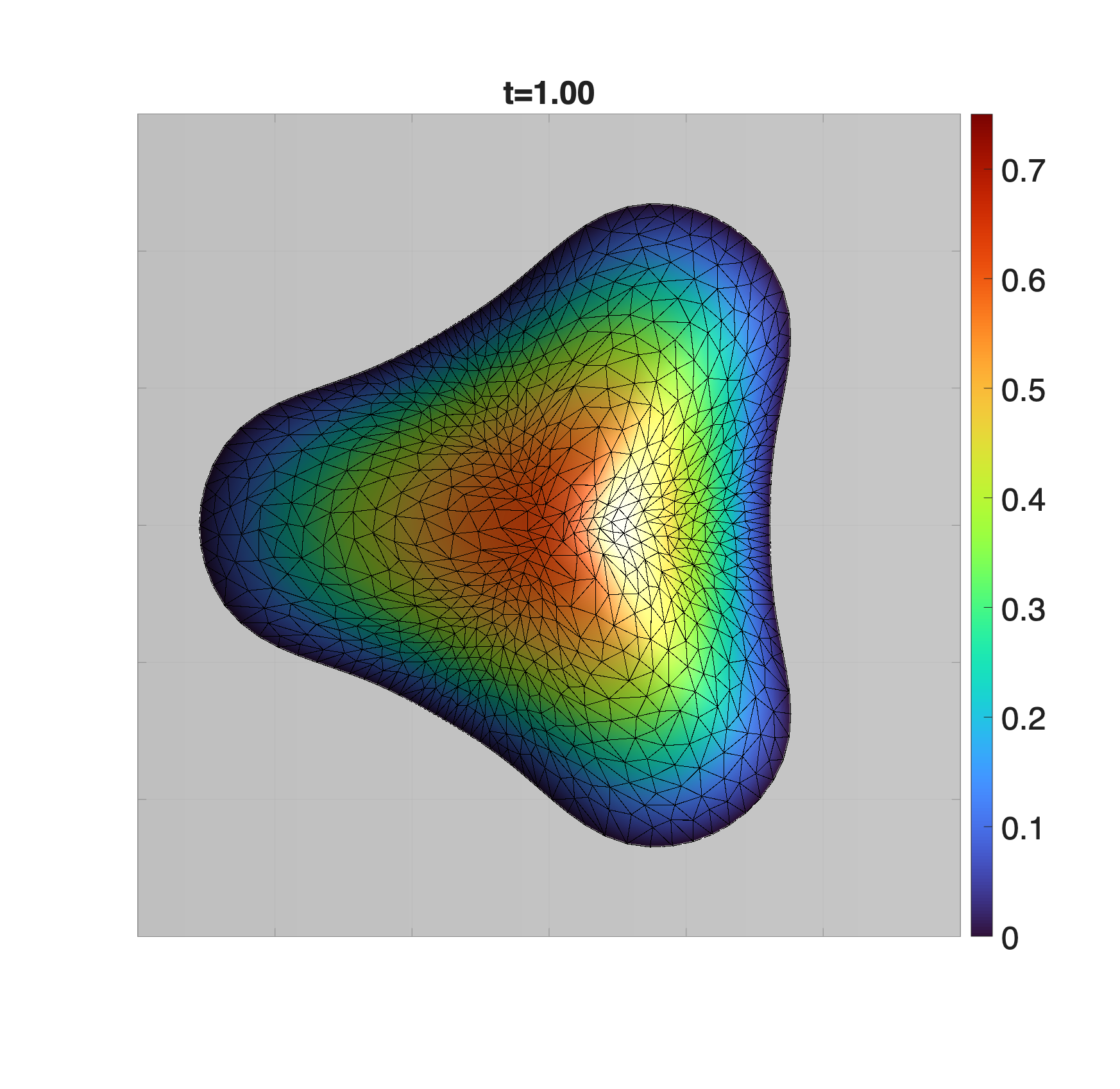}}

\caption{Drop relaxation from  initial shape $\reviewchange{\omega_0=\{(x,y)=(r\cos\vartheta,r\sin\vartheta)\in\mathbb{R}^2:0\le r < 1+\tfrac{1}{3}\cos(3\vartheta),\vartheta\in[0,2\pi)\}}$, with time progressing from (left) to (right) $t=\{0,0.1,0.3,1.0\}$, with solutions nearly stationary at $t=1$. The shading shows the height $h$ and white arrows show the normal velocity of the TPCL. Different rows show different dissipation potentials $\Psi$ in \eqref{eqn:dissipation_generalised}, \emph{i.e.}\ $m_\mathrm{cl}=3$ and $V_0=1$ and (top) $f_0=0$ (middle) $f_0=0.3$ and (bottom) $f_0=0.6$. For $f_0=0$ the drop relaxes to the global energy minimum, \emph{i.e.}\ a parabolic cap. For $f_0>0$ the contact line is pinned at a state that depends on the initial data. For larger values of $f_0$, the pinning happens closer to the initial data.}
\label{fig:sim_droplet_relax}
\end{figure*}

\noindent\textit{II. Signatures of dissipation}\hspace{0.3cm}  
Previous work \cite{10.1073/pnas.1820487116} has shown that different regimes of dissipative effects produce not merely quantitative differences but rather distinctly different wetting patterns. While this is well understood for models with different orders of Navier-slip, the influence of the order of contact line dissipation on observed dewetting patterns is largely unexplored. The central challenge here is twofold: Firstly, to model different orders of contact line dissipation within the compactly supported droplet framework, and, at the same time, to develop a numerical scheme capable of handling topological transitions such as droplet detachment and the rupture of liquid ridges. Overcoming these difficulties would further underline the importance of dynamical laws for moving contact lines, by allowing theoretical predictions to be tested directly against experiment. 
Secondly, a decisive challenge on the experimental side is to provide  measurements with independently varying Navier-slip and contact-line dissipation so that their physical impacts can be clearly separated.
For the identification of dissipative effects, classical fitting procedures might be insufficient, and instead modern data-based methods and machine learning techniques might be required to reliably identify feasible potentials $\psi^*_\mathrm{cl}$. Additionally, one should also consider upscaling techniques from molecular dynamics simulations on coarse surfaces and investigate the impact of complementary physics, \emph{e.g.}\ inertia, surface chemistry, (visco)elasticity, charge transport and deposition, during wetting.

\reviewchange{The balance between dissipation and energy and the corresponding gradient flows are key to many applications in soft-matter physics and appear in most contributions to this roadmap article. In particular, in Section~\ref{sec:Kummer_Miao}, dissipative processes associated with Navier-slip and dynamic contact angles are used in full hydrodynamic models, while Section~\ref{sec:Sega} discusses the microscopic origin of dynamic contact angles and forces near the fluid--substrate interface. Furthermore, Section~\ref{sec:Badr_Schmid} explores different types of dissipative processes in wetting flows. In particular, Section~\ref{sec:Voss_Thiele} systematically develops gradient-flow formulations for thin films and extends them to systems highly relevant to wetting dynamics. In this context, the goal of this contribution is to show how moving beyond quadratic dissipation can incorporate specific nonlinear effects such as contact-line hysteresis within the generalised gradient-flow framework.}

\vspace{1em}
\textbf{Contact-line pinning from non-smooth dissipation} \hspace{0.3cm}
\reviewchange{Next, we provide a compact proof of principle for how generalised gradient flows with a non-smooth dissipation potential can be implemented.} Consider a dissipation potential for the evolution of heights $h:\omega\to\mathbb{R}$ with a prescribed volume $\reviewchange{V_0>0}$ and $h|_{\partial\omega}=0$ defined by
\begin{align}
\label{eqn:dissipation_generalised}
\Psi(h,\dot{h})=&\int_{\partial\omega} \tfrac{1}{2m_\mathrm{cl}}|{v}_\mathrm{cl}|^2 + f_0 |{v}_\mathrm{cl}|\,\mathrm{d}A\,,
\end{align}
which using $\dot{h}=\reviewchange{v_\mathrm{cl}}|\nabla h|$ can be rewritten in terms of  $\dot{h}$. \reviewchange{Due to the strong contact line friction limit the spatial profile inside $\omega$ is quasi-static, \emph{i.e.}\ $-\Delta h=\pi$ with spatially constant $\pi\in\mathbb{R}$}.
Now we use the pairing of \reviewchange{energy derivative (negative force)} and rate $\reviewchange{\mathcal{E}'(h)\cdot \dot{h}}=\int_{\partial\omega} \zeta\dot{h}\,\mathrm{d}A$ so that $\Psi^*(h,\eta)=\sup_v\bigl(\eta\cdot v-\Psi(h,v)\bigr)$ produces $\Psi^*(h,\eta)=\int_{\partial\omega} \tfrac{m_\mathrm{cl}}{2}\bigl[(|\eta||\nabla h|-f_0)_+\bigr]^2\,\mathrm{d}A$ with $\eta=-\zeta$. This naturally extends \eqref{eqn:dissi_balance} and leads to an evolution equation according to \eqref{eqn:generalised_gradient_flow}
 $\dot{h}=m_\mathrm{cl}|\nabla h|\;\mathrm{sign}(f)(|f|-f_0)_+$ 
\reviewchange{ on $\partial\omega$, }
where the driving force is $f=\tfrac{1}{2}|\nabla h|^2 - S$. This is equivalent to the model for the dynamic TPCL
\begin{align}
\label{eqn:generalised_CLM}
\reviewchange{v_\mathrm{cl}}=m_\mathrm{cl}\;\mathrm{sign}(f)(|f|-f_0)_+\,.
\end{align}
For consistency, observe that for $f_0=0$ \eqref{eqn:generalised_CLM} coincides with \eqref{eqn:TPCL} and in the limit $m_\mathrm{cl}\to\infty$ one formally recovers \eqref{eqn:CLM_hysteresis} with  $F_\mathrm{cl}(|\nabla h|)=f_0/|\nabla h|$. In Fig.~\ref{fig:sim_droplet_relax} we show solutions of \eqref{eqn:strong_dissipation} with  \eqref{eqn:generalised_CLM} for different values of $f_0$ and interpret this fundamental showcase in the caption.
\reviewchange{Thus, non-smooth dissipation potentials can incorporate contact-line pinning and hysteresis while preserving the generalised gradient-flow structure.}

\vspace{1em}
\textbf{Acknowledgments} \hspace{0.3cm} 
I thank Alexander Mielke for insightful discussions about generalised gradient flows, Barbara Wagner, Ralf Seemann and Uwe Thiele for their support within SPP 2171, and Sebastian Aland and Holger Stark for valuable discussions on the modelling and simulation of wetting flows. This work was funded by the German Research Foundation (DFG) within the Priority Programme SPP 2171 (Grant No.\ 422792530).


\section{Mesoscopic hydrodynamics of adaptive wetting}
\label{sec:Voss_Thiele}
Florian Voss and Uwe Thiele\\
\textit{Institute of Theoretical Physics, University of M\"unster}\\

\textbf{Introduction}\hspace{0.3cm} The study of the wider field of wetting has a rich history \cite{10.1063/1.2195314, Newton1730,10.1098/rstl.1805.0005, Laplace1806}. Over the years, various increasingly complex phenomena related to wetting have been explored, ranging from the equilibrium shape of sessile drops \cite{10.1098/rstl.1805.0005, Laplace1806,10.1103/RevModPhys.57.827} and the dynamics of sliding drops under the influence of gravity \cite{10.1103/PhysRevLett.87.036102} to the study of wetting on rough \reviewchange{substrates} \cite{10.1021/j150474a015}, dip-coating processes \cite{10.1016/b978-0-08-092523-3.50016-2}, deposition patterns \cite{10.1103/physreve.61.475}, the wetting of complex (multicomponent) liquids \cite{10.1126/science.285.5431.1254,10.1007/s003960050427,10.1103/PhysRevE.71.051603} and drop slide-electrification \cite{10.1038/s41567-022-01563-6}. More recently, the wetting of (complex) liquids on elastic and adaptive substrates has gained considerable attention \cite{10.1021/acs.langmuir.8b01783,10.1146/annurev-fluid-122316-050130,10.1016/j.cocis.2017.12.001,10.1146/annurev-fluid-010719-060147,10.1039/d0sm00156b,10.1021/acs.macromol.0c02234,10.1021/acs.langmuir.3c03313}. In such cases of \textit{adaptive wetting}, substrate properties such as topography and wettability are altered in the process of wetting (e.g., due to elastic deformation or physi- and chemisorption). This rather broad class includes, inter alia, the wetting of soft, porous and elastic substrates and the adsorption of surfactants or contaminants onto the substrate, \reviewchange{see Sections \ref{sec:Saiseau_Karpitschka} and \ref{sec:Hormozi_Meltschoch_Klitzing}.} 

Due to its multiscale nature and the intricate coupling of various dynamic processes, the modeling of adaptive wetting is quite challenging. Here, we briefly review an approach rooted in (but not limited to) certain thermodynamic reformulations of long-wave models for partially wetting liquids,~i.e., \textit{mesoscopic thin-film hydrodynamics}. The term \enquote{mesoscopic} refers to descriptions employing a disjoining pressure or wetting energy to incorporate wettability. \reviewchange{For an alternative approach, see Section \ref{sec:Peschka}.}

\begin{figure*}
\centering
\includegraphics[width=.99\textwidth]{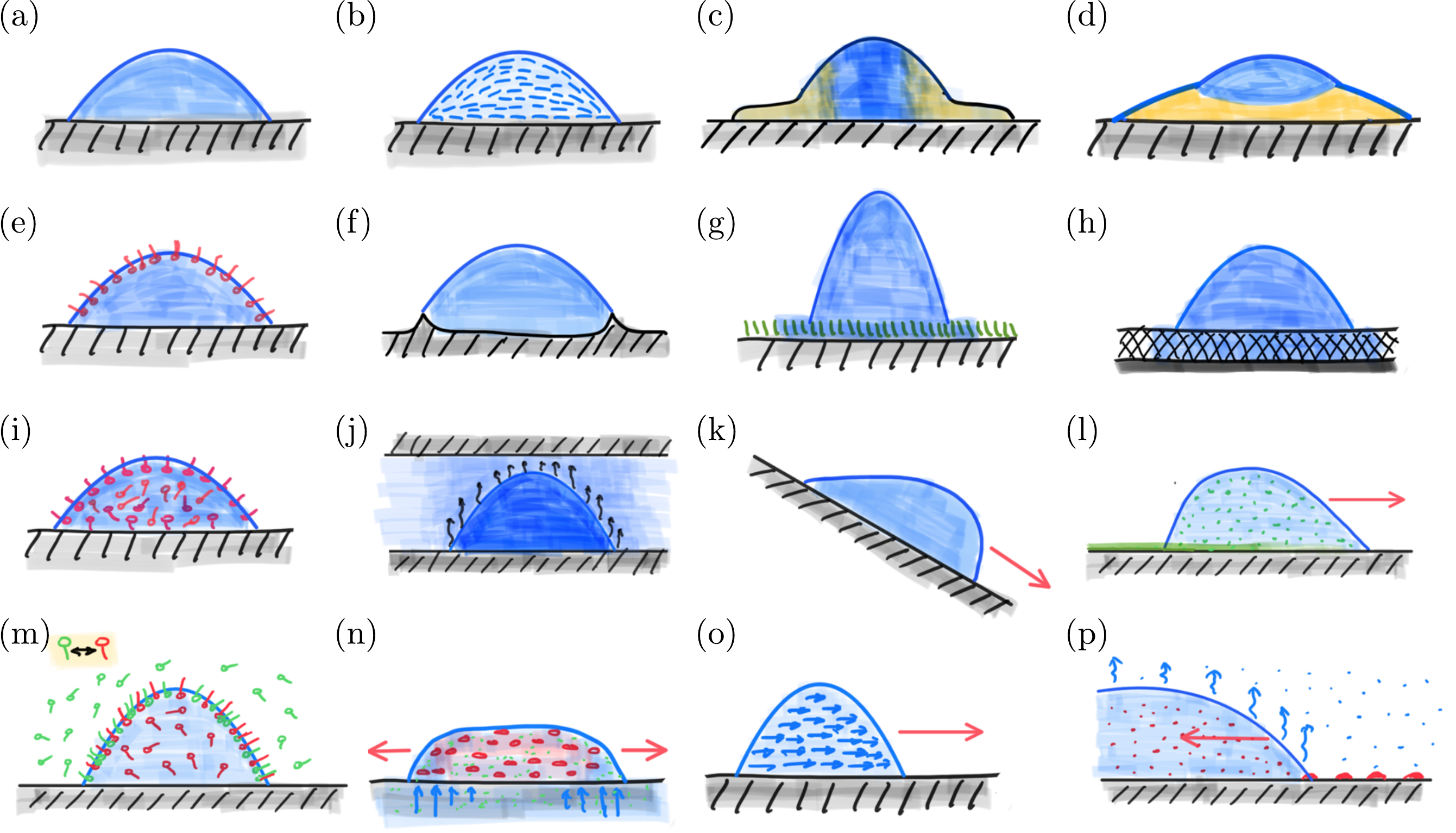}
\caption{Sketches illustrate different systems described by mesoscopic hydrodynamics. (a) drop of a simple partially wetting liquid on a rigid solid substrate, (b) drop of nematic liquid crystal, (c) drop of a decomposing liquid mixture, (d) compound drop of two immiscible liquids, (e) drop covered by insoluble surfactant, (f) drop on a soft elastic substrate, (g) drop on a polymer brush, (h) drop on a porous substrate, (i) drop covered by soluble surfactant, (j) drop of a volatile liquid with surrounding vapor confined to a vertical gap, (k) sliding drop on an inclined substrate, (l) self-propelled drop that moves due to an adsorption reaction rendering the underlying substrate less wettable, (m) drop covered by two abundant species of chemically reacting surfactants, (n) biofilm spreading driven by the osmotic influx of liquid from an underlying agar, (o) self-propulsion of a liquid drop with an active polar constituent, (p) evaporative dewetting front of a drop of a solution or suspension leaving behind a deposition pattern of solute.}
\label{fig:sketches}
\end{figure*}

\vspace{1em}
\textbf{\reviewchange{Thin-film equation as a gradient dynamics}}\hspace{0.3cm} First, we consider the basic mesoscopic thin-film equation
\begin{equation}
\partial_t h(\vec{x},t) = -\nab\cdot\left[Q(h)\nab\{\gamma\nab^2h+\Pi(h)\}\right], \label{eq:TFE_simple}
\end{equation}
with the partial time derivative $\partial_t$ and the spatial gradient operator $\nab = (\partial_x, \partial_y)^\mathrm{T}$, where $\vec{x}=(x,y)^\mathrm{T}$ corresponds to coordinates in the substrate plane. Eq.~(\ref{eq:TFE_simple}) represents the time evolution of the height profile $h(\vec{x},t)$ of a simple partially wetting liquid on a flat, rigid solid substrate [Fig.~\subref{fig:sketches}{(a)}]. Notably, Eq.~(\ref{eq:TFE_simple}) corresponds to a conservation law for the liquid volume $\int h\:\diff\reviewchange{A}$ \reviewchange{ (integration is performed over the substrate plane)}, reflecting that the liquid is incompressible. Transport is driven by gradients in the total pressure $p=-\gamma\nab^2 h-\Pi(h)$, combining Laplace pressure with the liquid surface tension $\gamma$ and disjoining (or Derjaguin) pressure $\Pi(h)$. The latter captures the molecular liquid-substrate interactions in a mesoscopic picture. Finally, the mobility function is $Q(h)=h^3/3\eta\geq 0$ \cite{10.1103/RevModPhys.69.931} for the case without slip at the substrate, where $\eta$ is the dynamic viscosity. 

Classically, Eq.~(\ref{eq:TFE_simple}) is obtained from a long-wave (\enquote{lubrication}) approximation of the corresponding Stokes problem \cite{10.1103/RevModPhys.69.931,10.1103/RevModPhys.57.827, 10.1103/RevModPhys.81.739,10.1103/RevModPhys.81.1131}. However, as first noted by Mitlin \cite{10.1006/jcis.1993.1142}, Eq.~(\ref{eq:TFE_simple}) can also be brought into a thermodynamic form. Namely, it can be recast into the gradient dynamics form,
\begin{equation}
\begin{aligned}
\partial_t h &= \nab\cdot\left[Q(h)\nab\funcd{\mathcal{F}}{h}\right],\\
\mathcal{F} &= \int \left[f(h) + \frac{\gamma}{2}(\nab h)^2\right]\diff \reviewchange{A},
\end{aligned} \label{eq:TFE_gd}
\end{equation}
with the long-wave free energy functional $\mathcal{F}[h]$ and the variational derivative $\delta /\delta h$. The wetting energy $f(h)$ is related to the disjoining pressure as $f'(h) = -\Pi(h)$. It acts on the mesoscopic scale with $f(h) \rightarrow 0$ for $h\rightarrow \infty$. Typically, for partially wetting liquids $f(h)$ features a minimum at some finite film height $h_a$, corresponding to the thickness\footnote{For the adsorption layer, it is more appropriate to interpret the quantity $h$ as an \enquote{adsorption} instead of a film height,~i.e., as a mean number of particles per unit substrate area \cite{10.1016/j.colsurfa.2018.05.049}.} of the adsorption layer that coexists with the drop in a mesoscopic picture. Note that the macroscopic equilibrium contact angle can be related to the properties of the wetting potential \cite{10.1103/RevModPhys.57.827,10.1021/acs.langmuir.8b00513, 10.1103/physrevfluids.10.024002}. Using the structure of Eq.~(\ref{eq:TFE_gd}) and the non-negativity of $Q(h)$, one can show that $\frac{\diff}{\diff t}\mathcal{F}\leq 0$,~i.e., the dynamics minimizes the free energy \cite{10.1006/jcis.1993.1142,10.1088/0953-8984/22/8/084019,10.1007/s10665-024-10402-x}. If $\mathcal{F}$ is bounded from below, it is a Lyapunov functional where the linearly stable (unstable) steady states of Eq.~(\ref{eq:TFE_gd}) correspond to local minima (local maxima or saddles) of $\mathcal{F}$. \reviewchange{Further note that $-\frac{\diff}{\diff t}\mathcal{F}$ corresponds to the dissipation rate, cf. Section \ref{sec:Badr_Schmid}.}
\\
Compared to the standard form (\ref{eq:TFE_simple}), the reformulation (\ref{eq:TFE_gd}) has several advantages. First, it allows one to recognize the thin-film equation as an example of a gradient dynamics of a single conserved field. Other models that belong to this class are,~e.g., the Cahn-Hilliard equation describing the phase separation of a binary mixture \cite{10.1063/1.1744102}, kinetic equations for the epitaxial evolution of surfaces of crystalline solids \cite{10.1103/PhysRevB.70.235342}, and dynamical density functional theories (DDFTs) for colloidal particle dynamics \cite{10.1063/1.478705,10.1088/0305-4470/37/40/001}. The underlying gradient structure then allows for the transfer of results between models regarding the linear stability properties and bifurcation structures of steady states \cite{10.1088/0953-8984/22/8/084019} and can therefore enhance the understanding of the possibly quite complicated behavior. Second, a substantial advantage of the formulation (\ref{eq:TFE_gd}) consists in facilitating a physically transparent modeling approach that is automatically thermodynamically consistent. For instance, Eq.~(\ref{eq:TFE_gd}) can be straightforwardly extended to account for gravitational driving [Fig.~\subref{fig:sketches}{(k)}] \cite{10.1103/PhysRevFluids.1.073901} by adapting the free energy functional (which is then no longer bounded) or for a finite slip length at the substrate by adapting the mobility function \cite{10.1007/s10665-005-9020-3}. A long-wave description of drops of nematic liquid crystal can also be cast into the form of Eq.~(\ref{eq:TFE_gd}) [Fig.~\subref{fig:sketches}{(b)}] \cite{10.1017/jfm.2013.297}. Notably, instead of the long-wave free energy given in (\ref{eq:TFE_gd}), one may also employ the improved full-curvature free energy
\begin{equation}
\mathcal{F}_\mathrm{fc} = \int \left[f(h) + \gamma\xi\right]\diff \reviewchange{A}, \label{eq:full_curvature_F}
\end{equation}
where $\xi = \sqrt{1+(\nab h)^2}$ is the metric factor of the drop surface. Eq.~(\ref{eq:full_curvature_F}) corresponds to considering the exact curvature in the Laplace pressure,~i.e., replacing $-\gamma \nab^2h$ by $-\gamma\nab\cdot(\frac{1}{\xi}\nab h)$ in Eq.~(\ref{eq:TFE_simple}).\footnote{Note that the long-wave free energy can be obtained from Eq.~(\ref{eq:full_curvature_F}) by expanding $\xi$ in ${\vert \nab h\vert\ll 1}$ and dropping the constant contribution $\gamma$.} Although it is not \enquote{rational} in a strict asymptotic sense, this trick of improving the curvature in thin-film models can significantly improve accuracy \citep{10.1016/0009-2509(88)85137-6, 10.1017/S0022112002008613,10.1017/jfm.2017.756, 10.1063/1.2171190}. From a gradient dynamics viewpoint, this can be understood by noting that using Eq.~(\ref{eq:full_curvature_F}) yields the exact equilibrium states and not their long-wave counterparts. Often, this also improves the accuracy of the dynamics,~i.e., the relaxation to equilibrium. \reviewchange{To this end, one may also improve the mobilities by going beyond the standard long-wave expansion, see Ref.~\cite{10.1063/1.2171190}.}

\vspace{1em}
\textbf{Generalizations to multiple scalar fields}  \hspace{0.3cm}After treating the case of simple nonvolatile liquids, we next consider descriptions of more involved scenarios with multiple scalar dynamic variables. Such models are encountered when,~e.g., considering drops of liquid mixtures [Fig.~\subref{fig:sketches}{(c)}] \cite{10.1088/0951-7715/23/7/003,10.1103/PhysRevLett.111.117801} or compound drops of immiscible liquids [Fig.~\subref{fig:sketches}{(d)}] \cite{10.1103/physrevfluids.10.024002}, drops covered by insoluble surfactant [Fig.~\subref{fig:sketches}{(e)}] \cite{10.1017/S0022112092000090,10.1021/acs.langmuir.8b00513, 10.1103/RevModPhys.81.1131,10.1103/PhysRevFluids.1.083903,10.1063/1.4758476} and adaptive wetting [Figs.~\subref{fig:sketches}{(f-h)}] \cite{10.1021/acs.langmuir.3c03313,10.1039/D1SM01032H,10.1098/rspa.2022.0132,10.1140/epjs/s11734-024-01169-4} or reactive wetting [Figs.~\subref{fig:sketches}{(l)}, \subref{fig:sketches}{(m)}] \cite{10.1007/s10665-024-10402-x,10.1103/f3ck-dx5c,10.48550/arxiv.2512.14370,10.1140/epjs/s11734-026-02296-w, 10.1140/epje/s10189-026-00590-y}. From a purely hydrodynamic perspective, the general procedure would consist in starting with the formulation of an appropriate Stokes problem and a subsequent long-wave expansion. However, if the underlying Stokes description properly captures a relaxational system without nonequilibrium driving, one should again obtain a gradient dynamics in the long-wave limit. For systems sufficiently close to thermodynamic equilibrium, the general gradient dynamics structure is then
\begin{equation}
\partial_t\psi_i = \sum_j\nab\cdot\left[Q_{ij}\nab\funcd{\mathcal{F}}{\psi_j}\right]-\sum_{j}M_{ij}\funcd{\mathcal{F}}{\psi_j}, \label{eq:general_gd}
\end{equation}
where $\psi_i(\vec{x},t)$ denote the scalar dynamic fields (e.g.,~height or concentration profiles) and $\mathcal{F}$ is a single free energy functional \reviewchange{that may depend on all $\psi_i$}. The mobility matrices $\tensg{Q}=(Q_{ij})$ and $\tensg{M}=(M_{ij})$ are symmetric, corresponding to the Onsager reciprocal relations \cite{10.1103/PhysRev.37.405,10.1103/PhysRev.38.2265}, and positive (semi-)definite, ensuring non-negative entropy production \cite{0-486-64741-2}. The first term in Eq.~(\ref{eq:general_gd}) reflects transport driven by spatial gradients in the variations (e.g., pressures or chemical potentials). The second term is related to local transfer between the fields,~e.g., due to evaporation or imbibition. Using the properties of $\tensg{Q}$ and $\tensg{M}$, it can be shown that Eq.~(\ref{eq:general_gd}) is a gradient dynamics with $\reviewchange{\frac{\diff}{\diff t}\mathcal{F}\leq 0}$ \cite{10.1103/PhysRevFluids.1.083903,10.1007/s10665-024-10402-x}. Note that the structure of Eq.~(\ref{eq:general_gd}) can be derived from Onsager's variational principle \cite{10.1016/j.colsurfa.2018.05.049}. 
\\
Over the past years, it was shown for various long-wave hydrodynamic models of complex liquids that they can indeed be cast into the form of Eq.~(\ref{eq:general_gd}). There, a major challenge consists in the (often nontrivial) identification of the correct dynamic fields, mobilities and free energy. Examples include descriptions of drops of liquid mixtures or suspensions [Fig.~\subref{fig:sketches}{(c)}] \cite{10.1103/PhysRevLett.111.117801}, two-layer films or compound drops of immiscible liquids [Fig.~\subref{fig:sketches}{(d)}] \cite{10.1063/1.1927512,10.1103/physrevfluids.10.024002} and drops covered by insoluble [Fig.~\subref{fig:sketches}{(e)}] \cite{10.1063/1.4758476} or soluble surfactant [Fig.~\subref{fig:sketches}{(i)}] \cite{10.1103/PhysRevFluids.1.083903}. 

\vspace{1em}
\textbf{\reviewchange{Applications to complex fluids and adaptive wetting}} \hspace{0.3cm} From the foregoing observations, we may extrapolate the following general \enquote{recipe} to obtain mesoscopic hydrodynamic models of complex adaptive wetting. In particular, we have seen that it may be advantageous to only adapt the energy functional while keeping the mobilities simple (see the exact curvature formulation above). Furthermore, for many existing \enquote{standard} settings the gradient dynamics form is known,~i.e., all elements of Eq.~(\ref{eq:general_gd}) have been identified. A preferable strategy therefore consists in obtaining the mobility matrices for the simplest case, ideally from an already existing description or from a long-wave expansion, and then amending the free energy functional to capture more complex scenarios. For instance, a dynamical model for films with high surfactant coverage (corresponding to a \textit{nonlinear} surface tension equation of state), can be obtained by adapting the surfactant free energy contribution in the \enquote{standard} model for low surfactant coverage (corresponding to a \textit{linear} surface tension equation of state) \cite{10.1063/1.4758476,10.1103/PhysRevFluids.1.083903}. It is then also easy to add processes such as evaporation of liquid \cite{10.1088/0953-8984/22/8/084019} or adsorption-desorption dynamics of surfactant \cite{10.1103/PhysRevFluids.1.083903}, which can be accounted for by considering non-conserved contributions to Eq.~(\ref{eq:general_gd}). Naturally, this procedure raises the question whether such an approach always yields dynamical equations that could actually be obtained from a long-wave approximation of the appropriate Stokes problem. While we certainly expect agreement between both approaches for simple (i.e., \enquote{benign}) cases, as we have already seen this is not generally the case,~e.g., if one employs the full-curvature free energy (\ref{eq:full_curvature_F}). Indeed, it is not even guaranteed that asymptotic expansions preserve the relaxational properties of the original problem. Therefore, we argue here that the gradient dynamics structure is the \enquote{higher good} and should take precedence over asymptotic correctness. Or, if one equally values both qualities, the long-wave expansion should be performed in such a way that the gradient dynamics structure is separately preserved at each order. Note that besides amending the free energy functional, one may also adapt the mobilities,~e.g., to account for finite slip at the substrate \cite{10.1007/s10665-005-9020-3} and a concentration-dependent viscosity \cite{10.1103/PhysRevLett.119.078003,10.1017/jfm.2024.927,10.1039/C2SM26574E}.

\vspace{1em}
\reviewchange{Since} the initial observation by Mitlin \cite{10.1006/jcis.1993.1142}, the here-considered approach to mesoscopic hydrodynamics has only slowly gained traction. However, in recent years it has been employed to model a large variety of systems. Examples include descriptions of thin films of (e.g., polymeric) mixtures and suspensions [Fig.~\subref{fig:sketches}{(c)}] \cite{10.1039/C5SM02108A,10.1063/1.4939633,10.1103/PhysRevLett.111.117801,10.1017/jfm.2024.927}, the dynamics of two-layer films and compound drops on solid substrates [Fig.~\subref{fig:sketches}{(d)}] \cite{10.1103/PhysRevE.70.025201,10.1063/1.1927512,10.1140/epje/i2013-13087-x,10.1103/physrevfluids.10.024002,10.1038/s41598-018-31418-1,10.1007/s10665-014-9698-1,10.1140/epje/s10189-026-00612-9}, surfactant-covered films and drops [Figs.~\subref{fig:sketches}{(e, i)}] \cite{10.1063/1.4758476,10.1103/PhysRevFluids.1.083903, 10.1021/acs.langmuir.8b00513}, drops on soft elastic [Fig.~\subref{fig:sketches}{(f)}] \cite{10.1039/D1SM01032H,10.1098/rspa.2022.0132}, polymer-brush [Fig.~\subref{fig:sketches}{(g)}] \cite{10.1140/epjst/e2020-900231-2,10.1039/D3SM00104K,10.1063/5.0146779,10.1021/acs.langmuir.3c03313,10.1140/epjs/s11734-024-01169-4} and porous substrates [Fig.~\subref{fig:sketches}{(h)}] \cite{10.1103/PhysRevFluids.10.014003}, the coupled dynamics of drops of volatile liquid and the surrounding vapor [Fig.~\subref{fig:sketches}{(j)}] \cite{10.1017/jfm.2023.176}  as well as liquid-film mediated ice growth \cite{10.1038/s41467-020-20318-6}.
In addition to direct applications of the present framework, Eq.~(\ref{eq:general_gd}) can be extended to account for,~e.g., chemical reactions \cite{10.1007/s10665-024-10402-x} and various forms of nonequilibrium driving \cite{10.1140/epje/s10189-026-00590-y}. Note that the latter breaks the gradient dynamics structure,~i.e., usually no Lyapunov functional can be found. In this way, one may obtain mesoscopic hydrodynamic models for,~e.g., drops driven by chemically sustained wettability gradients [Fig.~\subref{fig:sketches}{(l)}] \cite{10.1007/s10665-024-10402-x, 10.1140/epjs/s11734-026-02296-w}, chemically fueled drops covered by reactive surfactants [Fig.~\subref{fig:sketches}{(m)}] \cite{10.1007/s10665-024-10402-x,10.1103/f3ck-dx5c, 10.48550/arxiv.2512.14370}, osmotic biofilm spreading [Fig.~\subref{fig:sketches}{(n)}] \cite{10.3934/matersci.2016.3.1138,10.1103/PhysRevLett.119.078003,10.1039/c8sm00422f} and polar active drops [Fig.~\subref{fig:sketches}{(o)}] \cite{10.1103/PhysRevE.101.062802,10.1039/D2SM00648K}.

\vspace{1em}
\textbf{Outlook} \hspace{0.3cm} Despite the outlined advances, many interesting and challenging open problems remain, a few of which we highlight in the following.

First, the ongoing program of studying the adaptive wetting dynamics of complex liquids within a gradient dynamics framework should also incorporate further investigation \reviewchange{of} nematic liquid crystals [Fig.~\subref{fig:sketches}{(b)}] \cite{10.1017/jfm.2017.919,10.1017/jfm.2013.297,10.1063/1.4816508,10.1088/0953-8984/21/46/464131},  drops of liquid mixtures on adaptive substrates \cite{10.1140/epjs/s11734-024-01169-4}, and the formation of deposition patterns [Fig.~\subref{fig:sketches}{(p)}] \cite{10.1039/C2SM26574E,10.1016/j.cis.2013.11.002}. For descriptions of thin films of liquid crystals, it could also be worthwhile to introduce nonequilibrium driving via additional chemomechanical coupling \cite{10.1140/epje/s10189-026-00590-y} to bridge the gap to existing models for thin films of active liquid crystals \cite{10.1103/PhysRevE.92.062311, 10.1088/1367-2630/aa89aa, 10.1098/rspa.2017.0828}.  This approach may also prove useful to extend the scope of the present framework to other nonequilibrium wetting phenomena in biophysical contexts,~e.g., the wetting and migration of cell aggregates \cite{10.1098/rsif.2011.0433, 10.1146/annurev-conmatphys-031218-013516,10.1038/s41567-018-0279-5} and of \reviewchange{drops of protoplasma }\cite{10.1371/journal.pone.0099220} on solid substrates. 

On a more fundamental level, it is desirable to further establish consistency between mesoscopic (smooth contact-line region) and macroscopic (sharp contact line) descriptions. For static equilibrium settings, corresponding consistency conditions relating certain properties of the wetting energy to the macroscopic contact angle have been established on thermodynamic grounds,~i.e., via free energy minimization. So far, this has been done explicitly for,~e.g., drops of simple liquids \cite{10.1103/RevModPhys.57.827}, drops covered by (insoluble) surfactants \cite{10.1103/physrevfluids.10.024002}, compound drops \cite{10.1021/acs.langmuir.8b00513} and drops on substrates with chemically alterable wettability \cite{10.1140/epjs/s11734-026-02296-w}. Similar considerations could be applied to other scenarios of complex adaptive wetting such as the wetting of liquid crystals or elastic substrates. \reviewchange{For the latter, also see Sections \ref{sec:Saiseau_Karpitschka} and \ref{sec:Snoeijer_Andreotti_Karpitschka}.} For dynamic wetting,~i.e., for moving contact lines \cite{10.1146/annurev-fluid-011212-140734}, it is also highly desirable to explicitly link macroscopic descriptions of contact line motion \cite{10.1146/annurev-fluid-011212-140734,10.1017/S0022112006001935,10.1063/1.2646754,10.1063/1.5040985} \reviewchange{(also see Section \ref{sec:Peschka})} and mesoscopic models employing a wetting energy.

\vspace{1em}
\textbf{Acknowledgments} \hspace{0.3cm} 
We thank the current and former members of the group \enquote{Self-organization and Complexity} at the Institute of Theoretical Physics at the University of Münster for frequent discussions on mesoscopic hydrodynamics, in particular, Jan Diekmann, Sebastian Engelnkemper, Daniel Greve, Svetlana V. Gurevich, Simon Hartmann, Christopher Henkel, Christoph Honisch, Kevin Mitas, Anthony Pietz, Fenna Stegemerten, Moritz Stieneker, Walter Tewes, Dominik Thy, Sarah Trinschek, Markus Wilczek, and many external collaborators. \\
This work was funded by the German Research Foundation (DFG) within the priority program SPP 2171 (Grants TH781/12-1 and TH781/12-2).


\section{Surfaces with tunable and switchable topography}
\label{sec:Sadilov_Constante_Ionov}
Ilia Sadilov\textsuperscript{1}, Gissela Constante\textsuperscript{1} and Leonid Ionov\textsuperscript{1,2}\\
\textit{\textsuperscript{1}Faculty of Engineering Science, University of Bayreuth}\\
\textit{\textsuperscript{2}Bavarian Polymer Institute, Bayreuth}

\begin{figure*}[p]
    \centering
   \includegraphics[width=\textwidth, height=19.5cm, keepaspectratio]{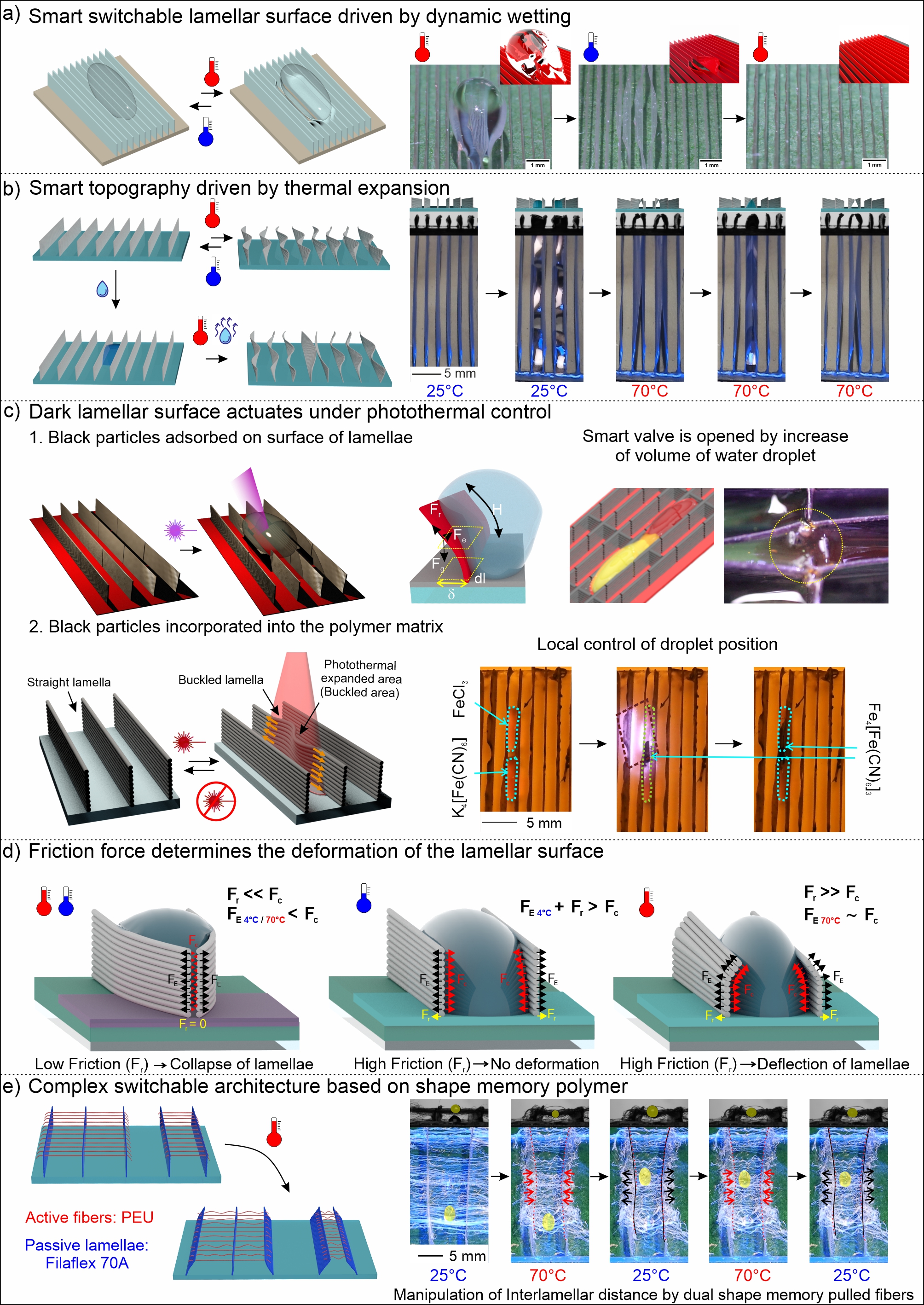}
    \caption{Switchable lamellar topographical surface (a) when the bending of lamellae is made by the volume variation of a water droplet, and the bent state is preserved due to the shape memory properties of the polymer. Reprinted with permission from \cite{10.1021/acsami.2c01078}. Copyright 2022 American Chemical Society. (b) When lamellae buckle due to thermal expansion and water droplet directs the bending. Reprinted with permission from \cite{10.1021/acsmaterialslett.4c02057}. Copyright 2025 American Chemical Society. (c) By converting the surface into a photothermal-responsive surface. Adapted from \cite{10.1002/sstr.202300040}. Licensed under CC BY 4.0.  Reprinted with permission from \cite{10.1021/acsapm.6c01139}. Copyright 2026 American Chemical Society. (d) cantilever-like lamellae deformation controlled by the friction with the substrate. Reprinted with permission from \cite{10.1021/acs.langmuir.5c02002}. Copyright 2025 American Chemical Society. (e) by using dual-shape memory properties of complex architecture.}
    \label{fig:switchable_surface}
\end{figure*}

\vspace{1em}
\textbf{Introduction} \hspace{0.3cm}
Although the ability to modify surface wettability through chemical and topographical changes has been extensively studied  \cite{10.1021/acsami.2c12890,10.1021/acsnano.4c17475,10.1016/j.cis.2021.102584}, \reviewchange{developing}  surfaces with switchable wettability remains a highly active area of research \reviewchange{\cite{10.1103/PhysRevLett.98.156103,10.1209/epl/i2001-00402-x, 10.1016/j.mfglet.2023.08.019}}. In particular, over the past decade, the emergence of smart materials has significantly \reviewchange{broadened}  the possibilities for designing surfaces that can be \reviewchange{dynamically} tuned in response to external stimuli such as temperature~\cite{10.3390/polym10060592}, light~\cite{10.1021/acsmacrolett.9b00459}, electric~\cite{10.1021/acsami.8b15203} and magnetic fields~\cite{10.1021/acsami.8b04190}.  \vspace{1em}\\
\reviewchange{Here, we review an innovative approach for the fabrication of surfaces with switchable topography \reviewchange{via} melt electrowriting (MEW) of shape-memory polymers developed in Refs.~\cite{10.1021/acsami.2c01078, 10.1021/acsmaterialslett.4c02057,10.1002/sstr.202300040, 10.1021/acs.langmuir.5c02002,10.1021/acsapm.6c01139}.} \reviewchange{MEW enables}  fabrication of a high-aspect ratio shape-memory lamella with an aspect ratio ca. \reviewchange{1:30} on glass substrate. Due to \reviewchange{this} high-aspect ratio, \reviewchange{the} lamellae exhibit exceptional flexibility, innate characteristic of the employed polymers, enabling deformation not only through manual manipulation but also via capillary forces~\cite{10.1021/acsami.2c01078} and thermal expansion~\cite{10.1021/acsmaterialslett.4c02057}. \reviewchange{Depending on \reviewchange{the} design, the surface topography can be controlled by \reviewchange{droplet-induced} capillary forces \reviewchange{(wetting controls topography)} or \reviewchange{it can be} actively manipulated by external \reviewchange{stimuli} to affect wetting \reviewchange{(topography controls wetting)}.}\vspace{1em}\\ 
\textbf{Capillary--induced switchable topography}\hspace{0.3cm} The high-aspect ratio lamellar surface \reviewchange{is} fabricated with a shape memory polymer: polyester urethane \reviewchange{featuring} poly(1,4-butylene adipate) as a soft segment (PEU-PBA). Due to \reviewchange{reversible variation in} its elastic modulus \reviewchange{during} heating/cooling, the wetting behavior of \reviewchange{the lamellar pattern} formed by this polymer is temperature-dependent. At elevated temperatures (\textgreater40°C), when the material \reviewchange{softens} \reviewchange{due to} the melting of the soft segment, droplets \reviewchange{\reviewchange{can} deform the lamellae, resulting in a reduced contact angle. This deformed state can be temporarily fixed by cooling to 4 °C, during which the polymer chains crystallize under the applied capillary stress}  [Fig.~\subref{fig:switchable_surface}{(a)}]. Upon reheating above the switching temperature, the original geometry \reviewchange{is recovered}. \reviewchange{Thus, the} high-aspect ratio \reviewchange{lamellae facilitate} reversible, temperature-controlled \reviewchange{modulation} of \reviewchange{the} surface \reviewchange{topography} - not only \reviewchange{by} manual manipulation, as commonly reported \reviewchange{\cite{10.1021/acsnano.6b04257, 10.1002/adma.202001718,10.1016/j.cej.2019.122989}}, \reviewchange{but also by capillary forces arising from liquid contact} \cite{10.1021/acsami.2c01078}.\\

\textbf{Thermal--expansion--induced switchable to\-po\-gra\-phy}\hspace{0.3cm} Another shape-memory polymer \reviewchange{employed} for fabrication high-aspect ratio is \reviewchange{polyesterurethane} with poly(1,10-decylene adipate) as a soft segment \reviewchange{(PEU-PDA)} [Fig.~\subref{fig:switchable_surface}{(b)}]. This polymer has a melting point \reviewchange{of ca.} 50°C and crystallization point \reviewchange{of ca.} 40°C, \reviewchange{remaining semicrystalline at room temperature.} Heating of those lamellae fixed on a substrate \reviewchange{induces wrinkling because of constrained thermal expansion}. Thus, the lamellae \reviewchange{can} be switched between a straight \reviewchange{configuration} at room temperature when the polymer is crystallized and compact and wrinkled  when the \reviewchange{soft segment} is \reviewchange{melted}. \vspace{1em}\\
\reviewchange{Because} this polymer \reviewchange{remains crystalline}  at room temperature, water droplets \reviewchange{cannot} bend the lamellae due to \reviewchange{their high} elastic modulus (190 MPa). However, the lamellar pattern \reviewchange{can bend or collapse} under capillary forces when the polymer is \reviewchange{melted}. \reviewchange{This enables the tuning of surface topography via capillary forces. Furthermore, elastocapillarity pattern collapse was considered earlier in \cite{10.1088/0953-8984/22/49/493101} and the collapse behavior of plates under capillary forces is examined in Section \ref{sec:Kubochkin_Gambaryan-Roisman}.} \vspace{1em}\\
\reviewchange{At elevated temperatures, where the lamellae soften and undergo wrinkling, their deformation exhibits complex mechanical behavior. Two primary forces contribute to deflection of the lamellae: buckling ($F_\mathrm{b}$) and capillary forces ($F_\mathrm{c}$). The buckling force scales as $F_\mathrm{b} \sim \sigma \Delta T$, where $\sigma$ is thermal stress induced by constrained expansion and $\Delta T$ is temperature difference. The capillary force scales as $F_\mathrm{c} \sim \gamma l$, where $\gamma$ is the surface tension and $l$ is a contact line length. Both forces contribute to lamellar bending, which can be described:}

\reviewchange{\begin{equation}
  \delta(T) \sim \frac{F_\mathrm{b}(T) + F_\mathrm{c}}{E(T) h^3} \sim \frac{\Delta T}{h^2} + \frac{1}{E(T) h^3}
  \label{eq:lamellae_bending}
\end{equation}}

\reviewchange{where $\delta$ is the deflection, $E$ is the elastic modulus and $h$ is the lamellae thickness.} The contribution of capillary forces \reviewchange{scales inversely with the cube of the thickness, whereas the buckling contribution scales inversely with the square of the thickness because the buckling force depends on the lamellae geometry}. Based on \reviewchange{this scaling}, \reviewchange{thicker} lamellae can be deflected by thermal expansion even in the presence of capillary forces, \reviewchange{as the buckling contribution dominates} \cite{10.1021/acsmaterialslett.4c02057}.\vspace{1em}\\

\textbf{Local control by achieving the photothermal effect}\hspace{0.3cm} \reviewchange{Employing light instead of direct heating enables localized and contactless control of the mechanical properties of the polymeric lamellae} [Fig.~\subref{fig:switchable_surface}{(c)}] \cite{10.1002/sstr.202300040,10.1021/acsapm.6c01139}. \reviewchange{Imparting photothermal responsiveness to the lamellar surfaces \reviewchange{is} achieved via two strategies}: (i) \reviewchange{coating the lamellae with black ink} \cite{10.1002/sstr.202300040}, and (ii) \reviewchange{incorporating carbon particles} into the polymer matrix \reviewchange{to form a composite material} \cite{10.1021/acsapm.6c01139}. In the first \reviewchange{approach, PEU-PBA lamellar arrays \reviewchange{are} coated with black ink via dip coating. Upon} light exposure and addition of a water droplet, the lamellae \reviewchange{undergo bending, enabling their application in the development of} smart valves \cite{10.1002/sstr.202300040}. In the second \reviewchange{approach}, we \reviewchange{incorporate 0.2 wt.\% of multi-walled carbon nanotubes or graphene nanoplates into the PEU-PDA polymeric matrix}. Under near infrared laser (808 nm), the lamellae \reviewchange{undergo} wrinkling \reviewchange{driven by constrained thermal expansion}. Adding droplets between \reviewchange{two} lamellae determines the \reviewchange{bending} direction. Moreover, droplets can slide \reviewchange{along channels within the irradiated zone due to localized lamellar softening. Interlamellar droplet transport \reviewchange{is} demonstrated by the coalescence of two droplets containing complementary salts, resulting in the interfacial precipitation of Prussian blue crystals} \cite{10.1021/acsapm.6c01139}. \vspace{1em}\\

\textbf{Control wettability by adhesion forces}\hspace{0.3cm} \reviewchange{The} deformation of lamellae by deposited droplets depends strongly on the \reviewchange{adhesion to the} lamellae and \reviewchange{the} substrate  [Fig.~\subref{fig:switchable_surface}{(d)}]~\cite{10.1021/acs.langmuir.5c02002}. In order to investigate this phenomenon, the \reviewchange{lamellae are} anchored at one end to the substrate, while the opposite end \reviewchange{remains free}. The study \reviewchange{investigates how the compliance of these lamellae governs droplet deformation and sliding behavior}. Lamellar flexibility \reviewchange{is} tuned by modifying both the material \reviewchange{properties} and the adhesion strength at the lamella–substrate interface. \reviewchange{There are three} distinct adhesion \reviewchange{regimes}: (i) strong adhesion, where lamellae are firmly bonded to the substrate; (ii) intermediate adhesion, associated with high frictional resistance; and (iii) weak adhesion, characterized by low friction and the presence of an air gap.\vspace{1em}\\
The findings indicate that droplet behavior is influenced more by lamellar flexibility than by the substrate itself. Lamellae with greater freedom of movement \reviewchange{facilitate} faster droplet transport due to stronger capillary interactions. \reviewchange{Furthermore, droplets can deform softer lamellae, while stiff lamellae \reviewchange{maintain} their shape. Softer structures with weak or intermediate adhesion undergo noticeable deformation during droplet motion. This study provides valuable insights to guide the fabrication of lamellar surfaces for microfluidic and millifluidic devices}  \cite{10.1021/acs.langmuir.5c02002}. \vspace{1em}\\
\textbf{Switchable topography by using shape memory fibers}\hspace{0.3cm} \reviewchange{Increasing the structural complexity of fibrous architecture enables more sophisticated} switching of \reviewchange{both} topography and wetting. This \reviewchange{is} achieved by \reviewchange{integrating} a layer of overstrained PEU-PDA fibers on the top of the lamellar \reviewchange{pattern fabricated from a commercial flexible polyurethane (Filaflex 70A)} [Fig.~\subref{fig:switchable_surface}{(e)}]. We \reviewchange{\reviewchange{deposit} fibers atop the lamellar pattern using an oscillatory fibroprinting technique, which draws fibers through mechanical oscillation \cite{10.1016/j.addma.2026.105262}}. \reviewchange{The drawn} fibers \reviewchange{contract} by \reviewchange{ca.} 30\% \reviewchange{upon heating} due to overstretching during their fabrication. Deposited fibers contract \reviewchange{upon} heating, causing changes in the interlamellar distance. \reviewchange{Upon} cooling, the system \reviewchange{partially} recovers, \reviewchange{demonstrating thermal reversibility driven by fiber expansion}. This contraction of the fibers changes the architecture between lamellae \reviewchange{and opens opportunities for smart nets, where dynamically tuning of the distance between fibers holds significant promise for adaptive fog harvesting}.\vspace{1em}\\

\textbf{Conclusion and Outlook} \hspace{0.3cm}
\reviewchange{We have reviewed} a novel concept for switchable and tunable \reviewchange{high-aspect ratio surfaces, whose morphology is actively modulated by capillary forces. The interaction between water droplets and interface \reviewchange{have been} considered under two different stimuli \reviewchange{--} temperature and light. The patterns \reviewchange{are} fabricated from} shape-memory polymers with temperature-dependent mechanical properties, the surfaces exhibit reversible and controllable topographical changes driven by \reviewchange{buckling} and capillary forces. Distinct deformation mechanisms \reviewchange{occur} depending on the used shape-memory polymer system, with PEU-PBA enabling droplet-induced switching and PEU-PDA showing thermally driven buckling and capillary-controlled bending. \reviewchange{The surface response is governed by the competition between buckling and capillary forces, with the lamellar thickness dictating which force dominates the bending behavior.} Additionally, photothermal modification \reviewchange{of polymers via surface ink coating or particle incorporation into the polymeric matrix enabled} remote actuation, \reviewchange{facilitating} precise control over droplet motion and \reviewchange{presenting} opportunities for \reviewchange{the fabrication} smart \reviewchange{valves}. \vspace{1em}\\

Furthermore, \reviewchange{friction forces influence} the deformation of the lamellar surface. In general, softer lamellae with low friction \reviewchange{against the substrate exhibit higher mobility.} The lamellae collapse together due to capillary interactions leading to deformation. \reviewchange{These findings provide valuable insights into the materials selection for the design of functional surfaces. Finally, the introduction} of a \reviewchange{dual-polymer} design \reviewchange{incorporating} overstretched fibers \reviewchange{\reviewchange{offers} an additional} level of functionality, enabling reversible tuning of interlamellar \reviewchange{distance} through \reviewchange{the} thermal contraction of the overstretched fibers. This feature expands the applications potential toward adaptive systems such as smart filtration or fog-harvesting surfaces. Overall, \reviewchange{the fabricated high-aspect-ratio shape-memory materials either modulate wetting through topographical changes or undergo structural deformation driven by capillary forces. These smart materials with adjustable topography hold strong promises for smart valves fabrication, microfluidic fabrication, soft robotics and biotechnological applications.} 
\vspace{1em}\\
\textbf{Acknowledgments} \hspace{0.3cm} 
This work was supported by Deutsche Forschungsgemeinschaft (DFG) within the program SPP2171 (Grants: IO 68/15-1, 68/15-2). The authors would like to acknowledge Thorsten Pretsch and Dennis Schönfeld for providing the polymers for this research.  \reviewchange{The authors would like to acknowledge biovature GmbH for providing Fibrotiss\copyright \hspace{0.05 cm} for the fabrication of complex architectures.}


\section{Wetting on spatio-temporally modulated substrates}
\label{sec:Grawitter_Stark}
Josua Grawitter and Holger Stark\\
\textit{Division of Theoretical Physics, Institute of Phy\-sics and Astro\-no\-my, 
Technische Universität Berlin}\\

Moving fluid droplets precisely is essential for advanced lab-on-a-chip devices \cite{10.1103/RevModPhys.77.977,10.1146/annurev.fluid.36.050802.122052}, as well as self-cleaning surfaces \cite{10.1038/nmat856,10.1016/j.apenergy.2018.03.178}, and for printing with sub-droplet precision \cite{10.1021/la400948e,10.1021/acs.nanolett.5b04377}. In particular, using light for controlling fluid motion is attractive due to the high precision one can achieve \cite{10.1039/c2lc40596b}. Thus, it is a technically important but also intriguing endeavor to investigate dynamic wetting on spatio-tem\-po\-rally modulated substrates.

$\quad$ Droplets sitting on a surface move along gradients in wettability
\cite{10.1126/science.256.5063.1539,10.1126/science.288.5471.1624,10.1039/C8LC00976G,10.1039/D0CC00519C,10.1039/D0CS00268B},
as has been demonstrated by the early pioneering experiments reported in Refs. \cite{10.1126/science.256.5063.1539} and 
\cite{10.1126/science.288.5471.1624}. In particular, covering the substrate with a single layer of light-switchable molecules provides an attractive method 
to spatially and temporally control its wettability \cite{10.1126/science.288.5471.1624,10.1021/la051517x,10.1016/j.mser.2008.06.001}. Furthermore, arrays of light-responsive pillars alter wettability when subject to light \cite{10.1038/srep31702}.
\reviewchange{Electrically switchable polymer surfaces and their wettability are reviewed in Section \ref{sec:Steeb_Ludwigs}.} Droplets also move on deforming substrates along directions of varying curvature
\cite{0.1103/PhysRevLett.113.026101,10.1073/pnas.1601411113,10.1002/anie.201710668,10.1039/C7LC01297G}. It is possible to control such substrate deformations, e.g., using gels that swell under light irradiation \cite{10.1039/C7LC01297G,10.1038/nmat4569,10.1089/soro.2019.0169}.
\reviewchange{Section\ \ref{sec:Sadilov_Constante_Ionov} provides an overview over substrates with tunable and switchable topography.}

$\quad$ With this background the authors have developed a method to simulate and study the dynamics of droplets 
moving on spatio-tem\-po\-rally modulated substrates 
\cite{10.1039/d0sm02082f,10.1039/d1sm01113h,10.1039/d4sm00213j}.
In the following, we report on the work, in order to stimulate further investigations.

\vspace{1em}
\textbf{Boundary element method} \hspace{0.3cm} A spatio-temporal wettability pattern of the substrate can be implemented by the equilibrium contact or Young's angle $\theta_\text{eq}(\reviewchange{\vec{x}},t)$ 
depending on space and time, while for undulations in the substrate a spatio-temporal variation of the height $h(\reviewchange{\vec{x}},t)$
is prescribed. To access the dynamics of a droplet including shape changes initiated by such substrates, one needs to solve for the flow field of the droplet, in particular, at the surface. Since at low Reynolds number the
velocity field obeys the Stokes equations, $-\reviewchange{\nab} p + \eta \reviewchange{\nab^2 \vec{v}} = 0$, and the incompressibility condition,
$\reviewchange{\nab\cdot \vec{v}}=0$ \reviewchange{with the liquid pressure $p$ and the dynamic viscosity $\eta$}, one can use a boundary-integral equation, which relates surface and bulk velocities to surface 
integrals over surface stresses and velocities \cite{pozrikidis_boundary_1992,kim_microhydrodynamics_2005}. In Ref.\ \cite{10.1039/d0sm02082f} we \reviewchange{discretize}
the integral equation to implement a boundary element method that includes boundary conditions at the substrate and the free droplet surface as well as the Cox-Voinov
law for the contact line \cite{10.1007/BF01012963,10.1017/S0022112086000332}.
\reviewchange{This law links the contact-line velocity $v_\text{cl}$ to the difference of the cubes of dynamic and equilibrium contact angles, 
$\theta_\text{d}$ and $\theta_\mathrm{eq}$, respectively,
\begin{equation}
v_\text{cl} = \frac{\gamma}{9\eta\ln(h/\lambda)} \left( \theta_\text{d}^3 -\theta_\mathrm{eq}^3 \right) \, .\label{eq:cox}
\end{equation}
Here, $\gamma$ is the liquid-gas surface tension and the dimensionless coefficient $\ln(h/\lambda)$ is 
given by the ratio of the substrate slip length~$\lambda$ to a macroscopic length scale $h$. Also see Eq.~(\ref{eq:standard_cox_voinov}). The experiments in Ref.\ \cite{10.1021/la970825v} treat $\ln(h/\lambda)$ as a fit parameter, the value of which we use in our
investigations.}

$\quad$ When treating undulating surfaces in Ref.\ \cite{10.1039/d4sm00213j}, \reviewchange{we formalize our boundary-element approach by introducing the droplet free energy $\mathcal{F}$, which also contains volume 
and connectivity constraints, where  the latter tightly connects substrate and droplet at the interface. This allows us to formulate the
overdamped dynamics of the droplet surface in the compact form}
\begin{equation}
\bm{G} \dot{\bm{R}} = -\nabla_{\bm{R}} \mathcal{F} + \bm{F} \, ,
\end{equation}
\reviewchange{which makes our simulations much more stable.}
Here, $\bm{R}$ represents all vertices of the discretized droplet surface, $\bm{G}$ is a friction matrix that includes viscous shear-flow,
liquid-substrate, 
\reviewchange{as well as} contact-line friction, and $\bm{F}$ is a traction force.

\reviewchange{In Ref.\ \cite{10.1039/d0sm02082f} the boundary element method is tested} 
for a droplet relaxing on a substrate with uniform wettability towards its equilibrium configuration.
\reviewchange{It very well reproduces}
experiments described in Ref.\ \cite{10.1021/la970825v} for sessile glycerol droplets.
\reviewchange{In the following, we review some work, where we apply the method}
to different forms of spatio-temporally modulated substrates monitoring the induced dynamics of the droplet.

\vspace{1em}
\textbf{Droplets on spatio-temporal wettability pat\-terns} \hspace{0.3cm}

\vspace{.5em}
\textit{Substrate with oscillating wettability}\hspace{0.3cm}
\begin{figure*}[h]
    \centering
       \includegraphics[width=1\textwidth]{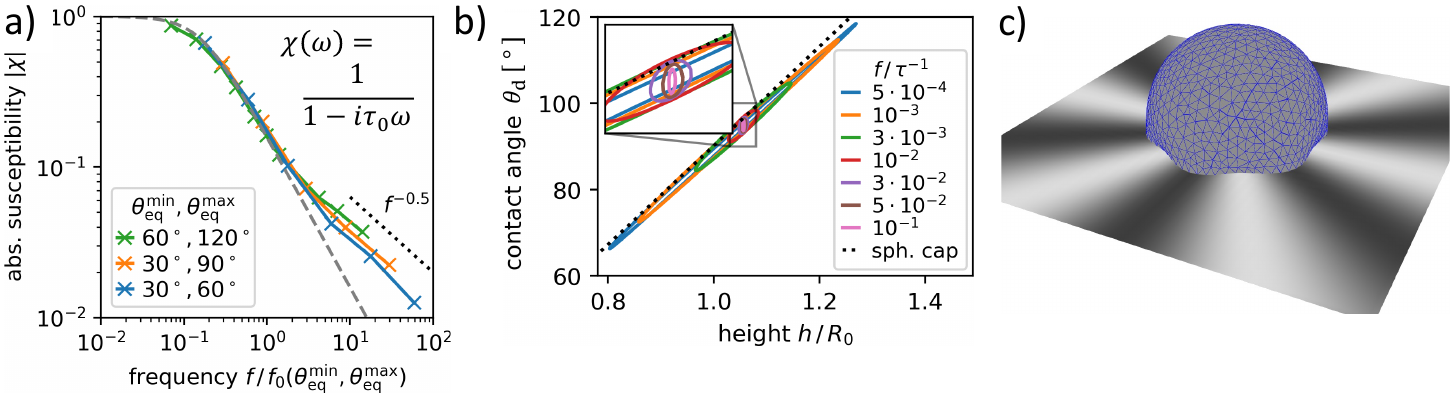}
    \caption{Oscillating substrate wettability: (a) Absolute value of dynamic susceptibility $|\chi|$ vs. frequency $f=\omega/2\pi$ for 
                  different combinations of minimum and maximum contact angles. The dashed line is a fit to a pure relaxational model (see inset)
                  and $f_0=1/\tau_0$ is a characteristic frequency.
    (b) Configuration of the droplet characterized simultaneously by \reviewchange{dynamic contact angle $\reviewchange{\theta_\mathrm{d}}$} and droplet height $h$ for different frequencies 
       $f$ with $\theta_\mathrm{eq}^\mathrm{min}=60^\circ$ and $\theta_\mathrm{eq}^\mathrm{max}=120^\circ$. The dotted line shows the limiting case of 
        the spherical-cap model valid for $f\tau_0 \ll 1$.
    (c) Droplet on an oscillating substrate with 6-fold orientational wettability pattern. All plots adapted from Ref.\ \cite{10.1039/d1sm01113h}
        with permission of Royal Society of Chemistry.}
    \label{HS_fig.1}
\end{figure*}
We \reviewchange{study}
substrates the wettability of which oscillates with frequency $f$ between a minimum ($\theta_\mathrm{eq}^\mathrm{min}$)
and maximum ($\theta_\mathrm{eq}^\mathrm{max}$) equilibrium contact angle 
\reviewchange{in}
\cite{10.1039/d1sm01113h}. The droplet reacts with an oscillation between a minimum and a
maximum dynamic contact angle that depend on $f$. The corresponding dynamic susceptibility $\chi(\omega=2\pi f)$ of the forced
oscillations follows a master curve
as the main plot in Fig.\ \subref{HS_fig.1}{(a)} shows for the absolute value. For smaller frequencies it can be approximated by a pure relaxational 
dynamics [inset of Fig.\ \subref{HS_fig.1}{(a)}]. For increasing frequency the droplet cannot follow the oscillating wettability due to the coupling between 
flow and deformable droplet shape. The characteristic time $\tau_0$ needed to collapse the data on one master curve is the relaxation time 
of the droplet, which we take from the analytic spherical cap model. There, the droplet always assumes the shape of a spherical cap and only 
friction of the contact line based on the Cox-Voinov law is included\ \cite{10.1021/la970825v,10.1039/d0sm02082f}.

$\quad$ At large frequencies, the dynamic susceptibility deviates from the simple relaxation model. This can be traced to non-reciprocal 
deformations of the droplet, which we characterize in Fig.\ \subref{HS_fig.1}{(b)} by droplet height $h$ and \reviewchange{dynamic contact angle $\reviewchange{\theta_\mathrm{d}}$}.
The time-reversed dynamics and the original dynamics differ from each other since they circulate along the closed curves in opposite directions. 
The kinematic reversibility of the Stokes equations does not prevent this non-reciprocal motion, since fluid flow couples to the deformable droplet. 
The dashed line in Fig.\ \subref{HS_fig.1}{(b)} is the result from the spherical-cap model, which is fully reciprocal in time. As a consequence of 
the non-reciprocal motion, the oscillating droplet can pump fluid within the droplet as a detailed study of tracer motion reveals\ 
\cite{10.1039/d1sm01113h}.

$\quad$ Finally, we extended the analysis also to non-uniform wettability patterns with 6-fold orientational symmetry as Fig.\ \subref{HS_fig.1}{(c)} 
shows. The non-reciprocal droplet deformation might be used as a method to mix fluids.

\vspace{.5em}
\textit{Moving wettability steps}\hspace{0.3cm}
\begin{figure}
    \centering
       \includegraphics[width=0.8\columnwidth]{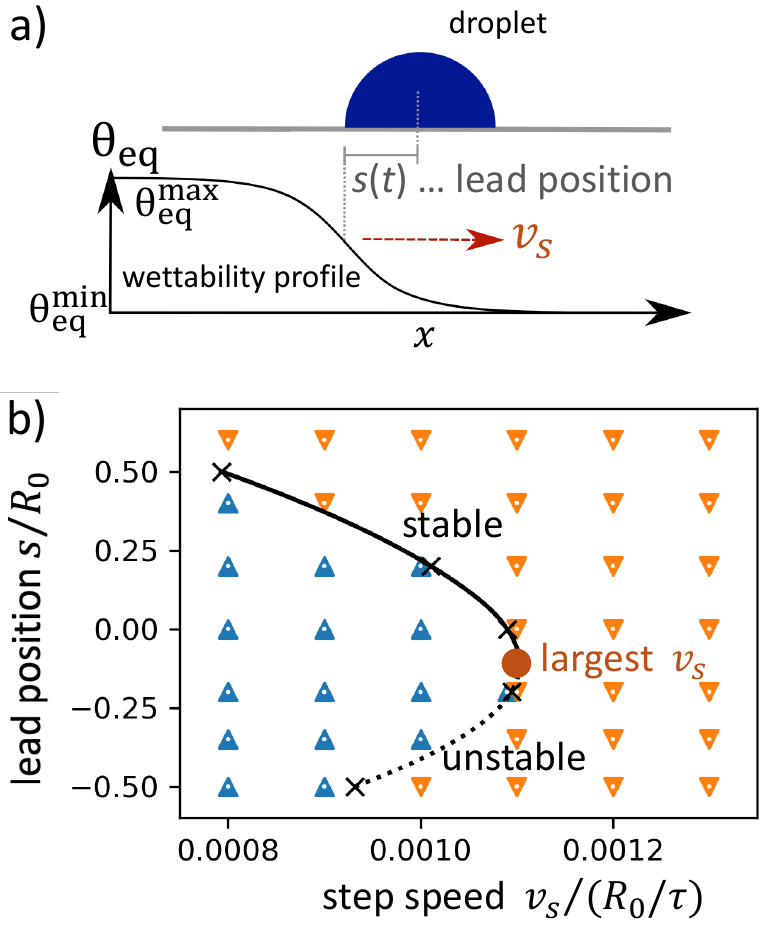}
    \caption{Moving steps in wettability: (a) The step moves with velocity $v_s$ and thereby increases the equilibrium contact angle from 
    \reviewchange{$\theta_\mathrm{eq}^\mathrm{min}$ to $\theta_\mathrm{eq}^\mathrm{max}$}. The lead variable $s(t)$ is the droplet position relative to the center of the step, where
    $s>0$ means before the center.
    (b) The solid line indicates a stable surfing state, with lead position $s=s(v_s)$, while the dashed line corresponds to an unstable fixed point.
     Starting with an arbitary lead position $s$, the blue/orange triangles show the direction in which the droplet moves relative to the step. Above a maximum step velocity, the surfing state is not stable.  Plot (b) adapted from Ref.\ \cite{10.1039/d0sm02082f} with permission 
     of Royal Society of Chemistry.}
    \label{fig.2}
\end{figure}
Droplets have the tendency to move towards regions of larger wettability or smaller contact angles since this is energetically more favorable.
So in another work we investigated if a moving step in wettability [see Fig.\ \subref{fig.2}{(a)}] is able to move the droplet forward such that
the droplet surfs on the step\ \cite{10.1039/d0sm02082f}. If the step \reviewchange{moves} too fast, it passes the droplet, which cannot follow. Fig.~\subref{fig.2}{(b)} indicates the stable 
lead position $s$ of the droplet as a function of step velocity $v_s$ (solid line), which is situated before the step center ($s=0$). 
The dashed line shows unstable fixed points since a 
small perturbation either pushes the droplet towards the surfing state or the droplet is left behind. This is indicated by the blue/orange triangles.
Above a threshold step velocity, the step is too fast and always passes the droplet. A fixed point no longer exists, which corresponds to a 
saddle-node bifurcation.

$\quad$ We also implemented a feedback mechanism, where the step velocity is adjusted such that the lead position stays constant.
This reproduces the line of fixed points in Fig.\ \subref{fig.2}{(b)}.

\vspace{.5em}
\textit{Travelling wettability and substrate-undulation waves}\hspace{0.3cm}
\begin{figure*}
    \centering
       \includegraphics[width=0.85\textwidth]{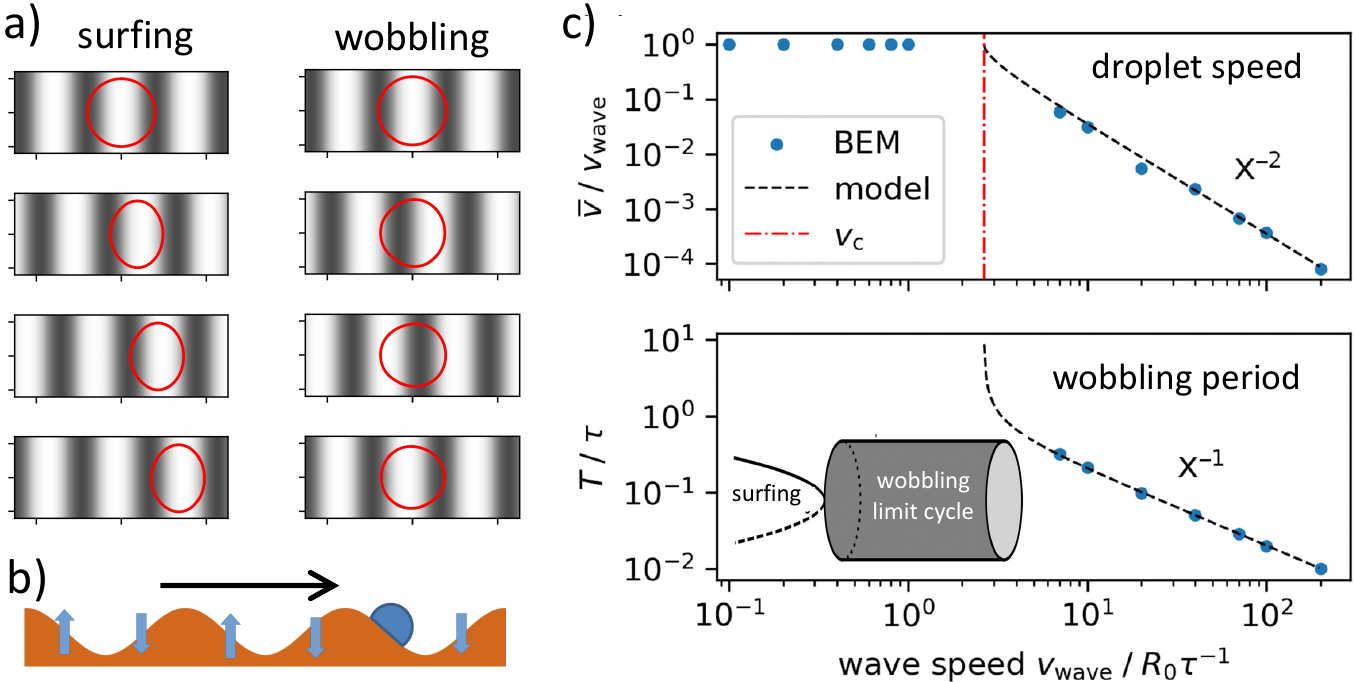}
    \caption{(a) A droplet experiencing a wave of wettability either surfs on the wave ($v_\text{wave} < v_\mathrm{c}$) or performs wobbling
                       ($v_\text{wave} > v_\mathrm{c}$). 
                       Along the shading from white to black, the equilibrium contact angle increases or the wettability of the
                       substrate decreases.
                  (b) A travelling wave in substrate undulations also moves the droplet forward in the surfing and wobbling regime.
                      The blue arrows show the local substrate moving up and down vertically.
                  (c) For the wettability wave, mean droplet speed and wobbling period plotted \emph{vs.} wave speed $v_\text{wave}$.
                      Blue dots and dashed line show the respective results from the implemented boundary element method and the modeling
                      by the Adler equation. The transition from surfing to wobbling occurs at a critical wave velocity $v_\mathrm{c}$ (red dashed-dotted line).
                      Inset: Illustration of the SNIPER bifurcation. 
                      Plots (a) and (c) adapted from Ref.\ \cite{10.1039/d4sm00213j} with permission of Royal Society of Chemistry.}
    \label{HS_fig.3}
\end{figure*}
Droplets moving on substrates due to travelling waves either of wettability or substrate undulations are 
illustrated in Figs.\ \subref{HS_fig.3}{(a, b)} \cite{10.1039/d4sm00213j}.
For small wave velocity $v_\text{wave}$, the droplet surfs on the wave. Similar to the \reviewchange{case of the moving} wettability step, it sits in a region with
negative slope of equilibrium contact angle or positive slope in wettability, which pushes the droplet forward [see Fig.\ \subref{HS_fig.3}{(a)}, left].
For the undulating substrate, the wetting droplet has a tendency to move towards regions of larger curvature [see Fig.\ \subref{HS_fig.3}{(b)}],
where less free surface of the droplet is exposed. This mechanism is called curvi-propulsion \cite{0.1103/PhysRevLett.113.026101} and 
enables the droplet to surf on the wave always lagging behind the valley. However, when the wave speed exceeds a critical value $v_\mathrm{c}$, the droplet cannot follow, and in both cases it
performs a wobbling motion [see Fig.\ \subref{HS_fig.3}{(a)}, right]. The droplet traverses the crest towards the subsequent valley, while being pushed forward more slowly.

$\quad$ The fact that in both cases the droplet is sinusoidally forced by the travelling wave can be mapped onto a non-uniform oscillator described
by the  Adler equation for the phase variable $\phi = - k y_\text{drop}$, where $y_\text{drop}$ is the droplet position and $k$ the wave 
number \cite{10.1109/JRPROC.1946.229930,doi.org/10.1201/9780429398490,10.1103/PhysRevLett.97.204501},
\begin{equation}
\dot{\phi} = a - c  \sin \phi \, .
\end{equation}
Here, $a = k v_\text{wave}$ and $c= k v_\mathrm{c}$ is the maximum driving strength of the wave, which determines the critical wave speed $v_\mathrm{c}$.
Solutions of the Adler equation are well known \cite{doi.org/10.1201/9780429398490}. In the wobbling regime, one obtains for the wobbling 
period $T$ and the mean droplet velocity $\bar{v}$ averaged over $T$ the following expressions:
\begin{equation}
T = \frac{2\pi/ k}{\sqrt{v_\text{wave}^{2} - v_\mathrm{c}^2}} \enspace \text{and} \enspace \frac{\bar{v}}{v_\text{wave}} = 1-\sqrt{1- 
\frac{v_\mathrm{c}^2}{v_\text{wave}^2}} \, .
\end{equation}
For the travelling wettability wave, the plots in Fig.\ \subref{HS_fig.3}{(c)} show mean droplet speed and wobbling period plotted \emph{versus} 
wave speed. They demonstrate the excellent agreement between the numerical results and the modeling with
the Adler equation. Since in the wobbling regime close to the critical wave speed $v_\mathrm{c}$ the necessary simulation time becomes very \reviewchange{long}, we do not show
any data points there.

$\quad$ The inset in the bottom plot of Fig.\ \subref{HS_fig.3}{(c)} illustrates the occuring saddle-node-infinite-period (SNIPER) bifurcation 
\cite{10.1103/PhysRevLett.97.204501}. 
Below $v_\mathrm{c}$ a stable and an unstable fixed point exist, which at $v_\mathrm{c}$ transition into a limit cycle (wobbling state) with a diverging period 
exactly at $v_\mathrm{c}$. This is in contrast to the moving wettability step, where the droplet ultimately stops moving for large step velocities.

$\quad$ For the travelling substrate-undulation wave, the same description of the droplet dynamics with the Adler equations is valid but 
with a slight modification. Whereas for the wettability wave the mean droplet speed vanishes \reviewchange{at} large wave speeds as 
$\bar{v} \propto 1/v_\text{wave}$ [see Fig.\ \subref{HS_fig.3}{(c)}], for the undulation wave it assumes a value $\bar{v} = \alpha v_\text{wave}$ 
with $\alpha$ smaller than $10^{-2}$. This is due to the substrate undulations always lifting up and down the droplet, which is never in rest. 
In der Adler equation this behavior can be modeled by a small correction term added to the driving strength $c$, which depends on 
$v_\text{wave}$ \cite{10.1039/d4sm00213j}.


\vspace{1em}
\textbf{Outlook} \hspace{0.3cm}
The presented theoretical work investigates the dynamics of wetting droplets on spatio-temporally modulated substrates,
also with the aim of controlling droplet motion, relevant for lab-on-a-chip applications. Besides light-induced wettability patterns,
designing substrate undulations is a promising method. An interesting direction for future studies is the wetting of materials 
with controllable softness such as photoswitchable physical gels\ \cite{10.1021/acsami.2c22979}. Droplets travel up gradients in 
softness, a phenomenon known as durotaxis, which provides another tool to manipulate wetting droplets \cite{10.1073/pnas.1307122110}. 
Durotaxis also occurs on a thin elastic sheet  Ref.\ \cite{10.1126/science.1144616,10.1137/24M1641142} the softness of which can be controlled by an external tension along its edge. We have extended the presented boundary element method 
to a droplet sitting on an elastic sheet and plan to study durotaxis in this system.

\vspace{1em}
\textbf{Acknowledgments} \hspace{0.3cm} 
We thank Sebastian Aland, Akash Choudhary, Stefan Karpitschka, Thomas Mallouk, Dirk Peschka, Juliane Simmchen, and Uwe Thiele
for helpful discussions. This work was funded by the German Research Foundation (DFG) via  Collaborative Research Center 910 and within 
the priority program SPP 2171 (Grant No.\ 505839720).


\section{Electrically switchable conjugated polymer surfaces and their wettability}
\label{sec:Steeb_Ludwigs}
Holger Steeb\textsuperscript{1,3} and Sabine Ludwigs\textsuperscript{2,3}\\
\textit{\textsuperscript{1}Institute of Applied Mechanics (MIB), University of Stuttgart}\\
\textit{\textsuperscript{2}IPOC-Functional Polymers, Institute of Polymer Chemistry, University of Stuttgart}\\
\reviewchange{\textit{\textsuperscript{3}SC Simtech, University of Stuttgart}}\\

\textbf{Introduction into conducting polymers} \hspace{0.3cm} Bioinspired design of polymer surfaces which mimic natural surface properties such as the Lotus effect of certain plant leaves typically involves both polymer surface chemistry, i.e., polar versus apolar properties, as well as surface topography manipulation in terms of surface roughness \cite{10.1021/acsnano.5c04840,10.1006/anbo.1997.0400}. Going beyond passive polymer surfaces, research on stimuli-responsive surfaces represents a particularly interesting approach for switchable surface design, e.g., by switching from hydrophobic to hydrophilic properties. In the case of poly(N-isopropylacrylamide) (PNIPAM) films and brush surfaces large changes from hydrophilic to hydrophobic properties can be achieved below and above the lower critical solution temperature in aqueous environments \cite{10.1021/cm049562y,10.1016/j.pmatsci.2020.100702,10.1002/polb.23356}. Polyelectrolyte brushes, e.g., based on polyacrylic acid, show strong changes as a function of pH value or ionic strength \cite{10.1002/adma.202509580}. The application of electric fields further enables external control to tailored wettability effects on surfaces. Conventional electrowetting can be used to change the wettability of a solid material by applying an electric potential between a liquid and the solid which involves electrostatic forces \cite{mugele-2019}.

\begin{figure*}[h]
\centering
\includegraphics[width=0.95\textwidth]{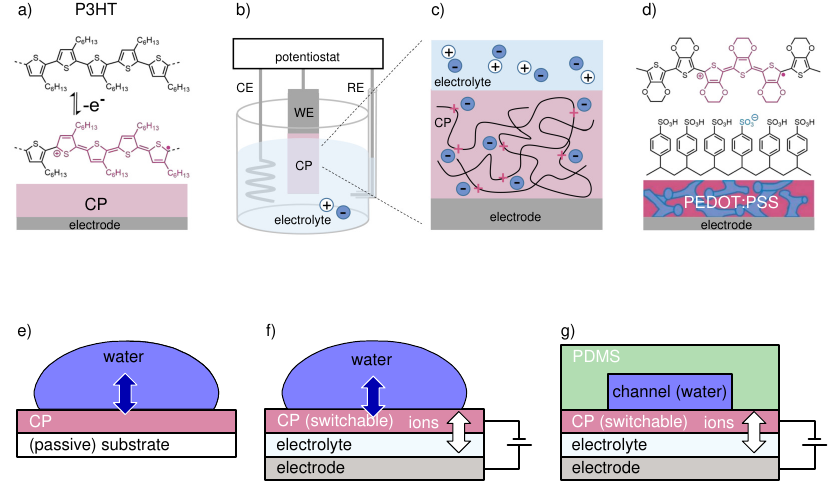}
\caption{\reviewchange{(a) A} poly(3-hexylthiophene) (P3HT) polymer in its neutral state. Upon oxidation, commonly referred
to p-type doping, P3HT can be reversibly oxidized to radical cations / polaronic species which are delocalized over a few monomer
units. \reviewchange{(b) Electrochemical} three-electrode setup with a CP film on top of the working electrode (WE), a counter electrode (CE) and a reference electrode (RE). The electrochemistry is performed in a liquid electrolyte with a salt dissolved in a solvent. \reviewchange{(c) Upon} electrochemical oxidation of the CP film, e.g., P3HT, counterbalancing anions from the electrolyte have to be incorporated into the film for charge neutrality reasons. \reviewchange{(d) shows} the commercially available PEDOT:PSS where the PEDOT is in an oxidized polaronic state and the polyelectrolyte poly(styrenesulfonic acid)/poly(styrenesulfonate) counterbalances the doped PEDOT backbone, an interdispersed morphology is expected for this mixed conductor which can be deposited from an aqueous dispersion.
\reviewchange{(e) Illustration} of water contact angle measurements for a CP film at ambient conditions. \reviewchange{(f) Contact} angle measurements for a solid-state wetting device. Here, the CP film lies on top of a solid-state electrolyte layer \reviewchange{(acting as an ion reservoir)} and the oxidation state of the CP can be switched by application of a potential with an underlying electrode. \reviewchange{(g) Setup} of a solid-state microfluidic device including a redox-switchable CP film as bottom interface, \reviewchange{cf. switchable microfluidic device in \cite{10.1039/b609893b}}.}
\label{fig-01}
\end{figure*}

Combination of electric fields with conjugated polymer science further leads to a variety of different effects and new phenomena. Conjugated polymers (CPs) are characterized by conjugated backbones, and they belong to the class of conducting polymers \cite{skotheim-2019}. One of the most-studied work-horses of the organic electronics community is poly(3-hexylthiophene) (P3HT) \cite{10.1007/978-3-662-45145-8}, Fig.~\subref{fig-01}{(a)}. Non-conducting in its neutral state P3HT films can be doped or charged which has huge influences on their optical and electronic properties. Doping means changes of the redox state (oxidation and reduction) and the generation of polaronic (radical cation) and / or bipolaronic (dication) species on the backbone. In an electrochemical experiment a CP film on top of a working electrode is charged in the presence of an electrolyte [Fig.~\subref{fig-01}{(b, c)}]. Upon change of the electrochemical potential the oxidation state of the CP can be reversibly switched which involves ion intercalation and solvent transfer into the film, macroscopically evidenced by color changes, conductivity changes and swelling effects \cite{10.1021/acs.macromol.1c02515}.

The method of electropolymerization allows to synthesize CP films from monomer-containing electrolyte solutions directly on top of the working electrode \cite{10.1021/cr900226k}. Electropolymerization provides a straightforward approach to change monomer design and therefore polymer chemistry and at the same time surface topography and roughness by
modification of electropolymerization conditions, which has strong effects on the surface wettability \cite{10.1016/j.progpolymsci.2013.10.003}.

Conjugated polymers are also accessible via chemical polymerization techniques which provides more freedom in chemical design, but always involves an additional step of film deposition from polymer solutions onto surfaces / electrodes. Typically, conjugated polymers are semicrystalline, as is regioregular P3HT \cite{tremel-2014}. The surface deposition technique, solvent choice and post-processing technology strongly govern the crystallinity and surface topography. \reviewchange{While} spincoating leads to rather smooth top surfaces, controlled crystallization techniques such as solvent vapor crystallization, mechanical rubbing or nanofiber growth can be used to obtain different roughness \cite{10.1016/j.electacta.2018.02.126}. As with other polymer films, conducting polymers can be modified by top-down lithographic approaches. Topographically patterned P3HT could \reviewchange{for example} be obtained by controlled crystallization in field effect transistor substrates, with involvement of surface treatment with self-assembled monolayers \cite{10.1039/C2NR12037B}.

Poly(ethylenedioxythiophene):poly(styrenesul\-fonate) (PEDOT:PSS \cite{elschner-2010}) is another famous
chemically synthesized polymer, Fig.~\subref{fig-01}{(d)}. PEDOT:PSS can be regarded as polyelectrolyte complex between PEDOT in its highly doped electronically conducting state and PSS as polyelectrolyte which on the one hand provides the anions to provide charge neutrality and on the other hand allows for water processability of otherwise rather insoluble PEDOT. In terms of morphology, PEDOT:PSS films are described to form interdispersed continuous phases \cite{10.1039/C8CP07141A} of the PEDOT and PSS - which has been proven for example by humidity dependent AC-impedance and DC measurements of the electronic and ionic conductivity \cite{10.1021/acsami.9b21181}. The presence
of the polyelectrolyte phase makes PEDOT:PSS hydrophilic and susceptible to water uptake, both from liquid water but also from environmental humidity.
In the case of PEDOT:PSS micropatterns have for example been achieved by printing
technologies and nanopatterns by lithographic top-down technology \cite{10.1002/admt.201700344,10.1002/app.47029}.

To summarize conjugated polymers offer a unique toolbox for surface design which is highly
interesting for wetting studies, both from a fundamental point-of-view but also from a device integration perspective where CP surfaces come directly in contact with liquids but also with other surfaces in electrochemical switching devices \cite{10.1039/b609893b}. 

\vspace{1em}
\textbf{Wetting studies of CP films}\hspace{0.3cm}
In the following, we review the effects of surface roughness, doping state and environmental conditions on the wettability conditions of some representative CP films.
\begin{figure*}[h]
\centering
\includegraphics[width=1.0\textwidth]{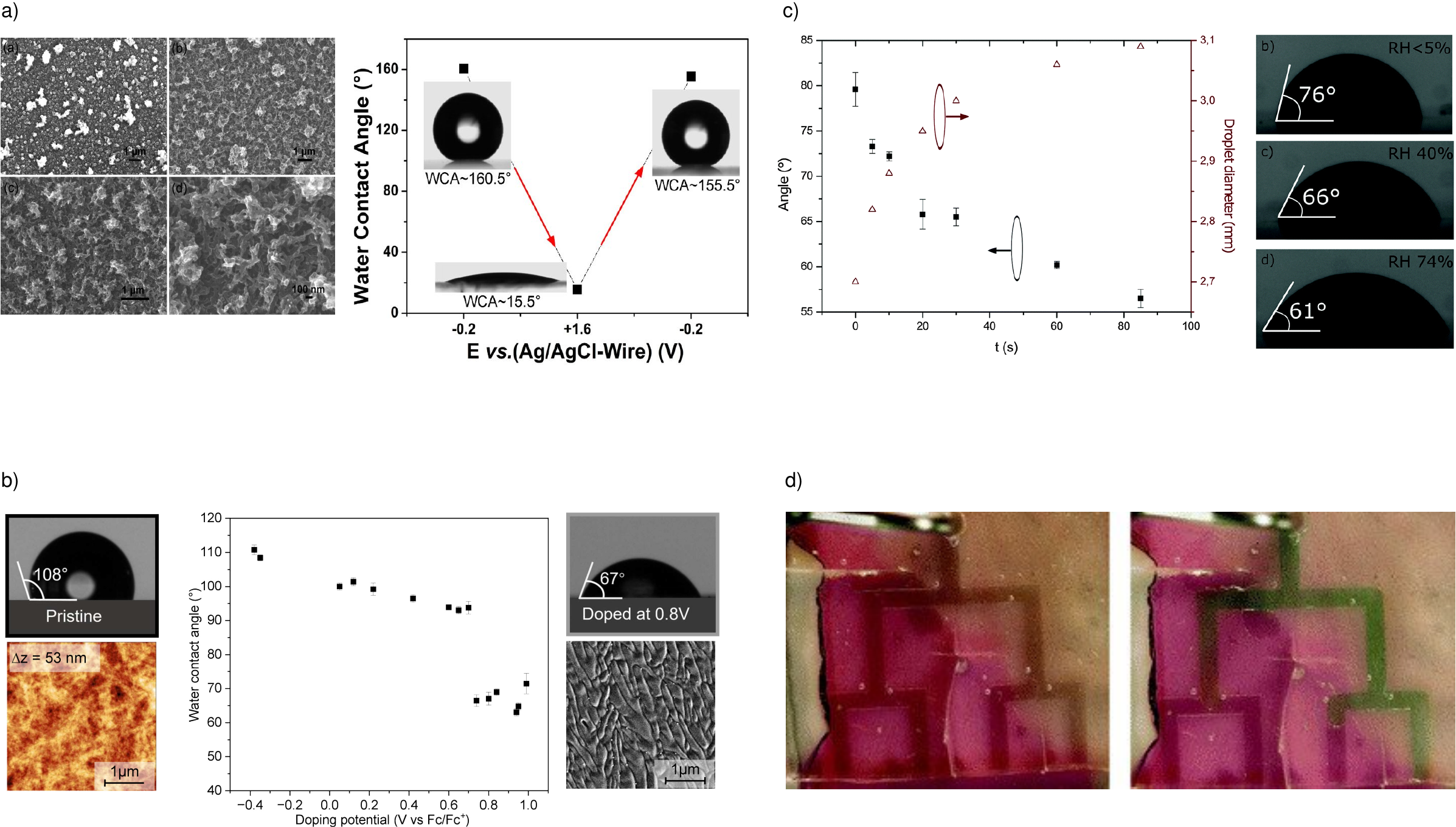}
\caption{(a) shows the top morphology of conducting polymer films made by electropolymerization of P3MT and PEDOT (top images) and P3MT electropolymerized on top of PEDOT with different magnifications. \reviewchange{The top surface can be switched from a superhydrophobic ($\sim$ 160° WCA) to a superhydrophilic ($\sim$ 16° WCA) surface. Copyright American Chemical Society \cite{10.1021/am5043627}.}  \reviewchange{(b) Contact angle variations of up to 41° of P3HT films with different doping states \cite{10.1140/epje/s10189-026-00608-5}}. The atomic force microscopy image on the left shows smooth surface topography for the hydrophobic surfaces, while the scanning electron microscopy image reveals wrinkle-like morphologies for highly doped hydrophilic surfaces. (c) shows the sensitivity of PEDOT:PSS films to measurement conditions. The water contact angle is decreasing with time while the droplet diameter increases. Measurements of films at different r.h. yield contact angles between 76 and 61°. \reviewchange{Copyright Royal Society of Chemistry \cite{10.1039/c6sm00599c}}.
\reviewchange{(d) Photographs of a} switchable microfluidic solid state-device. \reviewchange{The left panel shows} a microfluidic channel with an empty microchannel. \reviewchange{The right panel} depicts the same device after water (dyed with a green ink) has been guided through the right part of the microchannels. \reviewchange{Copyright Royal Society of Chemistry \cite{10.1039/b609893b}}}
\label{fig-02}
\end{figure*}

\vspace{1em}
\textit{Wetting of electropolymerized films}\hspace{0.3cm} In the literature especially the method of electropolymerization has attracted a lot of attention for surface design for its versatility in terms of (co)monomer design. Besides from chemical composition, the surface geometry, i.e., surface roughness, can be tuned easily by electropolymerization conditions. We refer for example to a review by Guittard and coworkers \cite{10.1021/acsnano.5c04840}. Fig.~\subref{fig-02}{(a)} shows scanning electron microscope images of different electropolymerized surfaces of poly(3-methylthiophene) (P3MT) and PEDOT [top images of Fig.~\subref{fig-02}{(a)}] and the combination of P3MT electropolymerized on top of an electropolymerized highly porous PEDOT \cite{10.1021/am5043627}. These PEDOT layered films show a porous and nanoscale roughness with the ability of a reversible wettability switching between superhydrophobic (water contact angles $>$ 150°) and superhydrophilic states (water contact angle $\approx$ 0°). If the PEDOT film is dedoped at a potential of -0.2 V, superhydrophobicity is \reviewchange{observed}. A superhydropilic state is obtained after doping at a potential of +1.6 V, \reviewchange{see} the WCA graph as function of potential in Fig.~\subref{fig-02}{(a)}. 
The use of chemically functional comonomers, e.g., azidomethyl-ethylenedioxythiophene (EDOT-azide) further opens \reviewchange{pathways} to modify the chemistry of the surfaces. The possibility of electropolymerization of copolymers of EDOT-azide and terthiophene monomers \reviewchange{allows} for example to add sulfonate groups by click chemistry to the electropolymerized surfaces \cite{10.3762/bjoc.11.39}, which drastically \reviewchange{changes} the water contact angle.

\vspace{1em}
\textit{Wetting of P3HT films with different degrees of doping}\hspace{0.3cm}
Early studies on wetting of P3HT go back to Ingan\"as and coworkers \cite{10.1021/la061606p} who showed in situ Wilhelmy balance surface energy determination of P3HT films. The role of electrolyte on the electrochemical switching of polythiophene films \reviewchange{is} for example studied by Lin et al. \cite{10.1021/la900387m}. \reviewchange{This} study \reviewchange{shows} that the biggest effects could be induced with SO$_\text{4}^\text{2-}$ as counteranion in the electrochemistry with water contact angle variations of about 30° between oxidized and neutral states of the CP. Bigger effects could only be obtained by polymer films deposited on micrometer-sized posts, highlighting the role of surface topography on wetting effects.  

Wetting properties of P3HT films doped to different oxidation states by an electrochemical doping strategy and showing high electronic conductivities \cite{10.1021/acs.chemmater.0c01293} have been also recently investigated by the group of Ludwigs \cite{10.1140/epje/s10189-026-00608-5}. They performed sessile drop and dynamic water contact angle measurements for P3HT films which proved to show doping states up to very high doping levels, Fig.~\subref{fig-02}{(b)}. 
\reviewchange{Besides static contact angle measurements, contact angle hysteresis, i.e. the difference between receding and advancing contact angles has been additionally characterized.}
The presence of bipolaron species was for example confirmed by UV-vis spectroscopy. The evolution of wettability correlates with doping state and is strongly influenced by morphological changes upon doping. A key finding is that doping above a certain threshold value (around 0.7 V) leads to reduction of the water contact angle. While the surface morphology remains rather smooth up to this value, higher doped states show wrinkle-like morphologies. Within this work, a significant \reviewchange{maximal} water contact angle variation of up to 41° from the pristine to the fully doped state is observed. The wrinkled morphology is attributed to strong swelling and shrinking effects during electrochemical doping, in particular upon preparation of bipolaron states.
      
\vspace{1em}
\textit{Wetting of PEDOT:PSS films – influence of relative humidity}\hspace{0.3cm} As described above, PEDOT:PSS is a combination of a doped conducting polymer and a polyelectrolyte, therefore the films are highly hygroscopic and water can penetrate the films as well. Relative humidity (r.h.) has a significant impact on the properties. Swelling, i.e., large \reviewchange{volumetric} deformations caused by water diffusion into the CP network is one mechanical effect which is used for actuator devices \cite{10.1002/adma.202170067}. These adaptive surfaces further show interesting effects on the \reviewchange{wetting} behavior. Duc and coworkers \cite{10.1039/c6sm00599c} \reviewchange{use} sessile drop and captive bubble techniques \reviewchange{to} investigate the influence of environmental conditions like r.h. as well as water swelling on the wettability of pristine and crosslinked PEDOT:PSS films. They highlight the hydrogel-like behavior of the films which has drastic influences on the wetting behavior. Fig.~\subref{fig-02}{(c)} shows the effects of water contact angle and droplet diameter with time: the water contact angle decreases from 80° to 60°, while the droplet size increases in parallel. Different water contact angles are observed for different relative humidities, as is shown with the right images in Fig.~\subref{fig-02}{(c)}. The effects of ageing and crosslinking are discussed in this publication as well. This is a study which is particularly relevant for applications in biosensing where the PEDOT:PSS is often applied as active material in organic electrochemical transistors which work in aqueous environments \cite{10.1038/ncomms3133}. 

\vspace{1em}
\textbf{Towards solid-state wetting devices}\hspace{0.3cm}Solid-state devices have been developed to construct well-controlled electrochemical wettability switches. The switching principle is sketched in Fig.~\subref{fig-01}{(f)}. The solid state-device is based on an electrode with a solid electrolyte as ion reservoir on top of it. The CP is deposited on top of the solid electrolyte. Upon application of a potential, the oxidation state of the CP can be changed, while ions are diffusing from the electrolyte into the CP to counterbalance the charges. The switching of the redox state has direct influences on the wettability of \reviewchange{the} top surface of the CP film. 
The group of Berggren has \reviewchange{performed} systematic studies of such devices with P3HT films \cite{10.1016/j.susc.2006.03.039}.
For the solid electrolytes mixtures of poly(sodium 4-styrenesulfonate), D-sorbitol, glycerol, Magnesium sulphate, and water were for example deposited and dried. Switching studies showed water contact angles between 77° for the oxidized state and 95° for the neutral state, issues of slow switching times and only partial reversibility were mentioned. 

In a follow-up study Berggren and coworkers \reviewchange{present} switchable microfluidic solid-state devices \cite{10.1039/b609893b} \reviewchange{based} on the fundamental idea sketched in Fig.~\subref{fig-01}{(g)}. \reviewchange{To} control the flow and transport of liquids in microfluidic channels, 
\reviewchange{patterned wettability switches were integrated in the microfluidic devices. Thus
the individual electronic properties of the channels of the y-junction, and therefore also the individual chemical properties,} are controlled by changing 
\reviewchange{electrochemically} the doping state of the CP at the bottom of the individual channels. 
The surrounding materials on the top and the side walls \reviewchange{of channels} are classical passive polymers like polydimethylsiloxane (PDMS) used in soft lithography \cite{xia-1998}. 
Changing the applied potential of the patterned microfluidic wettability switches guide the liquid through the individual channels of the device on demand. Fig.~\subref{fig-02}{(d)} shows a PDMS microfluidic channel system with two bifurcations with P3HT as bottom which can be locally switched from a neutral more hydrophobic state to a hydrophilic oxidized state. Due to smart patterning of the P3HT film and applying low voltages water can be guided through areas with hydrophilic bottom surfaces. 

The integration of solid-state devices into microfluidic chips replaces classical ``external'' valves and \reviewchange{allows for} programmable electronic control of flow and transport in microfluidic low-cost printed devices.

\vspace{1em}
\textbf{Acknowledgements}\hspace{0.3cm}
The authors gratefully acknowledge financial support from the DFG (No. 505840677 within SPP 2171).


\section{Vesicles in contact with surfaces}
\label{sec:Wesenberg_Mueller}
Lucia Wesenberg and Marcus Müller\\
\textit{Institute for Theoretical Physics, Georg-August-Universität Göttingen}\\

\textbf{Vesicles \textit{versus} Drops} \hspace{0.3cm}
Lipid bilayers are supramolecular assemblies composed of \reviewchange{a large number} of lipid molecules that self-\reviewchange{assemble} through their amphiphilic character, thereby shielding their hydrophobic tails from the surrounding aqueous fluid. While maintaining the membrane's structural integrity at the macroscopic level, the constituent lipids laterally diffuse, allowing the membrane to readily deform while preserving a fixed \reviewchange{total surface} area. 

Vesicles are closed lipid bilayer structures that play a crucial role in reliably maintaining the compartmentalization of cells and subcellular organelles. They are involved in a multitude of biophysical transport and trafficking processes essential to cellular function. In the following, we focus on the interaction of vesicles with surfaces, while excluding processes that alter membrane topology, such as pore formation, vesicle fusion \cite{10.1016/j.chemphyslip.2014.07.010} or fission \cite{10.1038/s41467-024-47122-w}, or spreading of vesicles on surfaces \cite{10.1021/la400119e, 10.1021/acs.jpclett.8b02092}. The interaction of vesicles with surfaces lies at the intersection between soft matter, biophysics, and surface science. On the cellular scale, for instance, the adsorption of a synaptic vesicle on the plasma membrane of the presynapse constitutes an essential first step in synaptic neurotransmitter release \cite{10.1146/annurev.neuro.26.041002.131412}. On larger scales, the mechanics of cell-cell interactions play a key role in collective biological phenomena such as tissue morphogenesis \cite{10.1038/nrm.2017.98}.

Vesicle radii, $R$, span an extraordinary range from approximately 20 nm in synaptic vesicles (SVs) \cite{10.1146/annurev.neuro.26.041002.131412} to more than 100 $\mu$m for Giant Unilamellar Vesicles (GUVs) \cite{10.1039/C8CS00162F}. Correspondingly, a broad spectrum of models and simulation techniques has been applied to investigate their properties \cite{10.1021/ja035209, 10.1016/j.chemphyslip.2014.07.010, 10.1103/PhysRevE.64.041913}. These approaches range from atomistic modeling, which resolves the detailed chemical interaction between lipids and surfaces -- including \textit{inter alia} electrostatic interactions, Ca$^{2+}$-bridging \reviewchange{and} hydrogen bonding -- to mesoscopic continuum descriptions such as self-consistent-field theory \cite{10.1038/s41467-024-47122-w} or phase-field models \cite{10.1016/j.jcp.2004.01.029, 10.1016/j.jcp.2009.07.027, 10.1016/j.jcp.2014.08.016, 10.1039/D3SM00876B}, and finally to highly coarse-grained Helfrich models \cite{10.1515/znc-1973-11-1209, 10.1103/PhysRevE.75.011908, 10.1103/PhysRevE.66.041604}. The latter description applies when the membrane thickness, $d \approx 3$ nm, is much thinner than the characteristic geometric length scales of the vesicle  -- its radius, $R$, and the inverse of its maximal principal curvature, $C^{-1}_{\max}$. The self-assembled lipid membrane is conceived as an \reviewchange{elastic sheet} such that the membrane configuration is completely specified by the membrane shape itself. The microscopic properties of the self-assembled lipid bilayer are independent of the membrane configuration and enter only through a small set of intrinsic elastic properties: the membrane bending and Gaussian moduli, $\reviewchange{\kappa_\mathrm{B}}$ and $\reviewchange{\kappa_\mathrm{G}}$, and the spontaneous curvature, $H_0$. The free energy of the vesicle configuration takes the form of the Canham-Helfrich Hamiltonian \cite{10.1515/znc-1973-11-1209, 10.1080/00018739700101488, 10.1007/978-3-662-05105-4_2, 10.1088/1361-648X/aa6313} 
\begin{eqnarray}
{\cal H}_0 &=& \int \mathrm{d}\reviewchange{A} \left[ \frac{\reviewchange{\kappa_\mathrm{B}}}{2} \left(C_1+C_2-H_0 \right)^2 + \reviewchange{\kappa_\mathrm{G}} C_1C_2 + \reviewchange{\tilde{\gamma}} \right] \nonumber \\
&\sim& \reviewchange{\kappa_\mathrm{B}} + \reviewchange{\tilde{\gamma}} R^2.
\label{eqn:Helfrich}
\end{eqnarray}
also see Section \ref{sec:Mokbel_Aland}. Here, $C_1$ and $C_2$ denote the local principal curvatures of the membrane sheet. Due to lipid flip-flops between the two apposing leaflets of the bilayer membrane, the two leaflets are assumed to be symmetric, and the spontaneous curvature of the bilayer membrane vanishes, $H_0=0$. Furthermore, for vesicles without lateral, in-plane structure, $\kappa_\mathrm{G}$ is spatially uniform, and the integral over the Gaussian curvature is determined by topology via the Gauss-Bonnet theorem, rendering this contribution 
independent of the membrane shape. Since stretching the membrane area is far more costly than bending, the total membrane area is effectively conserved. This constraint is enforced by a Lagrange multiplier, $\reviewchange{\tilde{\gamma}}$, which sets the membrane tension. The second line in Eq.~(\ref{eqn:Helfrich}) indicates the characteristic scaling with vesicle size, $R$.

Since the vesicle compartmentalizes space, the fluids inside and outside may differ in their mass density, $\Delta \rho$, giving rise to buoyancy effects in a gravitational acceleration field, $g$. In experiments, gravity is often employed to sediment vesicles onto a surface. The associated buoyancy contribution to the free energy reads \cite{10.1209/0295-5075/32/5/009, 10.1021/acs.langmuir.3c02715}
\begin{equation}
{\cal H}_\mathrm{B} =   \int  \mathrm{d}\reviewchange{V}\; \Delta \rho g z \sim \Delta \rho g R^4 \equiv \reviewchange{\kappa_\mathrm{B}} \tilde \varepsilon_{b}.
\label{eqn:buoyancy}
\end{equation}
The integral extends over the vesicle volume, and the height coordinate, $z$, is measured along the direction of gravity.

The interaction of a vesicle with a surface is, in the simplest case, characterized by the free-energy contribution
\begin{equation}
\begin{split}
{\cal H}_\mathrm{W} &= \int \mathrm{d}\reviewchange{A}\; V_\mathrm{W}(z)
\approx \reviewchange{-}\Delta \reviewchange{\gamma_{w}} A_\mathrm{c} \\
&\sim \reviewchange{-}\Delta \reviewchange{\gamma_{w}} R^2
\equiv \reviewchange{-\kappa_\mathrm{B}} \tilde \varepsilon_{w},
\end{split}
\label{eqn:wall}
\end{equation}
where $V_\mathrm{W}(z)$ denotes the interaction free energy of placing a unit area of membrane a distance $z$ atop a solid, planar surface. In the final expression, we have assumed a zero-range interaction, such that the interaction energy is proportional to the membrane–substrate contact area, $A_\mathrm{c}$. $\Delta \gamma_{w}$ represents the free-energy difference \reviewchange{per area between the bare surface and a surface covered by the membrane,
denoted as adhesion strength below}. Neglecting thermal fluctuations, the equilibrium vesicle shape is determined by minimizing the total free energy, ${\cal H}_0+{\cal H}_\mathrm{B}+{\cal H}_\mathrm{W}$.

This Helfrich description resembles the interface Hamiltonian, employed in the theory of wetting phenomena \cite{10.1103/PhysRevLett.50.1387, 10.1103/PhysRevB.27.4499, 10.1103/RevModPhys.81.739}, where the configuration of a liquid drop is likewise specified solely by the geometry of the liquid–vapor interface. In that context, the properties of the liquid-vapor coexistence are encoded in the intrinsic liquid-vapor interface tension, \reviewchange{$\gamma$}, while the interaction of a liquid-vapor interface with a supporting surface at distance $z$ is quantified by the interface potential or wetting free energy, $f(z)$ (cf.~\reviewchange{Section}~\ref{sec:Voss_Thiele}). Its minimum at microscopic distances satisfies $f^*=\Delta \gamma_{w} - \reviewchange{\gamma}$.  

Although both descriptions share the same mathematical structure -- minimizing a free-energy functional over the membrane or interface shape -- the underlying physics of lipid vesicles and liquid drops in contact with a surface differ fundamentally:

(i) For a liquid drop, the conserved quantity is the enclosed volume, and the liquid-vapor interface tension, $\reviewchange{\gamma}$, is an intrinsic material property, dictated by the thermodynamics of phase coexistence and independent from the drop's shape. In contrast, for a lipid vesicle, the membrane area is effectively conserved, and $\reviewchange{\tilde{\gamma}}$ in the Helfrich Hamiltonian acts as the associated Lagrange multiplier enforcing this constraint. Consequently, the membrane tension, $\reviewchange{\tilde{\gamma}}$, depends on the vesicle configuration. 

(ii) For a liquid drop, the local force balance at the three-phase contact line results in Young's equation \cite{10.1098/rstl.1805.0005}, $\cos \reviewchange{\theta_\mathrm{eq}} = \Delta \gamma_{w}/\reviewchange{\gamma}$ \reviewchange{[also see Eq.~(\ref{eq:youngs_law})]}, which relates the \reviewchange{equilibrium contact angle $\reviewchange{\theta_\mathrm{eq}}$} between the liquid-vapor interface and the planar surface to the surface free-energy difference, $\Delta \gamma_{w}$, and the liquid-vapor interface tension. Importantly, at fixed $\Delta \gamma_{w}$, this relation is independent of the drop size. For an adsorbed vesicle, by contrast, minimization of ${\cal H}_0+{\cal H}_\mathrm{B}+{\cal H}_\mathrm{W}$ yields the transversality condition that for zero-range interaction between vesicle and surface \cite{10.1103/PhysRevA.42.4768, 10.1021/la00057a009, 10.1103/PhysRevE.65.041912} \reviewchange{reads}
\begin{equation}
C_{\max}^2 = 2\frac{\Delta \gamma_{w}}{\reviewchange{\kappa_\mathrm{B}}} \quad \mbox{or}\quad (C_{\max}R)^2 = 2\tilde \varepsilon_{w},
\end{equation}
connecting the maximal curvature, $C_{\max}$, at the edge of the contact zone with the membrane bending rigidity, $\reviewchange{\kappa_\mathrm{B}}$, and the adhesion strength \reviewchange{$\Delta \gamma_{w}$}. In contrast to the dimensionless contact angle of a liquid drop, the scale-invariant geometry of an adsorbed vesicle is determined by the dimensionless product, $C_{\max}R$ of maximal curvature and vesicle size, which itself depends on the dimensionless adhesion strength $\tilde \varepsilon_{w} = \reviewchange{\Delta \gamma_{w}}R^2/\reviewchange{\kappa_\mathrm{B}}$, characterizing the ratio of adhesion and bending energies. 
For a fixed adhesion strength, $\Delta \gamma_{w}$, the equilibrium geometry of a vesicle depends explicitly on its size, in striking contrast to the size-invariant geometry of drops.

Likewise, the dimensionless ratio of buoyancy and bending energy, $\tilde \varepsilon_{b}= \Delta \rho g R^4/\reviewchange{\kappa_\mathrm{B}}$, dictates how strong\reviewchange{ly} buoyancy influences the vesicle geometry. The strong dependence on $R$ renders this contribution particularly relevant for large vesicles \cite{10.1021/acs.langmuir.3c02715}.
The associated length scale, $\sqrt[4]{\reviewchange{\kappa_\mathrm{B}}/\Delta \rho g}$, plays a similar role as the capillary length, $\sqrt{\reviewchange{\gamma}/\Delta \rho g}$, in the wetting of liquid drops, separating cap-shaped and flattened, pancake-like drops.

(iii) In contrast to the constant liquid–vapor interface tension, $\reviewchange{\gamma}$, of a droplet, the Lagrange multiplier, $\reviewchange{\tilde{\gamma}}$, in Eq.~(\ref{eqn:Helfrich}) is not a material property but configuration dependent. In particular, upon adhesion and especially when the enclosed volume is simultaneously restrained, the effective membrane tension $\reviewchange{\tilde{\gamma}}$ increases. For large $\reviewchange{\tilde{\gamma}} \gg \reviewchange{\kappa_\mathrm{B}}/R^2$, corresponding to vesicles much larger than the elastocapillary length, $\sqrt{\reviewchange{\kappa_\mathrm{B}}/\reviewchange{\tilde{\gamma}}}$, the importance of the bending contribution becomes confined to a narrow region around the edge of the contact zone, and the vesicle shape approaches that of a spherical cap characterized by an effective Young contact angle. Our simulations \cite{10.1021/acs.langmuir.3c02715} indicate, however, that reaching this asymptotic regime is challenging for small or weakly adhering vesicles, where bending effects remain important on the scale of the vesicle. In this regime, predicting the configuration-dependent membrane tension, $\reviewchange{\tilde{\gamma}}$, is a nontrivial problem.

\begin{figure}[h]
    \centering
    \includegraphics[width=\linewidth]{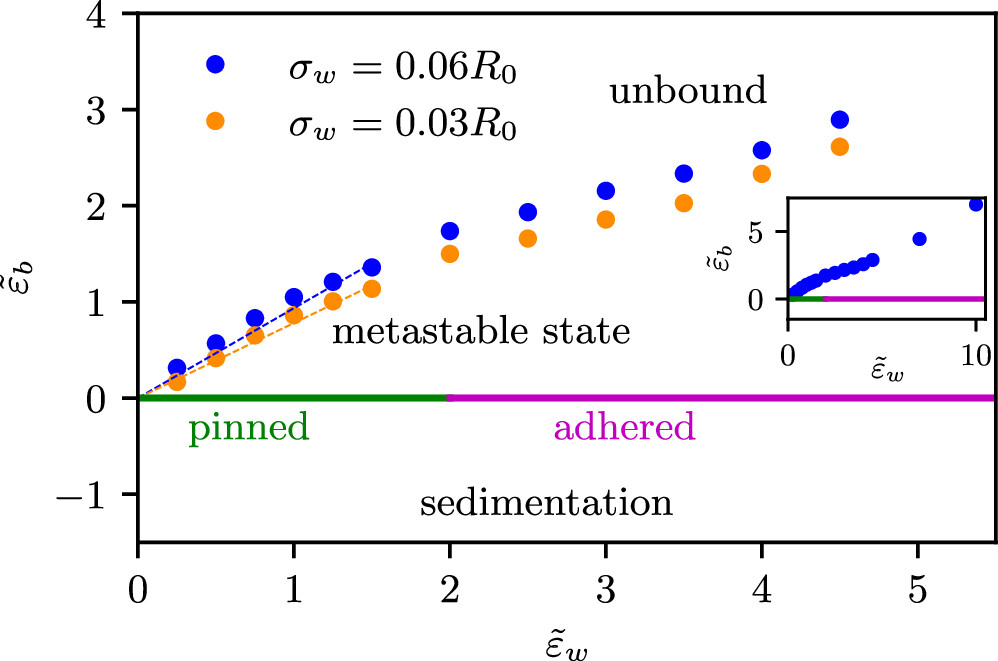}
    \caption{Vesicle-adhesion diagram as a function of the dimensionless adhesion strength, $\tilde{\varepsilon}_{w}$, and buoyancy, $\tilde{\varepsilon}_{b}$. A true adsorption transition exists only in the absence of buoyancy, $\tilde{\varepsilon}_{b}=0$, where a first-order transition occurs at $\tilde{\varepsilon}_{w}=0$. In the regime, $0 \leq \tilde{\varepsilon}_{w} < 2$, finite interaction ranges between vesicle and surface stabilize pinned, only weakly deformed vesicles. With increasing adhesion strength, the membrane–surface contact area, the maximal curvature at the edge of the contact zone, and the membrane tension required to maintain constant membrane area all increase. For downward buoyancy, $\tilde{\varepsilon}_{b}<0$, vesicles sediment onto the substrate irrespective of adhesion strength, and no thermodynamic phase transition occurs. For upward buoyancy, $\tilde{\varepsilon}_{b}>0$, desorbed vesicles are thermodynamically stable, but adsorbed vesicles can remain metastable. The figure indicates the corresponding spinodal limits of metastability for two different interaction ranges, $\sigma_{w}$, expressed in units of the desorbed vesicle radius, $R_0$. \reviewchange{Reproduced from \cite{10.1021/acs.langmuir.3c02715} under CC BY 4.0 license.}}
    \label{fig:LW1}
\end{figure}

(iv) For a liquid drop, the wetting transition, $\reviewchange{\theta_\mathrm{eq}} \to  0$, can be either of first or second order. The standard classification distinguishes short-range interactions, where the interface potential, $f(z)$, decays exponentially with the distance, $z$, between the liquid-vapor interface and the surface, from long-range wetting, where $f(z)$ decays algebraically \cite{Schick1990}. In contrast, vesicle adsorption does not exhibit a fundamental difference between short- and long-range membrane-surface interactions. The adsorption transition is of first order and occurs precisely at $\Delta \gamma_{w}=0$ \cite{10.1039/D2SM01673G, 10.1021/acs.langmuir.3c02715}. An exception arises only in the singular limit of an idealized, zero-range membrane-substrate interaction, where the transition becomes continuous and occurs at $\tilde \varepsilon_{w}=2$ \cite{10.1103/PhysRevA.42.4768, 10.1021/la00057a009}. In the regime $0 \leq \tilde \varepsilon_{w} < 2$, the finite interaction range allows the vesicle to benefit from the attractive interaction with the surface even without deformation (``pinned vesicles'' \cite{10.1080/00018739700101488, 10.1021/acs.langmuir.3c02715}). The complete vesicle-adhesion diagram is summarized in \reviewchange{Fig}.~\ref{fig:LW1} \cite{10.1021/acs.langmuir.3c02715}. Experimentally, different regimes $(\tilde \varepsilon_{w}, \tilde \varepsilon_{b})$ can be explored, for example, by varying the vesicle size, $R$, at fixed adhesion strength $\Delta \gamma_{w}$, and mass-density difference, $\Delta \rho$.

\vspace{1em}
\textbf{Dynamics of vesicles on surfaces } \hspace{0.3cm}
The shape of an adsorbed vesicle can be dynamically controlled by modulating the adhesion strength or by applying external forcing, such as hydrodynamic flow. In the former nonstationary case, the free-energy change due to the change of the vesicle shape is dissipated. In analogy to liquid drops \cite{10.1063/1.2813415}, different dissipation mechanisms operate on different scales. For a fixed vesicle volume, a characteristic relaxation time can be estimated by balancing the free-energy reduction associated with optimizing the vesicle shape in response to a change of adhesion against the viscous dissipation of the concomitant flow\reviewchange{, $\vec{v}(\vec{x})$,} of the surrounding liquid.
\reviewchange{Dimensional analysis yields
\begin{equation}
\begin{aligned}
\frac{\kappa_\mathrm{B}}{\tau} 
\sim& \frac{\mathrm{d}{\cal H}_0}{\mathrm{d}t} \\
\stackrel{!}{\sim}& \frac{\eta}{2}\int \mathrm{d}V\hspace*{-0.3cm}\sum_{i,k=x,y,z}\hspace*{-0.2cm}\left(\frac{\partial v_i}{\partial x_k}+\frac{\partial v_k}{\partial x_i} \right)^2 
\sim \eta R^3 \left(\frac{1}{\tau}\right)^2
\end{aligned}
\end{equation}
i.e., the shape-relaxation time $\tau$} scales like $\eta R^3/\reviewchange{\kappa_\mathrm{B}}$, where $\eta$ denotes the viscosity of the surrounding fluid. This scaling is consistent with the relaxation time of vesicles in the bulk \cite{10.1051/jphys:0197500360110103500, 10.1103/PhysRevA.36.4371, 10.1103/PhysRevE.102.010605} (cf. Section \ref{sec:Mokbel_Aland}). 

In the latter case -- adhered vesicles in shear flow -- a nonequilibrium steady state is established. The behavior of vesicles in flow has attracted abiding interest in bulk shear flow and confined geometries such as capillaries \cite{10.1016/j.cis.2014.02.004, 10.1103/PhysRevLett.93.258102, 10.1103/PhysRevLett.96.036001, 10.1063/1.3023159}, yet the dynamics of adhered vesicles in shear flow remains only incompletely understood. (i) Shear flow induces deformation of the vesicle shape, governed by a competition between bending forces and viscous stresses. This balance is commonly quantified by the capillary number $\mathrm{Ca} = \frac{\eta \reviewchange{\dot{{\gamma}}} R^3}{\reviewchange{\kappa_\mathrm{B}}}$ where \reviewchange{here} $\dot{{\gamma}}$ denotes the shear rate. The resulting deformation modifies both the contact area and the maximal membrane curvature at the edge of the contact zone. (ii)  Shear flow generates a hydrodynamic lift force, acting on adhered vesicles. For a vesicle at a center-of-mass distance $z$ from the surface, $F_{\reviewchange{\mathrm{lift}}}\sim \eta \dot{\gamma}R^4/z^2$, which may lead to desorption of vesicles \cite{10.1103/PhysRevLett.83.880, 10.1103/PhysRevE.80.011901, 10.1103/PhysRevE.64.011916}.

\vspace{1em}
\textbf{Outlook} \hspace{0.3cm}
Having highlighted the similarities and differences between droplet wetting and vesicle adhesion, and having established how membrane-surface interaction range, buoyancy, and shear flow each govern the equilibrium shape and dynamics of vesicles on a rigid, planar surface, several natural directions for further investigation emerge from these results.

A first extension of biophysical relevance is towards multivesicle systems: In the presynapse, small synaptic vesicles do not adhere in isolation but are organized into dense pools, where vesicle-vesicle contacts and their regulation are essential for neuronal function \cite{10.1146/annurev.neuro.26.041002.131412}. Studying how confinement and crowding within such pools modify individual adhesion dynamics would bridge the single-vesicle picture developed here to the collective behavior observed in biology, including, e.g., further investigation of the self-limiting size selection of synapsin-induced vesicle condensates \cite{10.1140/epje/s10189-023-00404-5}. Two aspects are of particular interest in this context: (i) The neighboring, contacting vesicles are themselves deformable, such that the contact zone is intrinsically nonplanar. Whereas for GUVs, the large-scale contact geometry can be described by the Neumann triangle construction \cite{RowlinsonWidom2002} (see Section \ref{sec:Mokbel_Aland}), for much smaller synaptic vesicles, we hypothesize \cite{10.53846/goediss-11554} that membrane bending energy might become a dominant contribution, leading to qualitatively different contact geometries and adhesion behavior. (ii) Strong deformation of the vesicle membrane is accompanied by an increase in membrane tension. An elevated membrane tension, $\tilde{\gamma}$, may in turn facilitate the topological transformations required for neurotransmitter release, such as membrane fusion \cite{10.1016/j.bpj.2024.06.009}. More generally, the interplay between adhesion and topology-changing processes remains only sparsely explored, despite its importance in many biological and technological contexts \cite{10.1038/s41467-023-44539-7}. This includes, e.g., the fabrication of bilayer-coated surfaces through vesicle adsorption, rupture, and spreading \cite{10.1021/la400119e, 10.1021/acs.jpclett.8b02092}.

A complementary approach is to replace the planar substrate with a curved one, effectively studying adhesion to a contacting vesicle of different size \cite{10.1201/9781315152516}, a droplet interface \cite{10.1021/acs.jpcb.7b10783}, a condensate \cite{10.1038/s41467-023-37955-2}, or a colloid \cite{10.1209/epl/i1998-00343-4}. Surface curvature introduces a geometric mismatch that modifies both the adhesion free energy 
and the equilibrium contact geometry, providing an additional control parameter whose interplay with membrane-surface-interaction range and flow remains largely unexplored.

Another extension is to consider laterally heterogeneous vesicle membranes and surfaces. Real biological membranes are compositionally complex, and processes such as lateral lipid phase separation or the local enrichment of specific lipids near adhesion sites can strongly couple to the adhesion dynamics studied here. Introducing diffusive molecular binders on either the substrate or the membrane would enable the investigation of specific protein-mediated adhesion \cite{10.1103/PhysRevLett.93.228101,10.1021/la7017709}. In this scenario, the interplay between binder diffusion, local accumulation in the contact zone, and growth of the contact zone gives rise to qualitatively new dynamics \cite{10.1142/S1793048006000082}. Complementary, structured surfaces can lead to lateral movement across the surface \cite{10.1039/d0sm02082f}.

The dynamic control of vesicle adhesion is also of central importance in targeted drug-delivery research, where externally controllable and selectively switchable adhesion to target surfaces constitutes a key design goal. Understanding how shear flow, substrate properties, and membrane composition collectively regulate the adhesion timescale can provide valuable design principles for engineering delivery vesicles with tunable docking dynamics and release characteristics \cite{10.1039/D0NH00605J, 10.1002/anbr.202200101}. More broadly, vesicles serve as minimal model systems for understanding the physics of cell adhesion and its regulation, including the mechanisms by which living cells achieve controlled attachment and detachment \cite{10.1039/B611892E}.

\vspace{1em}
\textbf{Acknowledgments} \hspace{0.3cm} 
We thank Felix Weissenfeld and Motomu Tanaka for stimulating discussion and collaboration.
This work was funded by the German Research Foundation (DFG) within the priority program SPP 2171 (Grant No.\ Mu1674/18-2).
We gratefully acknowledge the Gauss Centre for Supercomputing e.V. (www.gauss-centre.eu) for funding this research project by providing computing time through the John von Neumann Institute for Computing (NIC) on GCS Supercomputer JUWELS at the Jülich Supercomputing Centre (JSC), as well as the computing time granted by the Resource Allocation Board and provided on the supercomputer Grete at NHR-Nord@Göttingen as part of the NHR infrastructure. The calculations for this research were conducted with computing resources under the project nic00094.


\section{Wetting of Biomembranes}
\label{sec:Mokbel_Aland}
Marcel Mokbel and Sebastian Aland \\
\textit{Faculty of Mathematics and Informatics, TU Freiberg}\\

\textbf{Introduction} \hspace{0.3cm}
Biomolecular condensates have emerged as a key organizing principle in cell biology, transforming our understanding of cellular architecture \cite{10.1103/3b2k-ftwx}. Within the last decade, research has provided abundant evidence that cells use such droplets to structure their interior, leading to an enormous expansion of research on their functional role in humans, animals and plants \cite{10.1016/j.cell.2018.12.035}.
These droplets, called \textit{biomolecular condensates}, arise from condensation of intracellular material through liquid-liquid phase separation and include nucleoli, Cajal bodies, P-bodies, stress granules and many others \reviewchange{\cite{10.1038/nrm.2017.7,10.1126/science.1172046,10.1038/s41580-020-00326-6, 10.1140/epje/s10189-023-00404-5}}.
We now know that malfunctioning condensates can cause diseases like Alzheimer's, Parkinson's, and cancer \cite{10.1126/science.aaf4382,10.1146/annurev-genet-112618-043527}.
Yet, our understanding of how condensates regulate health and disease  remains incomplete, see \cite{10.1088/1361-6633/ae12a7} for an excellent review of the complex physical mechanisms at play.

One particularly interesting and little-understood aspect of this control is the interaction of droplets with biological membranes \cite{10.1038/s41467-023-37955-2}.
As both droplets and biomembranes are ubiquitous in cells, their contact is inevitable and it is fundamental to ask what happens if these two interact via wetting.
Recent studies confirm that membrane-droplet interactions are central to biological processes across diverse organisms \cite{10.1016/j.cell.2019.10.011,10.1038/s41556-022-00882-3,10.1126/science.aay7108,10.1016/j.jbc.2021.101059,10.1126/science.aad9964,10.1038/s41556-021-00646-5}, drawing significant multidisciplinary attention to the field.
This roadmap provides an overview of the current state of the field, focusing on theoretical advancements and numerical challenges. \reviewchange{For the wetting behavior of vesicles on solid substrates, see Section \ref{sec:Wesenberg_Mueller}.}

\vspace{1em}
\textbf{Theory of wetted membranes} \hspace{0.3cm}
The interplay between a condensate and a membrane is inherently multi-scale in both space and time.
While a lipid bilayer is approximately $5\,$nm thick, cellular droplets frequently reach several $\mu$m in diameter \cite{10.1126/science.1172046,10.1038/nrm.2017.7}.
Despite the very small scales involved, the continuum description is the most powerful approximation to access the principal physical phenomena at play.
To bridge the scale discrepancy, both membranes and the diffuse interfaces of condensates are in such descriptions typically coarse-grained and idealized as two-dimensional hypersurfaces. The system comprises three phases: the condensate (c), the surrounding cytosol (s), and the membrane (m), giving rise to three distinct interfacial tensions, one for each pair of phases.
The values of these tensions, denoted by $\gamma_{\textrm{cs}}$, $\gamma_{\textrm{sm}}$, and  $\gamma_{\textrm{cm}}$, dictate both droplet and membrane morphology.

\begin{figure*}
	\begin{center}
		\includegraphics[width=0.9\linewidth]{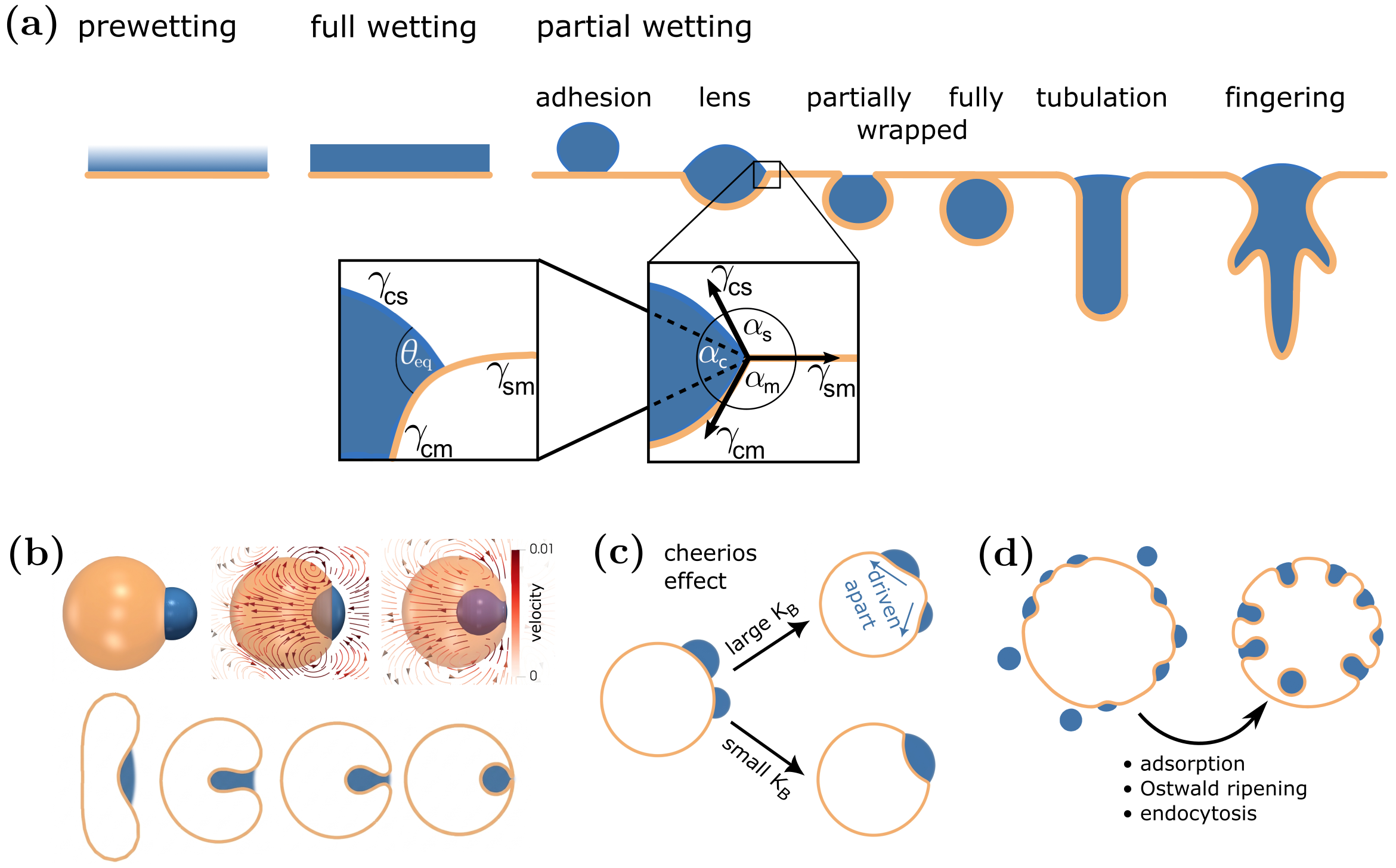}
	\end{center}
	\caption{(a) Various wetting configurations: Prewetting (thin decaying liquid layer formed in undersaturated systems), full wetting, and partial wetting.
Depending on membrane elasticity and surface tensions ($\gamma_{\textrm{cs}}, \gamma_{\textrm{sm}}, \gamma_{\textrm{cm}}$), partially wetted configurations can assume different morphologies, all of which show an intrinsic Young's angle $\reviewchange{\theta_\mathrm{eq}}$ at the microscale but apparent angles $\alpha_{\textrm{c}},\alpha_{\textrm{s}}, \alpha_{\textrm{m}}$ at the mesoscale.
(b-d) Illustrative \reviewchange{simulations} highlighting the variety of remodeling phenomena, produced with the models in \cite{10.1137/24M1641142} (b,c) and \cite{10.1016/j.cma.2026.118938} (d).
(b) Two different modes of droplet engulfment over time (from left to right).
(c) Droplets repel each other mediated by membrane bending, akin to a cheerios effect.
(d) Droplet attachment to an extensible membrane, subsequent Ostwald ripening, and endocytosis.}
	\label{fig: illustration}
\end{figure*}

Under physiological conditions, many condensates are close to the parameter boundaries of phase separation, such that small changes in temperature or pH can reversibly drive their condensation (oversaturated) or dissolution (undersaturated).
In the undersaturated regime where isolated droplets are not able to form, still a thin layer of droplet material can be stabilized along the membrane.
This phenomenon is known as prewetting [Fig.~\subref{fig: illustration}{(a)}] \cite{Schick1990}. Typically, prewetting is only possible in a very narrow portion of the parameter space, when $\gamma_{\textrm{cm}}$ is sufficiently smaller than $\gamma_{\textrm{sm}}$ \cite{10.1088/1361-6633/ae12a7}, but recent work has shown that binding interactions between droplet molecules and the surface can significantly widen the prewetted regime \cite{10.1088/1367-2630/ac320b,10.1088/1367-2630/ad80bb}.

In oversaturated solutions, stable droplets form spontaneously. 
If $ \gamma_{\textrm{cs}}< \gamma_{\textrm{sm}} - \gamma_{\textrm{cm}}$, the droplet phase will completely wet the surface, forming a macroscopic layer between membrane and ambient phase.
This configuration is known as perfect, or full wetting [Fig.~\subref{fig: illustration}{(a)}].
Conversely, when $ \gamma_{\textrm{cs}} > |\gamma_{\textrm{sm}} - \gamma_{\textrm{cm}}|$, the system enters a state of partial wetting, where the droplet deforms the membrane as described below.

\vspace{0.3cm}
\textit{Stationary Membrane Deformations}\hspace{0.3cm} The elasticity of a biomembrane is typically represented by the Canham-Helfrich Hamiltonian \reviewchange{\cite{10.1515/znc-1973-11-1209,10.1080/00018739700101488,10.1007/978-3-662-05105-4_2,10.1088/1361-648X/aa6313}, see also Section \ref{sec:Wesenberg_Mueller},}

\begin{align}
	\reviewchange{{\cal H}} = \int \biggl[ & \frac{\reviewchange{\kappa_\mathrm{B}}}{2} (\reviewchange{C_1+C_2}-H_0)^2  + \reviewchange{\kappa_\mathrm{G}} \reviewchange{C_1 C_2}  \nonumber \\
    & \reviewchange{+ \tilde{\gamma} + \gamma_{\cdot\text{m}}} \biggr]\reviewchange{\mathrm{d}A}, \qquad 
\end{align}
where $\reviewchange{\kappa_\mathrm{B}}$ and $\reviewchange{\kappa_\mathrm{G}}$ are the surface bending and Gaussian modulus, respectively, \reviewchange{$C_1$ and $C_2$ are the local principle curvatures, and $H_0$ is the spontaneous curvature, also see Section~\ref{sec:Wesenberg_Mueller}. The membrane tension is defined as the sum of the Lagrange multiplier $\tilde{\gamma}$, ensuring membrane incompressibility (also introduced in Section \ref{sec:Wesenberg_Mueller}) and the material specific tension $\gamma_{\cdot\text{m}} = \gamma_{\text{cm}}$ or $\gamma_{\cdot\text{m}} =\gamma_{\text{sm}}$ where the membrane is in contact with the condensate or surrounding phase, respectively.}
Capillarity-induced membrane deformation is governed by the elastocapillary length $\ell = \sqrt{\reviewchange{\kappa_\mathrm{B}}/ \gamma_{\textrm{cs}}}$ \reviewchange{\cite{10.1103/PhysRevLett.98.156103,10.1088/0953-8984/22/49/493101,10.1103/RevModPhys.81.739}}.
If $\ell$ is significantly larger than droplet size $R$, the membrane does not deform and the drop adheres to it like to a rigid substrate.
For $\ell\ll R$, the liquid/liquid tension $ \gamma_{\textrm{cs}}$ exerts a traction, pulling a cusp out of the membrane and creating a curvature $\reviewchange{C_1+C_2}$ on the order of $\ell^{-1}$ along the three-phase contact line.
Simultaneously, the internal Laplace pressure of the droplet, pushes into the membrane, leading to a variety of shapes, such as lens shape, partially wrapped and fully wrapped configurations [Fig.~\subref{fig: illustration}{(a)}].
In these cases the system behaves similar to a ternary fluid for which the force balance at the triple point determines the apparent contact angles $\alpha_{\textrm{c}},\alpha_{\textrm{s}},\alpha_{\textrm{m}}$ via Neumann’s triangle \cite{RowlinsonWidom2002}, see Fig.~\subref{fig: illustration}{(a)} inset:
\begin{equation}
\begin{aligned}
	 \gamma_{\textrm{cs}} \cos \alpha_{\textrm{m}} + \gamma_{\textrm{sm}} \cos \alpha_{\textrm{c}} + \gamma_{\textrm{cm}} \cos \alpha_{\textrm{s}} &= 0 \\
	 \gamma_{\textrm{cs}} \sin \alpha_{\textrm{m}} + \gamma_{\textrm{sm}} \sin \alpha_{\textrm{c}} + \gamma_{\textrm{cm}} \sin \alpha_{\textrm{s}} &= 0 \\
	\alpha_{\textrm{c}} + \alpha_{\textrm{s}} + \alpha_{\textrm{m}} &= 360^\circ 
\end{aligned}
\end{equation}

This kink formation at the contact line is often apparent in experiments with optical resolution \cite{10.1103/PhysRevLett.103.238103}.
However, when viewed with suboptical resolution, the membrane should be smoothly curved to bound the bending energy \cite{10.1039/C1SM05499F}.
This implies the existence of an intrinsic contact angle $\reviewchange{\theta_\mathrm{eq}}$\reviewchange{, which is measured in this close-up view as the angle between the membrane's tangent and the condensate interface. This equilibrium angle follows Young's law: 
$\cos\reviewchange{\theta_\mathrm{eq}} = (\gamma_{\textrm{sm}} - \gamma_{\textrm{cm}})/ \gamma_{\textrm{cs}}$, see Eq.~(\ref{eq:youngs_law}) and Fig.~\subref{fig: illustration}{(a)} (second inset) \cite{10.1103/RevModPhys.57.827}}.

The coupling between droplet and membrane becomes even more intricate as droplet contact can increase lipid packing \cite{10.1038/s41467-023-41709-5}, thereby  inducing local spontaneous curvature $H_0$ and local changes in bending stiffness $\reviewchange{\kappa_\mathrm{B}}$.
These contributions may lead to complex membrane shapes, such as tube formation and fingering which were theoretically predicted \cite{10.1039/C1SM05499F} and observed in in-vitro systems \cite{10.1038/s41467-023-37955-2}.
Moreover, the presence of local variation in $\reviewchange{\kappa_\mathrm{B}}$ or  $H_0$ implies that the Gauss-Bonnet theorem is no longer applicable. Hence, the Gaussian curvature contribution with $\reviewchange{\kappa_\mathrm{G}}$ is no longer negligible, introducing additional modeling complexity.

Strikingly, droplets can initiate topological changes in membranes (endocytosis) \cite{10.1021/jacs.2c04096,10.1073/pnas.2024109118,10.1038/s41586-024-07990-0}.
However, scaling analysis shows that surface tension alone is insufficient to close the membrane neck in the fully wrapped configuration, since surface energy ($\sim R_{\textrm{neck}}^2$) is inferior to bending energy ($\sim R_{\textrm{neck}}$) for small neck size $R_{\textrm{neck}}$ \cite{10.1021/acs.jpcb.7b10783}.
An additional force which can accomplish neck closure is line tension.
At the submicron scale, this tension significantly contributes to the total energy of the system \reviewchange{\cite{10.1021/acsnano.8b06634,10.1021/la402932y,10.1103/PhysRevLett.123.094501}} and has been shown to perform neck closure and likely even membrane scission \cite{10.1038/s41586-024-07990-0}.

\vspace{0.3cm}
\textit{Simulation Models} \hspace{0.3cm} While the previously discussed analytical results provide insights into single-droplet morphologies in idealized geometries \cite{10.1002/adbi.202101020, 10.1021/jacs.2c04096, 10.3390/membranes13020223, 10.1038/s42005-022-01104-w}, advanced simulation models are required to address more complex situations or the dynamics of remodeling.
Atomistic molecular dynamics (MD) simulations \reviewchange{are} used to study dynamics of engulfment of small condensates by nanovesicles \cite{10.1021/acsnano.8b06634,10.1038/s41467-023-35847-z}, \reviewchange{see also Section \ref{sec:Sega}}.
Coarse-grained MD simulations \reviewchange{show} that condensates form rapidly at membrane damage sites to plug and heal ruptured membranes \cite{10.1038/s41586-023-06726-w}.
However, scaling MD to realistic cellular time and length scales remains an often prohibitive challenge, necessitating continuum simulations.
Recent developments include a 2D model of membrane-bound droplets (i.e. droplets with zero bulk volume) which demonstrated that membrane deformation can lead to arrested coarsening of droplet phase separation \cite{10.1103/PhysRevE.111.044405}.
Moreover, an energy-minimizing approach via the Surface Evolver package has been proposed in \cite{10.1038/s42005-022-01104-w}.
Both of these approaches neglect hydrodynamic coupling, which is essential for predicting true kinetics.

Full numerical simulations including hydrodynamics (\reviewchange{two-phase} Navier-Stokes flow\reviewchange{, see also Section \ref{sec:Kummer_Miao}}) and membrane inextensibiliy were introduced in \cite{10.1137/24M1641142}.
This method is based on a combination of membrane-fitted finite-elements with a phase-field description of the droplet.
Corresponding simulations highlight the dynamics of droplet engulfment [Fig.~\subref{fig: illustration}{(b)}] and revealed a cheerios effect \reviewchange{\cite{10.1073/pnas.1601411113}}: droplets can attract or repel each other mediated by membrane bending [Fig.~\subref{fig: illustration}{(c)}].
To handle topological changes during remodeling, a phase-field approach was developed which utilizes separate fields to represent both the membrane and the droplets \cite{10.1016/j.cma.2026.118938}. 
These scarce contributions currently comprise the literature on numerical simulation models, underscoring the potential for significant progress in the coming years.

\vspace{1em}
\textbf{Outlook} \hspace{0.3cm}
The realization that condensate droplets can generate and regulate membrane curvature has added a powerful new perspective to the understanding of membrane shaping \cite{10.1016/j.bbamem.2023.184121}, yet several formidable challenges remain.
Currently, we do not understand 
how biomolecular condensates remodel membranes through chemically active wetting \cite{10.1140/epje/s10189-026-00590-y,10.1073/pnas.2403083122}, 
how multiple condensates interact via a shared membrane, 
how condensates nucleate and organize on deformable membranes, 
or how exactly these processes ultimately drive changes in membrane topology.
Owing to the nanoscopic scale of these systems, direct experimental observations are often limited, and addressing these questions will therefore require advanced numerical frameworks.

A primary computational hurdle lies in the vast disparity of scales.
Characteristic remodeling times span from the capillary time ($\eta R/ \gamma_{\textrm{cs}}$) to the bending relaxation time ($\eta R^3 / \reviewchange{\kappa_\mathrm{B}}$).
The significant variance of viscosity $\eta$, surface tension $ \gamma_{\textrm{cs}}$, and droplet size $R$, results in remodeling times ranging from sub-seconds to hours \cite{10.1038/s41467-023-37955-2}, thereby imposing strong numerical constraints to handle the stiffness inherent to the multiple scales.
Along the way to robust 3D numerical frameworks, systematic benchmark data will be invaluable. Establishing unified benchmarks across theory, experiments, and simulations would accelerate model validation, enable direct comparison between approaches, and promote standardized interpretation of biological data.

Finally, a comprehensive description of biological condensate–membrane interactions will require the inclusion of active and nonequilibrium effects.
These include membrane-bound protein layers \cite{10.1073/pnas.2403083122}, driven chemical reactions and active growth \cite{10.48550/arXiv.2506.14591}, droplet viscoelasticity and aging \cite{10.1126/science.aaw4951}, as well as thermal fluctuations.
Integrating these ingredients into predictive theoretical and computational models remains an important and open challenge for the field.


\vspace{1em}
\textbf{Acknowledgments} \hspace{0.3cm} 
We thank Timo Höllein for helpful support. This work was funded by the German Research Foundation (DFG) within the priority program SPP 2171 (Grant No. 422878782).

\section*{Data availability statement}
\reviewchange{Data availability varies by section. Requests for data associated with a particular section should be directed to the authors responsible for that section. Where applicable, the respective authors will provide information on data access and any relevant restrictions.}


\end{document}